\documentclass[12pt,a4paper]{article}
\usepackage{amsthm,amsmath,latexsym,amssymb,amsfonts,amscd}
\usepackage{graphics,lscape,fancyhdr,array,stmaryrd,euscript}
\usepackage{empheq}
\usepackage{dsfont}
\usepackage{verbatim}
\usepackage{color,tikz,tikz-cd}
\usetikzlibrary{patterns}
\usetikzlibrary{arrows.meta,decorations.markings}
\usepackage{relsize,slashed}
\numberwithin{equation}{section}
\newcommand{\pl}{\partial}

\usepackage{hyperref}

\usepackage[numbers,sort&compress]{natbib}
\usepackage[nottoc]{tocbibind}

\newcommand{\bry}{{{\bar{y}}}}
\newcommand{\brz}{{{\bar{z}}}}

\newcommand{\fud}[2]{{}^{#1}{}_{#2}\,}
\newcommand{\fdu}[2]{{}_{#1}{}^{#2}\,}

\DeclareMathOperator{\sign}{sign}

\newcommand{\besubeqs}{\begin{subequations}}
\newcommand{\esubeqs}{\end{subequations}}

\newcommand{\gers}[1]{{\llbracket #1\rrbracket}}

\newcommand{\hs}{{\ensuremath{\mathrm{hs}}}}

\newcommand{\hhbar}{{\lambda}}

\newcommand{\mw}{{\boldsymbol{w}}}

\newcommand{\VV}{{\mathcal{V}}}
\newcommand{\UU}{{\mathcal{U}}}
\newcommand{\dAS}{ {d_{\rm AS}}}

\newcommand{\picQuadrangleAA}{
\begin{tikzpicture}[baseline={([yshift=-0.5ex]current bounding box.center)},
  line cap=round,
  line join=round,
  boundary/.style={
    semithick,
    postaction={decorate},
    decoration={
      markings,
      mark=at position 0.55 with {
        \arrow{Stealth[length=2.4mm,width=1.8mm]}
      }
    }
  }
]
  \coordinate (x) at (0,0);
  \coordinate (y) at (3.2,0.2);
  \coordinate (z) at (2.7,2.2);
  \coordinate (w) at (-0.4,1.65);

  \draw[thin] (y) -- (w);

  \foreach \p/\q in {x/y,y/z,z/w,w/x}
    \draw[boundary] (\p) -- (\q);

  \node[below left]  at (x) {$x$};
  \node[below right] at (y) {$y$};
  \node[above right] at (z) {$z$};
  \node[above left]  at (w) {$w$};
\end{tikzpicture}
}
\newcommand{\picQuadrangleAB}{
\begin{tikzpicture}[baseline={([yshift=-0.5ex]current bounding box.center)},
  line cap=round,
  line join=round,
  boundary/.style={
    semithick,
    postaction={decorate},
    decoration={
      markings,
      mark=at position 0.55 with {
        \arrow{Stealth[length=2.4mm,width=1.8mm]}
      }
    }
  }
]
  \coordinate (x) at (0,0);
  \coordinate (y) at (3.2,0.2);
  \coordinate (z) at (2.7,2.2);
  \coordinate (w) at (-0.4,1.65);

  \draw[thin] (x) -- (z);

  \foreach \p/\q in {x/y,y/z,z/w,w/x}
    \draw[boundary] (\p) -- (\q);

  \node[below left]  at (x) {$x$};
  \node[below right] at (y) {$y$};
  \node[above right] at (z) {$z$};
  \node[above left]  at (w) {$w$};
\end{tikzpicture}
}

\newcommand{\introvertex}{\begin{tikzpicture}
\def\R{0.10}
\draw[-]  (0,4) -- (4,4)--(4,0)--cycle;
\draw[-]  (0,4) -- (4,0);

\draw[thick]  (0,0) -- (0,4)--(0.5,1.5)--(1,0.7)--(2.5,0.15)--(4,0)--cycle;
\fill[black!5!white] (0,0) -- (0,4)--(0.5,1.5)--(1,0.7)--(2.5,0.15)--(4,0)--cycle;
\draw[-Latex] (2.5,0.15) -- (1,0.7);
\draw[-Latex] (4,0) -- (2.5,0.15);
\draw[-Latex] (1,0.7) -- (0.5,1.5);
\draw[-Latex] (0.5,1.5) -- (0,4);
\node[] at (3.1,0.35) {$\vec a_1$};
\node[] at (1.9,0.75) {$\vec a_2$};
\filldraw (0,4) circle (1.0 pt);
\filldraw (0.5,1.5) circle (1.5 pt);
\filldraw (1,0.7) circle (1.5 pt);
\filldraw (2.5,0.15) circle (1.5 pt);
\filldraw (0,0) circle (1 pt);
\filldraw (4,0) circle (1 pt);
\node[] at (0.4,0.7) {A};
\node[] at (1.5,1.7) {B};
    
\begin{scope}[xshift=7.5cm]
        \draw[-,black,thick] (-0.5,0) -- (7,0) node[right]{};
        \node[] at (5,-0.5) {$...$};
        \node[] at (-2.4,-0.05) {\normalsize $(\partial_a\cdot \partial_b)^n$};
        \node[] at (-1.0,-0.05) {\LARGE $\exp$};
        \filldraw[color=black,fill=black]  (6,0) circle (\R) node[label={[label distance=0.05cm]-90:$\alpha_n$}] (c1){};  
        \filldraw[color=black,fill=black]  (4,0) circle (\R) node[label={[label distance=0.05cm]-90:$\alpha_1$}] (c2){}; 
        \filldraw[color=black,fill=blue]  (2,0) circle (\R) node[label={[label distance=0.05cm]-90:$b$}] (a){}; 
        \filldraw[color=black,fill=red]  (0,0) circle (\R) node[label={[label distance=0.05cm]-90:$a$}] (aa){};
        
        \filldraw[color=black,fill=black]  (1,3) circle (\R) node (p02)  {};
        \draw[thick,->,color=black] (p02) to  (aa);
        \draw[thick,->,color=black] (p02) to  (a);
        \node[above, text=black] at (p02) {\Large $\boldsymbol{\lambda}\, |A|$}; 
    
        \filldraw[color=black,fill=black]  (3,2.3) circle (\R) node (p11) {};

        \filldraw[color=black,fill=black]  (3.1,1.2) circle (\R) node (p21) {};
        
        \draw[thick,->,color=red] (p11) to  (aa);
        \draw[thick,->,color=red] (p11) to  (c1);
        \node[above] at (p11) {\Large $(\vec{a}_i)_x$}; 
        
        \draw[thick,->,color=blue] (p21) to  (a);
        \draw[thick,->,color=blue] (p21) to  (c1);
        \node[above] at (p21) {\Large $(\vec{a}_i)_y$}; 
\end{scope}

\end{tikzpicture}}

\begin{document}
\pagenumbering{gobble}
\hfill
\vskip 0.01\textheight
\begin{center}
{\Large\bfseries 
Algebra and Geometry of  \\ [3mm] Higher-Spin Interactions}

\vspace{0.4cm}

\vskip 0.03\textheight
\renewcommand{\thefootnote}{\fnsymbol{footnote}}
Alexey \textsc{Sharapov}${}^{a}$ and 
Evgeny \textsc{Skvortsov}\footnote{Research Associate of the Fund for Scientific Research -- FNRS, Belgium}${}^{b}$
\renewcommand{\thefootnote}{\arabic{footnote}}
\setcounter{footnote}{0}
\vskip 0.03\textheight

{\em ${}^{a}$ Physics Faculty, Tomsk State University, \\Lenin ave. 36, Tomsk 634050, Russia}\\
\vspace*{5pt}
{\em ${}^{b}$ Service de Physique de l'Univers, Champs et Gravitation, \\ Universit\'e de Mons, 20 place du Parc, 7000 Mons, 
Belgium}

\end{center}

\vskip 0.02\textheight

\begin{abstract}
We show that the vertices of chiral higher-spin gravity are related by shuffle identities that are similar to the Kleiss--Kuijf shuffle relations and imply an additional $C_\infty$ structure on the underlying $A_\infty$-algebra. Together with cyclicity, these relations leave just one independent vertex at each order in the interactions. We show that turning on the cosmological constant in the theory corresponds to an abelian Drinfeld twist and deforms the shuffle relations into their braided counterparts. In the dual description, the vertices are indicator functions of maximally concave polygons. The consistency conditions for the interactions then take a simple geometric form.
\end{abstract}

\newpage
\pagenumbering{arabic}
\setcounter{page}{2}
\tableofcontents
\newpage
\section{Introduction}
Chiral higher-spin gravity \cite{Metsaev:1991mt,Metsaev:1991nb,Ponomarev:2016lrm} provides a striking example of how nontrivial interactions of massless higher-spin fields can be compatible with the basic principles of quantum field theory. It can also be thought of as the maximal self-dual theory \cite{Ponomarev:2017nrr}, i.e. a self-dual theory that contains massless fields of all spins and all interactions that are compatible with self-duality. In the case of the usual (low-spin) self-dual theories there are known parent theories of which the self-dual ones are consistent truncations, e.g. Yang-Mills vs. self-dual Yang-Mills theories and gravity vs. self-dual gravity. In the case of chiral higher-spin gravity such a completion is not yet available, both in flat and (anti)-de Sitter spacetimes. 

Chiral higher-spin gravity was first constructed in flat space in the light-cone gauge. Then, it was partially covariantized and partially extended to (anti)-de Sitter space \cite{Metsaev:2018xip,Skvortsov:2018uru,Krasnov:2021nsq, Skvortsov:2022syz}. A fully covariant formulation is at present available only at the level of equations of motion \cite{Sharapov:2022faa,Sharapov:2022awp,Sharapov:2022wpz,Sharapov:2022nps}. The theory admits a lot of contractions/truncations \cite{Ponomarev:2017nrr,Monteiro:2022xwq,Serrani:2025owx}. Twistor space is a natural setting for self-dual theories, including those with higher-spin fields \cite{Tran:2021ukl,Herfray:2022prf,Mason:2025pbz,Boulanger:2026wle}. 

In the covariant formulation the vertices of chiral higher-spin gravity were found in the form of a certain $A_\infty$-algebra $\mathcal{A}$ \cite{Sharapov:2022faa,Sharapov:2022awp,Sharapov:2022wpz,Sharapov:2022nps}. In practice, it means that the vertices are multilinear maps on some graded vector space $V$. In the case of chiral theory, $V$ is concentrated in two degrees, $0$ and $1$. Degree $1$ corresponds to an associative algebra $\hs$, a higher-spin algebra, and degree $0$ is its module, which turns out to be the canonical dual one $\hs^*$. Within the $A_\infty$-approach one has to construct an $A_\infty$-algebra that has the higher-spin algebra as its first bilinear map $m_2(a,b)=ab$. Bilinear structure maps define a free theory. Higher structure maps correspond to interactions. 

The $A_\infty$-algebra $\mathcal{A}$ is special in that the module is the canonical dual bimodule. The latter can be used to endow the algebra with an additional structure. Since $V_0$ and $V_1$ are dual to each other, one can define a pairing  
\begin{align}
    S(x_0,...,x_n)&= \langle m_n(x_0,...,x_{n-1})|x_n\rangle
\end{align}
and require this ``master action''\footnote{The term ``master action'' is justified \cite{Sharapov:2023erv} since the Stasheff $A_\infty$-relations for $m_n$ turn out to be equivalent to a noncommutative version of the BV master equation for $S$. The algebra $\mathcal{A}$ belongs to a special class of $A_\infty$-algebras introduced in \cite{kontsevich2021pre} under the name pre-Calabi--Yau algebras. } be cyclically invariant. It turns out that the maps of $\mathcal{A}$ do come from a cyclically invariant scalar-valued map $S_n$. In practice, this reduces the number of independent maps per level. Such relations between vertices were introduced and called dualities in \cite{Sharapov:2022faa,Sharapov:2022awp}. However, the reduction in the number of maps thanks to the duality still leaves more than one orbit at a given order $n$.  

\begin{figure}
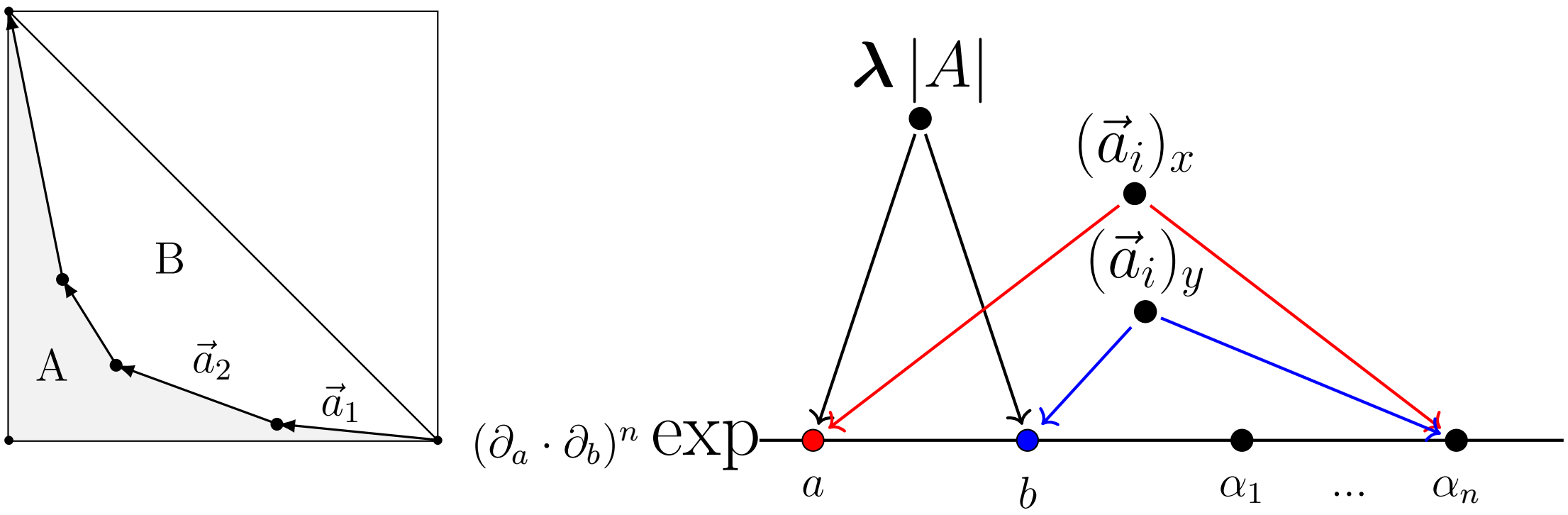

    \centering
    \introvertex
    \caption{A schematic form of the structure map $m_{n+2}(a,b,\alpha_1,...,\alpha_n)$ with $n$ arguments from the module and two arguments from the algebra. Each wedge corresponds to the Poisson bivector $\partial_\bullet \cdot \partial_\bullet\equiv -\epsilon_{AB}\pl^A_\bullet \pl^B_\bullet $ acting on the two arguments at its endpoints, selected from $a,b,\alpha_1,...,\alpha_n$. The coefficient at the tip of the wedge is one of the two components of a concave edge $\vec{a}_i$ (its $x$- or $y$-component) or twice the signed area $|A|$ of the concave region $A$. }
    \label{fig:vertexintro}
\end{figure}

Both the algebra $\hs$ and its dual module $\hs^*$ can be realized as functions $f(y)$ on $\mathbb{R}^2$, $y=y^A$, $A,B,...=1,2$. 
Then, the ``master action'' $S$ can be represented as a poly-differential operator that acts on its arguments $f_i(y_i)$. The operator $S$ has a rather simple form and involves an integral over the configuration space of certain convex/concave polygons, see Figure \ref{fig:vertexintro} for a sketch. Chiral theory is smooth in the cosmological constant $\lambda$ and the latter comes with a coefficient that is the oriented area of the corresponding polygon. 

Any $A_\infty$-algebra is defined up to an isomorphism/change of basis. In field theory, a change of basis corresponds to a field redefinition. From the physical point of view $S$ leads to very neat vertices that have the minimal number of derivatives. Therefore, in some sense, the particular form of $A_\infty$-maps found in \cite{Sharapov:2022awp,Sharapov:2022wpz,Sharapov:2022nps} is the best choice from the field theory vantage point. Therefore, it would be desirable to understand the mathematical counterpart of locality/minimality.

In the present paper, we dig more into the structure maps and uncover several properties that were overlooked in the past. In more detail, our findings are as follows

\begin{itemize}
    \item At $\lambda=0$ (vanishing cosmological constant), the structure maps satisfy shuffle relations. Each $m_n$ vanishes on all shuffles $X \amalg Y$ where $X,Y$ are arbitrary strings of arguments of total length $n$. This implies that at $\lambda=0$ the $A_\infty$-algebra is a $C_\infty$-algebra, the strong homotopy analogue of a commutative associative algebra. 
    
    In practice, this means that there is just one independent vertex at each order $n$. For example, we may choose $m_n(a,b,\alpha_1,...,\alpha_{n-2})$, which dramatically reduces the number of structure maps and Stasheff relations they have to satisfy.

    \item The whole $\lambda$-deformation can be understood as a Drinfeld twist of the structure maps at $\lambda=0$. It is the same Drinfeld twist that turns the pointwise commutative product of functions into the Moyal-Weyl star-product. It turns out that this twist can also be applied to all $A_\infty$-maps. Therefore, switching on the cosmological constant turns out to be a somewhat trivial operation.

    \item The shuffle relations can be twisted via the same Drinfeld twist and lead to highly nontrivial relations between the vertices at $\lambda\neq0$, which are braided shuffle relations.\footnote{For occurrences of braided strong homotopy algebras in a different physical context see e.g. \cite{DimitrijevicCiric:2021jea}.} The conclusion is the same: there is only one independent vertex at each order.   
\end{itemize}

The second part of the paper is devoted to the ``geometry'' of higher-spin interactions, namely, to the fact that the complicated $A_\infty$-relations can be expressed in terms of elementary plane geometry in the dual space. The following example illustrates this idea. See also \cite{PierreAS}.

\subsection*{A motivating example} The simplest higher-spin symmetries (and the only ones we are going to consider below) can be realized as the Moyal-Weyl star-product. One textbook form of the star-product, which is suitable for polynomial functions, is 
\begin{equation}\label{spA}
(f\star g)(y)=\exp\big[i\,\hhbar \, \pl_{y_1}\cdot \pl_{y_2}\big] f(y_1) \,g(y_2)\,\Big|_{\substack{\displaystyle{}y_{1,2}=y }}\,,
\end{equation}
An integral representation is more adapted to go beyond the polynomial class
\begin{align}\label{ISA}
    (f\star g)(y)&=\frac{1}{(2\pi \lambda)^2} \int du\,dv\,f(y+u)\, g(y+v) \exp(-i u\cdot v /\hhbar)\,.
\end{align}
After a simple linear shift of the integration variables the integral can be rewritten as
\begin{align}\label{ISAB}
    (f\star g)(y)&=\frac{1}{(2\pi \lambda)^2} \int du\,dv\,f(u) \,g(v) \exp(-i A(u,v,y) /\hhbar)\,.
\end{align}
where 
\begin{align}\label{Deltaarea}
    A(u,v,y)=u\cdot v + v\cdot y +y\cdot u= (u-y)\cdot(v-y)\,.
\end{align}
$A(u,v,y)$ is twice the oriented area of the triangle with vertices $u^A$, $v^A$, $y^A$. A single term above, e.g. $u\cdot v$, can be recognized as twice the oriented area of the triangle with edges $u^A$ and $v^A$. The associativity of the star-product amounts to the fact that the area of the quadrilateral with vertices $(x,y,z,w)$ can be represented as a sum of two triangles obtained by cutting it along a diagonal in two different ways:
\begin{align}
   A(x,y,w)+A(y,z,w)=A(x,y,z)+A(x,z,w)
\end{align}
This is a particular case of Alexander--Spanier cohomology. More generally, for a function that depends on $n$ points one can define the Alexander--Spanier differential
\begin{align}
    (\delta f)(x_0,...,x_n)&= \sum_{i=0}^n (-)^if(x_0,...,\widehat{x_i},..., x_n)\,,
\end{align}
which is nilpotent $\delta^2=0$. By moving all terms to the l.h.s., the associativity amounts to $(\delta A)(x,y,z,w)=0$
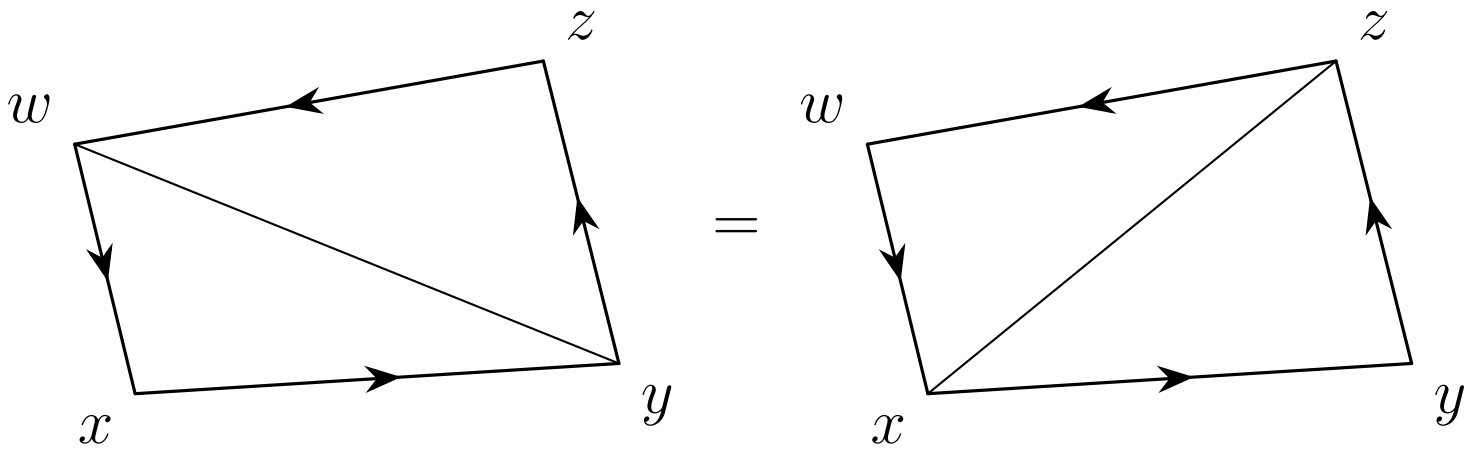
\begin{align}
    \picQuadrangleAA = \picQuadrangleAB
\end{align}
This cocycle is formally exact according to its very definition \eqref{Deltaarea}. Indeed, $A(u,v,y)=(\delta \omega)(u,v,y)$, where $\omega(u,v)=u\cdot v$. However, note that the area is translation-invariant, whereas $\omega$ is not. As always with a cohomology problem, it is important to properly define the space. The area is a nontrivial Alexander--Spanier cocycle in the class of translation-invariant functions. 

Within the $A_\infty$-approach to the higher-spin problem, the star-product determines the bilinear maps, which define a free theory. Interestingly enough, the geometric picture above admits an extension to (higher) structure maps of chiral higher-spin gravity. Implicitly, this is already present in \cite{Sharapov:2022wpz,Sharapov:2022nps}, where it was noticed that the configuration space of vertices is given by maximally concave polygons. The point of the present paper is to show that this extends to a deeper level: the problem of constructing an $A_\infty$-algebra can be replaced by a simpler problem on the space of polygons. The properties of the concave polygons are directly related to the physical properties of the vertices such as locality.

The paper is organized as follows. In Section \ref{sec:Ainfinity}, we give a brief overview of the $A_\infty$-approach to the problem, specify the initial data (bilinear maps) for chiral theory. In Section \ref{sec:verticesreview}, we recall the expressions for the cubic and higher-order vertices in the chiral theory. The shuffle relations and the Drinfeld twist are presented in Section \ref{sec:newproperties}. The map from the algebra to ``geometry'' is worked out in Section \ref{sec:planimetry}, where the $A_\infty$-relations are proven via a simple planimetry. We end with some conclusions in Section \ref{sec:conclusions}. There are several appendices that provide more detail and are referred to in due time in the main text.

\section{Higher spin gravity as A-infinity}
\label{sec:Ainfinity}
This section provides a very quick recap of the main idea that constructing a higher-spin gravity can be reduced to the problem of finding a strong homotopy algebra, namely an $A_\infty$-algebra, of a certain type. Since the goal of the paper is to discuss a specific class of $A_\infty$-algebras and this class covers several theories in dimensions $2,3,4$, we have to avoid a long introduction and redirect the reader to \cite{Sharapov:2022faa,Sharapov:2022awp,Sharapov:2022wpz,Sharapov:2022nps}, where the corresponding theories have been constructed. 

In a few words, the equations of motion ought to be constructed in the form of a free differential algebra (FDA). This idea dates back to \cite{Vasiliev:1988sa}. Free differential algebras were introduced in mathematics in \cite{Sullivan77} and in supergravity in \cite{vanNieuwenhuizen:1982zf,DAuria:1980cmy}. In modern language, the equations have the form of a sigma-model. The fields $\mw^A=\mw^A(x,dx)$ are differential forms of various degrees and the equations read
\begin{equation}\label{EoM}
    d\mw^A=\sum_{n=2} ^\infty Q^A_{A_1\cdots A_n}\mw^{A_1}\wedge \cdots \wedge \mw^{A_n}\,.
\end{equation}
The fields $\mw^A$ can be viewed as (degree-preserving) maps between two $Q$-manifolds, $\Phi:T[1]M\to\mathcal N$ by $\Phi^*w^A=\boldsymbol w^A$.\footnote{A $Q$-manifold is a supermanifold equipped with a nilpotent odd vector field $Q$, $Q^2=0$.} The first, the source $Q$-manifold $\mathcal{M}$ is the parity-shifted tangent bundle $T[1]M$ of a spacetime manifold $M$, the $Q$-structure being the exterior derivative $d$. The algebra of functions on $\mathcal{M}$ is the algebra of differential forms. The second, the target supermanifold, has coordinates $w^A$ and the (minimal) $Q$-structure
\begin{equation}\label{Q}
Q=\sum_{n=2}^\infty w^{A_1}\cdots w^{A_n}Q_{A_1\cdots A_n}^A\frac{\partial}{\partial w^A} 
\end{equation}
The target manifold encodes all the important information about the theory itself. The equations of motion imply that the two differentials are consistent
\begin{align}
    d\mw &=Q(\mw) &&\Longleftrightarrow &&  d\circ\Phi^*=\Phi^*\circ Q
\end{align}
As a matter of principle, any system of PDEs can be rewritten as an FDA ($=$sigma-model) at the price of introducing some auxiliary fields \cite{Barnich:2010sw}. Another useful statement is that the differential $Q$ encodes the local BRST cohomology \cite{Barnich:2009jy}. In fact, the FDA formulation of any (gauge) theory can be understood and constructed as a reduction of the jet-space extended BV-BRST formulation \cite{Barnich:2010sw,Grigoriev:2012xg}. 

As is well-known \cite{Alexandrov:1995kv}, locally, at a stationary point (where $Q$ vanishes), the Taylor coefficients of $Q$ encode the structure maps of an $L_\infty$-algebra. In conventional gauge and gravity theories, the $L_\infty$-algebra is non-negatively graded (the corresponding maps are differential forms) and the unary maps, i.e. $Q^A_{B}$, can be made to vanish (by going to the minimal model). Therefore, the differential starts with $Q^A_{BC}$ that, as can be checked, defines some graded Lie algebra as a consequence of $Q^2=0$. 

In the higher-spin case, the spectrum of forms consists of one-forms and zero-forms \cite{Vasiliev:1988sa}. One-forms take values in a higher-spin algebra and are usually denoted $\omega$. Zero-forms take values in a certain module of the algebra and are usually denoted $C$. Therefore, the equations read 
\besubeqs\label{eq:chiraltheory}
\begin{align} 
    d\omega&= \VV(\omega, \omega) +\VV(\omega,\omega,C)+\VV(\omega,\omega,C,C)+\ldots\,,\\
    dC&= \UU(\omega,C)+ \UU(\omega,C,C)+\ldots \,.
\end{align}
\esubeqs

As is clear from the discussion here-above, any field theory is encoded by some $L_\infty$-algebra (minimal and non-negatively graded). What is special about higher-spin gravities is that they seem to favour associative structures over Lie structures. In particular, the underlying Lie algebras, which are encoded by $Q^A_{BC}$, always originate as commutator Lie algebras $\mathrm{Lie}(\hs)$ from some associative algebras, which we denote $\hs$. In addition, the AdS/CFT correspondence, motivates to consider $\mathrm{Lie}(\hs \otimes \mathrm{Mat}(M))$ on the same footing as $\mathrm{Lie}(\hs)$, i.e. one insists on having a higher-spin theory for the matrix extension of the same $\hs$-algebra as long as there is one for $\hs$. Physically, this implies that one can gauge some Yang-Mills symmetries in a given higher-spin gravity. This assumption, first made in \cite{Vasiliev:1988sa} to simplify the problem, leads to an important consequence. Roughly speaking, the commutator Lie algebra $\mathrm{Lie}(\hs \otimes \mathrm{Mat}(M))$ contains all of the information about the underlying associative algebra $\hs$ as long as $M$ can be arbitrary. This is a statement about symmetry/free theory. The implication for the full $L_\infty$-algebra is that it must arise from an $A_\infty$-algebra via the symmetrization map. 

Therefore, given some associative algebra $\hs$, a candidate for the role of a higher-spin symmetry, one should construct its $A_\infty$-extension (see the precise definitions below). Once such an $A_\infty$-algebra $\mathcal{A}$ is available, it can give rise to many theories. First of all, one can consider a family $\mathcal{A}\otimes \mathrm{Mat}(M)$ since any $A_\infty$-algebra can be tensored with an associative one. This family reproduces, upon the symmetrization map, the required matrix extension $\mathrm{Lie}(\hs \otimes \mathrm{Mat}(M))$. More generally, one can consider $\mathcal{A}\otimes B$ and choose the associative algebra $B$ so that the resulting theory has a physical interpretation in a given spacetime dimension. Tensoring the $A_\infty$-algebra of chiral higher-spin gravity with appropriate factors yields higher-spin theories in various dimensions, as shown in Table \ref{tab:theories}.
\begin{table}[]
    \centering
    \begin{tabular}{c|c|p{9cm}}
        dimension & tensor factor & theory\\ \hline
        $4$ & $A_1$ & chiral HiSGRA\\
        $4$ & $A_1\otimes \mathrm{Mat}(M)$ & chiral HiSGRA with Yang-Mills gauging\\
        $3$ & $\mathrm{Mat}_2$ & matter-coupled $3d$ HiSGRA with the free spectrum of \cite{Prokushkin:1998bq}\\
        $2$ & $\mathrm{Mat}_2$ & matter-coupled higher-spin extension of Jackiw-Teitelboim gravity of \cite{Alkalaev:2019xuv,Alkalaev:2020kut}
    \end{tabular}
    \caption{Various theories one can construct from an $A_\infty$-algebra $\mathcal{A}$ that underlies chiral higher-spin gravity. $A_1$ is the Weyl algebra on functions of two variables.}
    \label{tab:theories}
\end{table}

At the practical level, since $\omega$ and $C$ take values in a matrix algebra (with entries from $\hs$), they cannot be commuted and one has to preserve the order of the fields. In particular, $L_\infty$-vertices consist of several components that account for all possible orderings of the arguments. For example, the cubic vertex decomposes as follows:
\begin{align}
    \VV(\omega,\omega,C)\rightarrow \VV_1(\omega,\omega,C)+\VV_2(\omega,C,\omega)+\VV_3(C,\omega,\omega)    \,.
\end{align}
These three components illustrate why $A_\infty$-algebras provide a natural language for the vertices.

\subsection{A-infinity approach}
\paragraph{Initial data.} The $A_\infty$-algebra $\mathcal{A}$ underlying higher-spin gravity is defined on a graded vector space $V=V_{+1}\oplus V_0$ concentrated in two degrees.\footnote{A brief overview of $A_\infty$-algebras can be found in Appendix \ref{app:Ainfinity}. } The associative algebra $\hs$ occupies $V_{+1}$, while its bimodule $M$ occupies $V_0$, so that $V=\hs[1]\oplus M$. These data define an $A_\infty$-algebra whose only nonzero operations are the following bilinear maps:
\begin{align}
m_2(a,b)=a\star b\,,\qquad m_2(a,\beta)=a\circ \beta\,,\qquad m_2(\beta,a)=-\beta\circ a\,.\notag
\end{align}
Throughout, we denote algebra elements by $a,b,c,...$ and module elements by $\alpha,\beta,\gamma,...$, while $x, y, ...$ may stand for elements of either space. Associativity and the bimodule axioms are combined in the Maurer--Cartan equation $\gers{m_2,m_2}=0$:
\begin{align}
    m_2(m_2(x_1,x_2),x_3)+(-)^{|x_1|} m_2(x_1,m_2(x_2,x_3))&=0\,.
\end{align}
The algebra and the bimodule will soon be specified. We often write just $ab$, $a\alpha$, $\alpha{}a$ with the understanding that the argument types distinguish the algebra product from the left and right module actions.

\paragraph{The problem.} Our aim is to extend the $A_\infty$-structure $m_2$ by higher multilinear maps so that $m=m_2+m_3+m_4+...$ defines an $A_\infty$-algebra. Note that $|m_n|=-1$. At first order, this amounts to a cohomological problem. The adjoint action of $m_2$ with respect to the Gerstenhaber bracket defines the Hochschild differential $\delta_H \bullet=\gers{m_2,\bullet}$. Assuming that the first correction is $m_3$, first-order consistency requires $\delta_H m_3=0$, or explicitly
\begin{equation}
\begin{aligned}
\delta_H m_3(x_1,x_2,x_3,x_4)=&m_2(m_3(x_1,x_2,x_3),x_4)
 +(-1)^{|x_1|}m_2(x_1,m_3(x_2,x_3,x_4))\\
 &+m_3(m_2(x_1,x_2),x_3,x_4)
 +(-1)^{|x_1|}m_3(x_1,m_2(x_2,x_3),x_4)\\
 &+(-1)^{|x_1|+|x_2|}m_3(x_1,x_2,m_2(x_3,x_4))=0\,.
\end{aligned}
\end{equation}
This identity must hold for every choice of $x_i$ in $V_{-1}$ or $V_0$. The deformation $m_3$ is nontrivial if it cannot be written as a coboundary $\delta_H f$ of the form
\begin{equation}
\begin{aligned}
\delta_H f=m_2(f(x,y),z)+m_2(x,f(y,z))-f(m_2(x,y),z)-(-1)^{|x|}f(x,m_2(y,z))\,.
\end{aligned}
\end{equation}
Here, $f(\bullet,\bullet)$ denotes a bilinear cochain of degree zero. In the present setting, the cubic components that may be nonzero are
\begin{align*}
 &m_3(a,b,\alpha)\,,\quad m_3(a,\alpha,b)\,,\quad m_3(\alpha,a,b)\in A_{-1}\,,\\
 &m_3(a,\alpha,\beta)\,,\quad m_3(\alpha,a,\beta)\,,\quad m_3(\alpha,\beta,a)\in A_0\,.
\end{align*}
Using the argument labels and their order to distinguish the components, we write the first four equations of $\delta_H m_3=0$ in the form
\besubeqs\label{m3stasheff}
\begin{align}
 -a m_3(b,c,\alpha)+m_3(ab,c,\alpha)-m_3(a,bc,\alpha)+m_3(a,b,c\alpha)&=0\,,\\
 m_3(a,b,\alpha)c-a m_3(b,\alpha,c)+m_3(ab,\alpha,c)-m_3(a,b\alpha,c)-m_3(a,b,\alpha{}c)&=0\,,\\
 m_3(a,\alpha,b)c-a m_3(\alpha,b,c)+m_3(a\alpha,b,c)+m_3(a,\alpha{}b,c)-m_3(a,\alpha,bc)&=0\,,\\
 m_3(\alpha,a,b)c-m_3(\alpha{}a,b,c)+m_3(\alpha,ab,c)-m_3(\alpha,a,bc)&=0\,.
\end{align}
\esubeqs
The module-valued components satisfy a further $6$ equations. There are efficient algebraic methods, as well as explicit results, e.g. \cite{AFLS}, that allows one to compute the relevant Hochschild cohomology. The first order deformations are often unobstructed. However, this information by default does not come with any method to construct the deformation. 

In addition, not every choice of $m_n$ in the same equivalence class is physically admissible. Most representatives yield highly nonlocal interactions that are physically inadmissible. In other words, while every physical theory is encoded by some $L_\infty$-algebra, not every (representative of the same) $L_\infty$-algebra defines a physical theory.  

We therefore face two problems. (1) Construct representatives for $m_n$. (2) Adjust $m_n$ to make them physically admissible. It would have also been much better to understand which mathematical property is responsible for being physically admissible. (1)+(2) give an actual theory, e.g. chiral higher-spin gravity. With just (1) in our pocket, we have a strong homotopy algebra, but not a theory. Such a situation, which often occurs in the literature \cite{Vasiliev:1990cm}, was called formal higher-spin gravity in \cite{Sharapov:2019vyd}. One can also seek alternatives beyond field theory. For example, one can try to extract physical information (higher-spin invariant observables \cite{Sezgin:2011hq}, see e.g. \cite{Colombo:2012jx, Didenko:2012tv, Bonezzi:2017vha} for the successful realizations of this idea) without adjusting the structure maps to be admissible. 

\subsection{Initial data}
The discussion above is quite general and applies to all higher-spin gravities. We now restrict attention to the simplest initial data. Fortunately, the simplest initial data lead to some of the most interesting models.

\paragraph{Higher-spin algebra.} The higher-spin algebra is the smallest Weyl algebra $\hs=A_1^\hhbar$ with the parameter of noncommutativity denoted $\lambda$. It is an associative algebra generated by $\hat{y}_A$, $A,B,C,...=1,2$ that obey $[\hat y_A,\hat y_B]=-2\hhbar i \epsilon_{AB}$. Therefore, $\hat{y}^A$ are just the standard oscillators $a$, $a^\dag$ repackaged.\footnote{The concept of higher-spin algebras was introduced in \cite{Fradkin:1986ka} and a realization in terms of oscillators was proposed in \cite{Vasiliev:1986qx}. The latter immediately follows from the Dirac construction of free scalar and free fermion representations as even/odd Fock modules and from the Flato-Fronsdal theorem. However, the algebra we use here has an important parameter $\lambda$ that controls the cosmological constant. Such higher-spin algebras were introduced in \cite{Sharapov:2022awp,Sharapov:2022wpz}, see also \cite{Ponomarev:2022atv,Sharapov:2022faa} for the flat-space case.  } It is convenient to realize the product as the star-product on functions (symbols) $f(y^A)$ of a commutative variable $y^A$. The differential form of the star-product reads
\begin{align}\label{hsalgebra}
    (f\star g)&= \exp{i[p_{01}+p_{02}+\hhbar\, p_{12}]}f({y}_1)\, g({y}_2)\Big|_{{y}_i=0} \,,
\end{align}
where $p_0=-i y$, $p_i=\pl^{y_i}$, $p_{ij}=p_i\cdot p_j$, $a\cdot b=a^Ab_A$. Often-times we omit $i$ in the star-product, which also implies $p_0^A=y^A$. We also often omit $|_{y_i=0}$. The parameter $\lambda$ is related to the cosmological constant. At $\lambda=0$ the algebra becomes the  commutative algebra $\mathbb{C}[y^A]$.

From the $A_\infty$ vantage point, the star-product defines the algebra map, $m(a,b)=a\star b$. This leads to a bilinear vertex $\VV(\omega,\omega)=\omega\star \omega$ in the equations of motion.

\paragraph{Module.} The module structure is that of the dual bimodule $\hs^*$, which is canonically associated to any associative algebra. To read off the action, it is convenient to define a nondegenerate pairing 
\begin{align}
    \langle a|\alpha \rangle&=-\langle \alpha|a \rangle= \exp[p_{12}]\,a(y_1)\,\alpha(y_2) \big|_{y_i=0}\,.
\end{align}
This allows us to identify $\hs^*$ with $\hs$. The action on the dual bimodule is
\begin{equation}
    \begin{split}
        &m(a,\alpha)=+\exp{[\hhbar\, p_{01}+ p_{02}+p_{12}]}\, a({y}_1)\, \alpha({y}_2)\Big|_{{y}_i=0}\,,\\
        &m(\alpha,a)=-\exp{[p_{01}-\hhbar\, p_{02}-p_{12}]}\, \alpha({y}_1)\, a({y}_2)\Big|_{{y}_i=0}\,.
    \end{split}
\end{equation}
At $\lambda=1$ we have nothing but the twisted-adjoint action \cite{Vasiliev:1999ba}, $m(a,\alpha)=a\star \alpha$ and $m(\alpha,a)=-\alpha\star \tilde{a}$, where $\tilde{a}=\pi(a)=a(-y)$. At $\lambda=0$ the action also has a simple form: $y_A$ acts as $\pm \pl^y_A$. The corresponding $L_\infty$-map is obtained via symmetrization
\begin{align}
\UU(\omega,C)&=\UU_1(\omega,C)+\UU_2(C,\omega)\,, &&\begin{aligned}
m_2(\omega,C)&=\UU_1(\omega,C)\,,  \\ m_2(C,\omega)&=\UU_2(C,\omega)\,.
\end{aligned}
\end{align}

\paragraph{Cyclic A-infinity and dualities.} There are two types of maps in general: algebra-valued maps that have two arguments in the algebra ($\mathcal{V}$-vertices) and module-valued maps that have one argument in the algebra ($\mathcal{U}$-vertices). Since the module is the canonical dual bimodule, there is a natural pairing:
\begin{align}
\begin{aligned}
    \langle m(\alpha_1,...,\alpha_i,a,\alpha_{i+1},...,\alpha_j,b,\alpha_{j+1},...,\alpha_n)| \alpha_0\rangle\,,\\
    \langle a| m(\alpha_0,...,\alpha_i,b,\alpha_{i+1},...,\alpha_n)\rangle\,.
\end{aligned}
\end{align}
One can try to impose the cyclic symmetry. In other words, one can require all maps to come from a family of scalar-valued maps
\begin{align}
    S(\alpha_0, \alpha_1,...,\alpha_i,a,\alpha_{i+1},...,\alpha_j,b,\alpha_{j+1},...,\alpha_n)
\end{align}
that are cyclic in the graded sense:
\begin{equation}\label{eq:cyS-cyclicA}
 S_N(w_1,w_2,\ldots,w_{N+2})
 =(-1)^{|w_1|\sum_{r=2}^{N+2}|w_r|}
 S_N(w_2,\ldots,w_{N+2},w_1)\,.
\end{equation}
In the $A_\infty$ formulation, cyclicity relates many of the structure maps. These relations were called dualities in \cite{Sharapov:2022faa,Sharapov:2022awp}. We will discuss this in more detail later. The chiral vertices satisfy these dualities.

\section{Cubic and higher maps}
\label{sec:verticesreview}
In this section we recall the form of the vertices of Chiral HiSGRA, which were explicitly written down in \cite{Sharapov:2022awp,Sharapov:2022wpz,Sharapov:2022nps}. We begin with the cubic maps, which are written down explicitly as a useful example. At higher orders the simplest structure map corresponds to $m_{n+2}(a,b,\alpha_1,...,\alpha_n)$, which we call the seed, and one of the main results of the paper is that all other vertices reduce to this one. The seed determines the vertices of type $\VV(\omega,\omega,C,\ldots, C)$. While several terms contribute to vertices with $\omega$s separated by a number of $C$s, the structure map $m_{n+2}(a,b,\alpha_1,...,\alpha_n)$ is given by a single term. We will also often use a more detailed notation for the structure maps/vertices, e.g. $\VV_2(\omega,C,\omega)$, instead of just $m_3$, since the name $m_3$ is shared by $6$ different maps.

\subsection{Cubic vertices}
To better distinguish the arguments of the structure maps, we split the cubic vertices as
\begin{align}
&m_3(\bullet,\bullet,\bullet) && \Longleftrightarrow && \left\{\begin{aligned}
&\VV_1(\omega,\omega,C)+\VV_2(\omega,C,\omega)+\VV_3(C,\omega,\omega)\,,  \\
&\UU_1(\omega,C,C)+\UU_2(C,\omega,C)+\UU_3(C,C,\omega)   \,.
\end{aligned}\right.
\end{align}
The cubic vertices $\VV_{1,2,3}$ read \cite{Skvortsov:2022syz,Sharapov:2022awp}:
\begin{align*}
     \VV_1(\omega,\omega,C)&=+p_{12}\, \int_{\Delta_2}\exp[\left(1-u\right) p_{01}+\left(1-v\right) p_{02}+u p_{13}+v p_{23} +\hhbar (1+u-v) p_{12} ]\,, \\
     \VV_2(\omega,C,\omega)&=-p_{13}\, \int_{\Delta_2}\exp[\left(1-v\right) p_{01}+\left(1-u\right) p_{03}+v p_{12}-u p_{23}+\hhbar (1-u-v) p_{13}]\\
       &\phantom{=}\,-p_{13}\, \int_{\Delta_2}\exp[\left(1-u\right) p_{01}+\left(1-v\right) p_{03}+u p_{12}-v p_{23}+\hhbar (1-u-v) p_{13}]\,,
    \\
    \VV_3(C,\omega,\omega)&=+p_{23}\, \int_{\Delta_2}\exp[\left(1-v\right) p_{02}+\left(1-u\right) p_{03}-v p_{12}-u p_{13}+\hhbar (1+u-v) p_{23} ]\,.
\end{align*}
Here, $\Delta_2$ denotes the $2$-simplex $0\leq u\leq v \leq 1$. Starting in flat space forces us to retain all three orderings. The $\lambda$-deformation is then straightforward. One can also try to directly impose locality on the vertex for $\lambda=1$ as in \cite{Didenko:2018fgx}. Similarly, we have
\begin{align*}
    \UU_1&=p_{01} \int_{\Delta_2}\exp \left[\hhbar\left(1+u-v\right)   p_{01}+u p_{02}+\left(1-u\right) p_{03}+v p_{12}+\left(1-v\right) p_{13}\right]\,,\\
    \UU_2&=-p_{02} \int_{\Delta_2}\exp \left[\left(1-v\right) p_{01}+v p_{03}-\left(1-u\right) p_{12}+u p_{23}-\hhbar \left(1-u-v\right)  p_{02}\right]\\
    &\phantom{=}-p_{02} \int_{\Delta_2}\exp \left[\left(1-u\right) p_{01}+u p_{03}-\left(1-v\right) p_{12}+v p_{23}-\hhbar\left(1-u-v\right)  p_{02}\right]\,,\\
    \UU_3&= +p_{03} \int_{\Delta_2}\exp \left[\left(1-u\right) p_{01}+u p_{02}-\left(1-v\right) p_{13}-v p_{23}-\hhbar\left(1+u-v\right)   p_{03}\right]\,.
\end{align*}
The vertices are related by dualities \cite{Sharapov:2022faa,Sharapov:2022awp}:
\besubeqs
\begin{align}
    \UU_1(p_0,p_1,p_2,p_3)&=+ \VV_1(-p_3,p_0,p_1,p_2)\,,\\
    \UU_2(p_0,p_1,p_2,p_3)&=- \VV_2(-p_1,p_2,p_3,p_0)\,,\\
    \UU_3(p_0,p_1,p_2,p_3)&= -\VV_3(-p_1,p_2,p_3,p_0)\,.
\end{align}
\esubeqs
The dualities are natural conditions to be imposed (if possible) since for $\lambda=0$ the $C$-field clearly takes values in the dual module rather than in the twisted one. Indeed, define a nondegenerate pairing $B(a,\alpha)=\exp[p_{a\alpha}]a(y_a)\alpha(y_\alpha)|_{y_\bullet=0}$. The preceding relations fall into two families
\begin{align}
 B(V_1(a,b,\alpha),\beta)
 &=B(a,U_1(b,\alpha,\beta))=-B(b,U_3(\alpha,\beta,a))
   =B(V_3(\beta,a,b),\alpha)\,,\label{eq:cycdef-orbitA1}\\
 B(V_2(a,\alpha,b),\beta)
 &=B(a,U_2(\alpha,b,\beta))=-B(V_2(b,\beta,a),\alpha)
   =-B(b,U_2(\beta,a,\alpha))\,.\label{eq:cycdef-orbitA2}
\end{align}
Therefore, there are two orbits under the duality symmetry.
In the $A_\infty$-language one requires the algebra be cyclic. The duality symmetry came a bit as a surprise since there are no obvious reasons for it to be present. In particular, see Appendix \ref{subsec:dualitylocality}, the dualities do not imply locality. In this particular case of an $A_\infty$-algebra based on an associative one and its dual bimodule the cyclic algebra is called pre-Calabi-Yau \cite{kontsevich2021pre}. The dualities survive under the $\lambda$ deformation.

Since $\UU_{1,2,3}$ do not depend on $p_{23}$, $p_{13}$ and $p_{12}$, respectively, the vertices are local!  Again, a question arises: what is the algebraic characterization of locality? At least, in this case, it seems that the duality/cyclicity guides one to a local representative. However, they do not determine the representative uniquely, see Appendix \ref{subsec:dualitylocality}. On the other hand, if we combine locality, duality and keep the vertices proportional to same $p_{ij}$ then we get a unique representative.\footnote{The counterpart of this statement is true for the FFS-cocycle \cite{FFS}: it has a unique representative that is proportional to $p_{12}$.}

\subsection{Higher Maps: the seed vertex}
\begin{figure}
\begin{minipage}[c]{0.48\linewidth}
    \centering
\begin{tikzpicture}[scale=1.15,>=Latex,font=\small]

  \fill[blue!9]
    (0,0)--(2.3,0.4)--(3.2,1)--(3.7,2)--(4,4)--(4,0)--cycle;

  \draw[thin,black!25] (0,0)--(0,4)--(4,4);
  \draw[thin,black!25] (0,0)--(4,4);

  \draw[->,black] (0,0)--(4.7,0) node[right] {$v$};
  \draw[->,black] (0,0)--(0,4.7) node[above] {$u$};
  \node[below left] at (0,0) {$0$};
  \node[below] at (4,0) {$1$};
  \node[left] at (0,4) {$1$};

  \draw[->,very thick,blue!65!black]
    (4,4)--(4,0) node[midway,right] {$-\vec e_1$};
  \draw[->,very thick,blue!65!black]
    (4,0)--(0,0) node[midway,below=7pt] {$-\vec e_2$};

  \draw[->,red!70!black]
    (0,0)--(2.3,0.4) node[midway,above=3pt] {$\vec q_1$};
  \draw[->,red!70!black]
    (2.3,0.4)--(3.2,1) node[midway,above left] {$\vec q_2$};
  \draw[->,red!70!black]
    (3.2,1)--(3.7,2) node[midway,left=3pt] {$\vec q_n$};
  \draw[->,red!70!black]
    (3.7,2)--(4,4) node[midway,left=3pt] {$\vec q_N$};

  \foreach \x/\y in {0/0,2.3/0.4,3.2/1,3.7/2,4/4}
    \fill[red!70!black] (\x,\y) circle (1.4pt);
  \foreach \x/\y in {0/0,4/0,4/4}
    \fill[blue!65!black] (\x,\y) circle (1.5pt);
  \node at (3.65,0.55) {$A$};
  \node at (2.3,1.7) {$B$};

\end{tikzpicture}
\end{minipage}
\begin{minipage}[c]{0.48\linewidth}
    \caption{\label{fig:config} Configuration space: a convex polygon B and a swallowtail A. The swallowtail is built on $q_a=-\vec e_1$, $q_b=-\vec e_2$, $\vec q_1,\ldots, \vec q_n, \vec q_N$. The domain is a triangle with a convex ``pocket'' B removed. However, it is the area of the swallowtail $A$ that enters the formula as the coefficient of the $\lambda$-term. Note that a swallowtail is a maximally concave polygon, but it still has $3$ convex vertices, which is the minimal number. }
\end{minipage}
\end{figure}
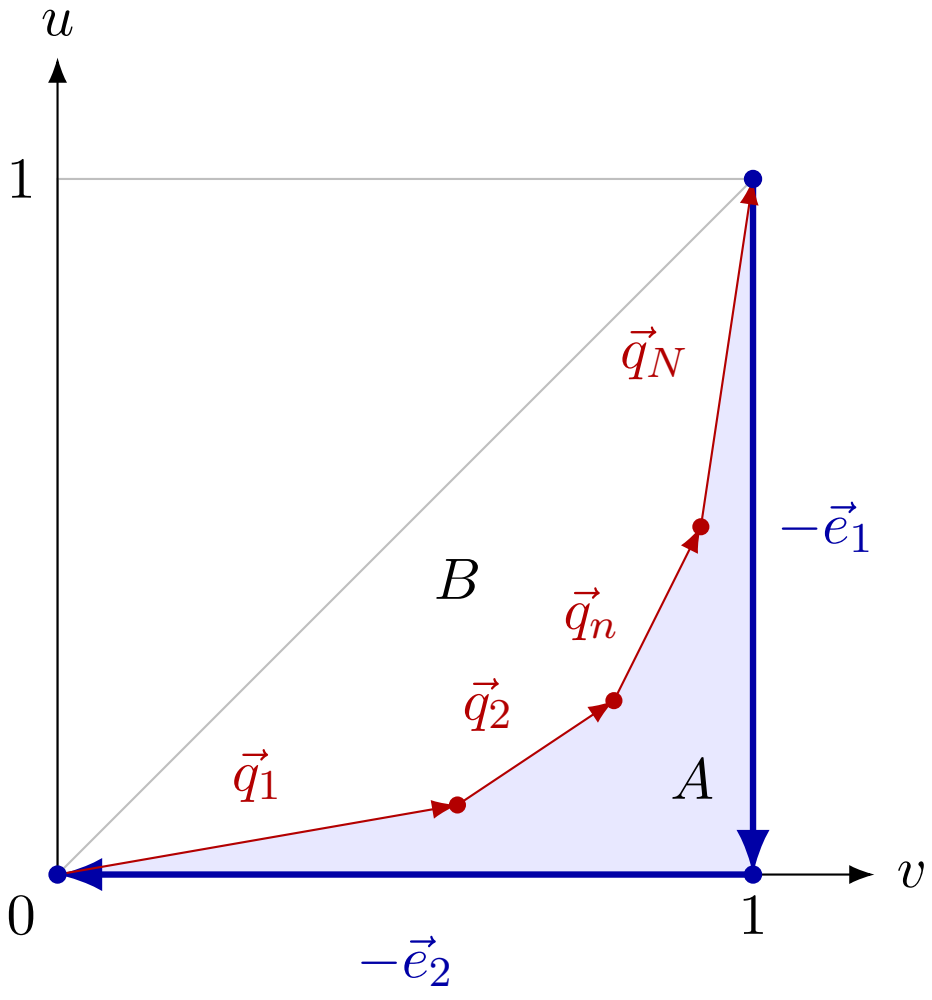

The symbol of the poly-differential operator that corresponds to the seed structure map $m_{n+2}(a,b,\alpha_1,...,\alpha_n)$ reads
\begin{align}\label{besttree}
\begin{aligned}
       G&=(p_{12})^n \int_{D_N} \exp\Big[ (1-\sum_i u_i) p_{01} +(1-\sum_i v_i) p_{02} +\sum_i u_i p_{1,i+2}+\sum_i v_i p_{2,i+2}+ \\
     &\qquad \qquad \qquad \qquad +\hhbar\, \Big(1+\sum_i (u_i-v_i) +\sum_{i,j} u_iv_j \sign(j-i) \Big ) p_{12} \Big]\,. 
\end{aligned}
\end{align}
Here the integral is over a certain compact domain $D_N$ in terms of $u_i$ and $v_i$, $i=1,...,N$, $N=n+1$. $N$ is the number of all module-valued arguments, including the one that the vertex can be contracted with. The sums $\sum_i$ run from $1$ to $n$. The integration domain is the space of maximally concave polygons, which we call swallowtails (see Figure \ref{fig:config}). Any such polygon corresponds to a string of vectors $Q=(\vec q_a,\vec q_b,\vec q_1,\ldots,\vec q_n,\vec q_N)$ with $\vec q_{a,b}$ connecting the three convex vertices. Their affine coordinates form a $2\times(N+2)$-matrix $Q$ with vanishing sum of columns (the polygon is closed). By $GL^+(2,\mathbb{R})$-transformations one can bring  $Q$  into the canonical form:
\begin{align}\label{Pmatrix}
    Q=\begin{pmatrix}
         -1 & 0 & u_1 & u_2 & \ldots & u_n & 1-\sum u_i \\
          0 & -1 & v_1 & v_2 & \ldots & v_n & 1-\sum v_i 
    \end{pmatrix}
\end{align}
It is related to the Grassmannian of two-planes. The closure of the polygon requires
\begin{align} \label{Dom1}
    u_1 + \dots + u_N = 1 =v_1 + \dots + v_N  \,.
\end{align}
and in the matrix above we solved $u_N=1-\sum_i u_i$, $v_N=1-\sum_i v_i$. The domain $D_N$ is\footnote{It makes sense to replace the adjacent inequalities with $u_i v_j-u_j v_i \leq 0$ for all $i<j$ since adjacent inequalities alone are insufficient in the presence of zero columns. }
\begin{align} \label{Dom3}
   0\leq  \frac{u_1}{v_1} \leq \frac{u_2}{v_2}\leq \dots \leq \frac{u_N}{v_N} \leq \infty\,.
\end{align}
We also require that 
\begin{equation}\label{Dom2}
    u_i\geq 0\,, \quad \mbox{and}\quad v_i\geq 0\,,\qquad i=1,\ldots,N\,.
\end{equation}
These conditions also imply that 
\begin{align} \label{Dom4}
    u_1 \leq v_1 \,, \quad v_N \leq u_N\,.
\end{align}
Let $A_{ij}$ denote the determinant of a $2\times2$ minor of $Q$ built from columns $i$ and $j$. Then the sum $|Q|=\sum_{i<j}A_{ij}$ is equal to twice the area of the swallowtail A. This is exactly the coefficient of the $\hhbar$-term in the exponent. 

\subsection{Higher Maps: other vertices}
\label{subsec:disk-recipe}
It is natural to express all vertices in the form that makes the dualities manifest. Take an oriented disk, see Figure \ref{fig:disk-two-regions}, with two algebra-valued boundary points $a,b$
joined by a diameter, and $N\geq1$ module-valued boundary points.
Join each module point to a distinct point of the diameter by a
nonintersecting line; all interior vertices are trivalent.
Mark the output point by an outward arrow for a module point on the
northern semicircle, or an inward arrow for an algebra point.
Here north is the semicircle traversed counterclockwise from $b$ to $a$.
The \emph{boundary order} is counterclockwise, starting immediately
after the marked point, which is therefore last; the \emph{bulk order}
labels the attached lines $1,\ldots,N$ along the diameter from $b$ to $a$.
For a fixed boundary order, sum over all such planar attachments.

Assign $q_i=(u_i,v_i)$ in bulk order and
$q_a=(-1,0)$, $q_b=(0,-1)$. Every diagram uses the seed domain $D_N$
and its measure $d\mu_N=\prod_{i=1}^{N-1}du_i\,dv_i$, with
$q_N=(1,1)-\sum_{i<N}q_i$; equivalently,
\begin{equation}\label{eq:disk-domain}
 u_i,v_i\geq0\,,\qquad \sum_{i=1}^N u_i=\sum_{i=1}^N v_i=1\,,
 \qquad \det(q_i,q_j)\leq0\quad(i<j)\,.
\end{equation}
The determinant inequalities include the boundary cases of the slope
ordering. For $N=1$ the domain is a point and the integral equals evaluation.
Arrange the vectors in \emph{boundary} order as the columns of $Q_D$.
In the same order form $P_D$, placing $(0,0)$ at $a,b$ and
$(p_{a,\alpha},p_{b,\alpha})$ at a module point $\alpha$.
Thus the column $q_i$ and the derivative column belonging to the
module point attached to line $i$ are paired. 
Write
\[
 Q_D=(q_{i_1},\ldots,q_{i_{N+2}})\,,
\]
where $(i_1,\ldots,i_{N+2})$ lists the labels
$\{a,b,1,\ldots,N\}$ in boundary order. Define
\begin{align}
    A_D&=\sum_{1\leq r<s\leq N+2}
       \det(q_{i_r},q_{i_s})\,,\\
 K_D&=(-1)^{m_D}p_{ab}^{N-1}
 \exp\!\left[\operatorname{Tr}(P_DQ_D^T)+\hhbar A_Dp_{ab}\right]\,,
\end{align}
where $m_D$ counts module points on the southern semicircle.
The scalar $S$-function is
\begin{equation}\label{eq:disk-S}
 S(w_1,\ldots,w_{N+2})
 =\sum_D\int_{D_N}d\mu_N\,
 \left.K_D\prod_{r=1}^{N+2}w_r(y_r)\right|_{y_1=\cdots=y_{N+2}=0}\,.
\end{equation}
The column chain of $Q_D$ is closed, and $A_D$ is twice its signed area.
In general it has two oppositely oriented concave regions, as illustrated
below. This planar polygon represents the configuration space;
the integration domain itself has dimension $2(N-1)$.

\begin{figure}[htbp]
\centering
\begin{minipage}[t]{.48\linewidth}
\centering
\begin{tikzpicture}[scale=.86,>=Latex,font=\small]
 \draw (0,0) circle (2);
 \draw[very thick,blue!65!black] (-2,0)--(2,0);
 \node[left] at (-2,0) {$a$}; \node[right] at (2,0) {$b$};
 \draw[red!70!black] (1.3,0)--(1.414,1.414);
 \draw[red!70!black] (-.45,0)--(-.65,1.891);
 \draw[red!70!black] (.45,0)--(.65,-1.891);
 \draw[red!70!black] (-1.3,0)--(-1.414,-1.414);
 \foreach \x in {-2,-1.3,-.45,.45,1.3,2}
   \fill[blue!65!black] (\x,0) circle (1.6pt);
 \foreach \x/\y in {1.414/1.414,-.65/1.891,.65/-1.891,-1.414/-1.414}
   \fill[red!70!black] (\x,\y) circle (1.6pt);
 \node[right] at (1.68,1.17) {$\alpha_1$};
 \node[above right] at (-.55,2.04) {$\alpha_2$};
 \node[below] at (.65,-2.06) {$\alpha_4$};
 \node[below left] at (-1.52,-1.52) {$\alpha_3$};
 \node[right] at (1.32,.52) {$q_1$};
 \node[right] at (.53,-.75) {$q_2$};
 \node[right] at (-.53,.75) {$q_3$};
 \node[left] at (-1.34,-.55) {$q_4$};
 \draw[->,thick] (1.414,1.414)--(1.94,1.94);
 \draw[->] (.8,-2.75)--(-.8,-2.75);
 \node[below=5pt] at (0,-2.75) {bulk ordering};
 \draw[->] (105:2.36) arc[start angle=105,end angle=153,radius=2.36];
 \node at (-.3,3.05) {boundary order};
\end{tikzpicture}
\end{minipage}\hfill
\begin{minipage}[t]{.49\linewidth}
\centering
\begin{tikzpicture}[scale=1.03,>=Latex,font=\small]
 \fill[blue!9] (0,2.4)--(1,2.6)--(2,4)--(2,2.4)--cycle;
 \fill[red!9] (2,2.4)--(2,0)--(2.8,1.8)--(4,2.4)--cycle;
\draw[->,black] (0,2.4)--(4.5,2.4) node[right] {$v$};
\draw[->,black] (0,2.4)--(0,4.6) node[above] {$u$};
 \draw[->,red!70!black] (0,2.4)--(1,2.6) node[midway,above] {$q_1$};
 \draw[->,red!70!black] (1,2.6)--(2,4) node[midway,left] {$q_3$};
 \draw[->,very thick,blue!65!black] (2,4)--(2,0)
   node[pos=.77,left] {$q_a$};
 \draw[->,red!70!black] (2,0)--(2.8,1.8) node[midway,right] {$q_4$};
 \draw[->,red!70!black] (2.8,1.8)--(4,2.4) node[midway,below] {$q_2$};
 \draw[->,very thick,blue!65!black] (4,2.4)--(0,2.4)
   node[pos=.75,below] {$q_b$};
 \node at (1.65,2.72) {$+$}; \node at (2.43,2.08) {$-$};
 \fill (2,2.4) circle (1.4pt);
\end{tikzpicture}
\end{minipage}
\caption{A disk diagram and its boundary-ordered polygon, shown for
four interlaced attachments: in bulk order the lines go north, south,
north, south. Arbitrary interlacings and numbers of lines are treated identically.
The boundary order is $(\alpha_2,a,\alpha_3,\alpha_4,b,\alpha_1)$,
so $Q_D=(q_3,q_a,q_4,q_2,q_b,q_1)$.
The right panel draws the cyclically equivalent chain
$(q_1,q_3,q_a,q_4,q_2,q_b)$; the southern lines occur in reverse bulk order. 
Signs refer to orientation in $(u,v)$ coordinates.}
\label{fig:disk-two-regions}
\end{figure}
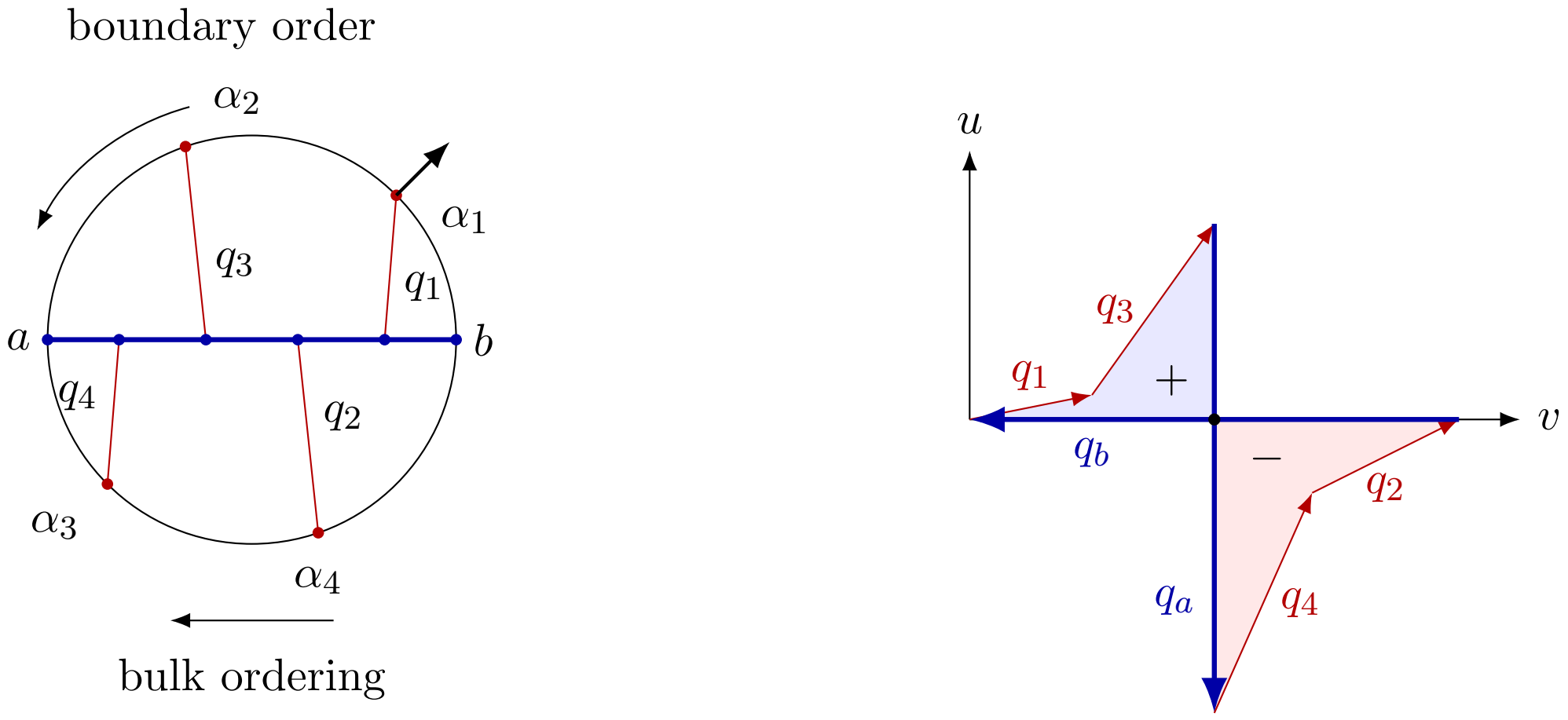

\begin{figure}
\centering
\begin{minipage}[t]{.48\linewidth}
\centering
\begin{tikzpicture}[scale=1.03,>=Latex,font=\small]
 \fill[blue!9] (0,2.4)--(1,2.6)--(2,4)--(2,2.4)--cycle;
 \fill[red!9] (2,2.4)--(2,0)--(2.8,1.8)--(4,2.4)--cycle;
\draw[->,black] (0,2.4)--(4.5,2.4) node[right] {$v$};
\draw[->,black] (0,2.4)--(0,4.6) node[above] {$u$};
 \draw[->,red!70!black] (0,2.4)--(1,2.6) node[midway,above] {$q_1$};
 \draw[->,red!70!black] (1,2.6)--(2,4) node[midway,left] {$q_3$};
 \draw[->,very thick,blue!65!black] (2,4)--(2,0)
   node[pos=.77,left] {$q_a$};
 \draw[->,red!70!black] (2,0)--(2.8,1.8) node[midway,right] {$q_4$};
 \draw[->,red!70!black] (2.8,1.8)--(4,2.4) node[midway,below] {$q_2$};
 \draw[->,very thick,blue!65!black] (4,2.4)--(0,2.4)
   node[pos=.75,below] {$q_b$};
 \node at (1.65,2.72) {$+$}; \node at (2.43,2.08) {$-$};
 \fill (2,2.4) circle (1.4pt);
\end{tikzpicture}
\end{minipage}
\begin{minipage}[t]{.49\linewidth}
\centering
\begin{tikzpicture}[scale=1.03,>=Latex,font=\small]
  \fill[blue!9]
    (0,0)--(1,.2)--(2.2,.8)--(3.2,2.2)--(4,4)--(4,0)--cycle;

  \draw[thin,black!25] (0,0)--(0,4)--(4,4);

  \draw[->,black] (0,0)--(4.7,0) node[right] {$v$};
  \draw[->,black] (0,0)--(0,4.7) node[above] {$u$};
  \node[below left] at (0,0) {$0$};
  \node[below] at (4,0) {$1$};
  \node[left] at (0,4) {$1$};

  \draw[->,very thick,blue!65!black]
    (4,4)--(4,0) node[midway,right] {$q_a$};
  \draw[->,very thick,blue!65!black]
    (4,0)--(0,0) node[midway,below=7pt] {$q_b$};

  \draw[->,red!70!black]
    (0,0)--(1,.2) node[midway,above=3pt] {$q_1$};
  \draw[->,red!70!black]
    (1,.2)--(2.2,.8) node[midway,above left] {$q_2$};
  \draw[->,red!70!black]
    (2.2,.8)--(3.2,2.2) node[midway,left=3pt] {$q_3$};
  \draw[->,red!70!black]
    (3.2,2.2)--(4,4) node[midway,left=3pt] {$q_4$};

  \foreach \x/\y in {1/.2,2.2/.8,3.2/2.2}
    \fill[red!70!black] (\x,\y) circle (1.4pt);
  \foreach \x/\y in {0/0,4/0,4/4}
    \fill[blue!65!black] (\x,\y) circle (1.5pt);
  \node at (3.5,.8) {$+$};
\end{tikzpicture}
\end{minipage}
    \caption{The domain for a generic vertex with module elements both in the south and in the north hemispheres is the same as for the seed vertex. This implies a certain correlation between the directions of vectors $q_i$ in the two concave regions, which is a consequence of them forming the total concave region on the right. The summation over all terms that contribute to a given structure map effectively removes the correlation between the two regions except that the total polygon needs to be closed. }
    \label{fig:placeholder}
\end{figure}
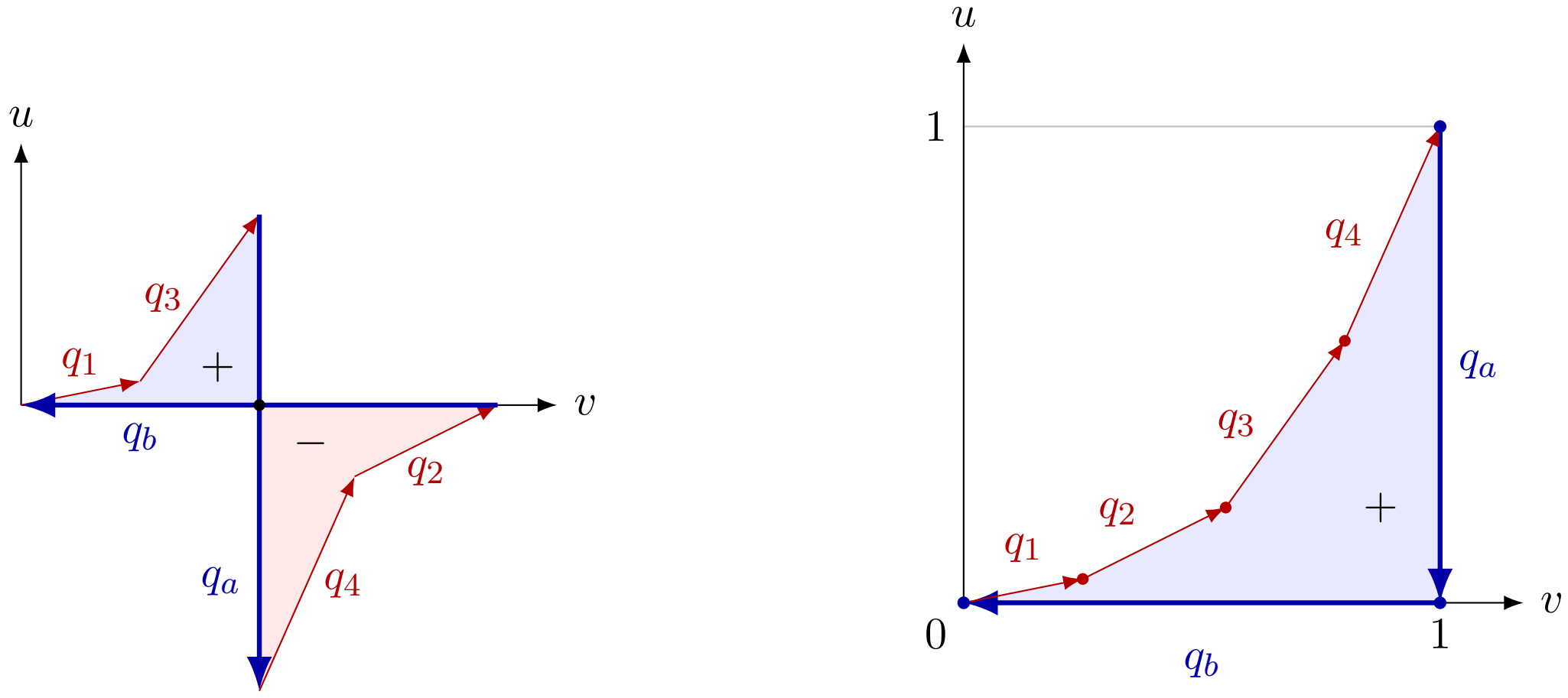

To extract a vertex, remove the marked argument using
$\langle f|C\rangle=\left.e^{p_{fC}}fC\right|_{y=0}
=-\langle C|f\rangle$, with $p_0^A=y^A$.
For a module output point $C_0$, or an algebra output point labelled $b$,
respectively, the rules at the level of symbols are
\begin{align}\label{eq:disk-extractA}
 S_N(\boldsymbol w,C_0)&=\langle\mathcal V(\boldsymbol w)|C_0\rangle\,, & 
 S_N(\boldsymbol w,b)&=\langle\mathcal U(\boldsymbol w)|b\rangle\,,
\end{align}
which implies at the level of symbols
\begin{equation}\label{eq:disk-extractB}
 {\mathcal V}(\boldsymbol w)
 =\left. S_N(\boldsymbol w,C_0)
   \right|_{p_{C_0}=-p_0}\,,
 \qquad
 {\mathcal U}(\boldsymbol w)
 =-\left. S_N(\boldsymbol w,b)
   \right|_{p_b=p_0}\,.
\end{equation}
In case we choose to remove the argument from the left we find
\begin{equation}\label{eq:disk-extractC}
 {\mathcal V}(\boldsymbol w)
 =\left. S_N(C_0,\boldsymbol w)
   \right|_{p_{C_0}=-p_0}\,,
 \qquad
 {\mathcal U}(\boldsymbol w)
 =\left. S_N(b,\boldsymbol w)
   \right|_{p_b=p_0}\,.
\end{equation}
All substitutions act on the entire kernel. In particular,
$p_{aC_0}\mapsto p_{0a}$, $p_{bC_0}\mapsto p_{0b}$, whereas
$p_{ab}\mapsto-p_{0a}$ when $b$ is removed; the latter changes both
the prefactor and the area term. Label the removed algebra endpoint $b$
to use the second rule; changing the cyclic order past one algebra
argument contributes the usual graded minus sign.
Thus $\mathcal V$ has two algebra and $N-1$ module inputs, while
$\mathcal U$ has one algebra and $N$ module inputs.
For the canonical disk with all module points north and $C_0$ last,
$N=n+1$ and the first rule reproduces the seed exactly.

Moving a module argument
through the cut produces no sign; moving an algebra argument past the
other algebra argument produces a minus sign. Consequently,
\begin{equation}\label{eq:cyS-cyclic}
 S_N(w_1,w_2,\ldots,w_{N+2})
 =(-1)^{|w_1|\sum_{r=2}^{N+2}|w_r|}
 S_N(w_2,\ldots,w_{N+2},w_1)\,.
\end{equation}
This is graded cyclicity, rather than ordinary cyclic invariance.

\section{Shuffle relations and Drinfeld twist}
\label{sec:newproperties}
Next, we show that the vertices are related by many more identities than the dualities already mentioned. These identities, called shuffle relations, imply at $\lambda=0$ that the $A_\infty$-algebra is $C_\infty$. Another result is that the $\lambda$-dependence is a simple deformation via a Drinfeld twist. We also discuss the implications of the fact that the configuration space is that of closed polygons. Lastly, we summarize all the known properties of the vertices. 

\subsection{Missing duality: Shuffle symmetries}
\paragraph{Observations.} Let us begin with some simple observations. At the cubic level the vertices form two orbits under the dualities. $\VV_1$ and $\VV_2$ belong to different orbits. The local vertex $\VV_2$ consists of two terms and $\VV_1$ is just one term. Each of the two terms of $\VV_2$ is pretty similar to $\VV_1$. At quartic order there are still two orbits. Here $\VV_1(\omega,\omega,C,C)$ consists of a single term, while $\VV_2(\omega,C,\omega,C)$ has three terms:\footnote{$\VV^{[k]}_{i;j}$ denotes the $j$-th term of the $i$-th vertex $\VV$ at order $k$.}
\[
\VV_2^{[3]}=\VV_{2;1}^{[3]}+\VV_{2;2}^{[3]}\,,
\qquad
\VV_2^{[4]}=\VV_{2;1}^{[4]}+\VV_{2;2}^{[4]}+\VV_{2;3}^{[4]}\,.
\]
One can make the following observation
\begin{equation}
\begin{aligned}
\VV_{2;1}^{[3]}(p_0,p_1,p_2,p_3)
 &=\VV_1^{[3]}(p_0-2\lambda p_3,p_3,p_1,p_2)\,,\\
\VV_{2;2}^{[3]}(p_0,p_1,p_2,p_3)
 &=-\VV_1^{[3]}(p_0,p_1,p_3,p_2-2\lambda p_3)\,.
\end{aligned}
\label{eq:tcq-cubic-termwise}
\end{equation}
At the quartic order we also have 
\begin{equation}
\begin{aligned}
&\VV_{2;1}^{[4]}(p_0,p_1,p_2,p_3,p_4)=-\VV_1^{[4]}(-p_4-2\lambda p_3,\,
                    p_3,p_1,\,-p_0-2\lambda p_1,\,p_2)\,,\\[2pt]
&\VV_{2;2}^{[4]}(p_0,p_1,p_2,p_3,p_4)=-\VV_1^{[4]}(p_0,p_1,p_3,p_2-2\lambda p_3,p_4)\,,\\[2pt]
&\VV_{2;3}^{[4]}(p_0,p_1,p_2,p_3,p_4)=-\VV_1^{[4]}(-p_2-2\lambda p_1,\,
                    p_1,p_3,\,p_4,\,-p_0)\,.
\end{aligned}
\label{eq:tcq-quartic-termwise}
\end{equation}
These relations acquire a more suggestive form for $\lambda=0$. 

\paragraph{Reversal.} There is one additional symmetry of the structure maps pointed out in \cite{Sharapov:2023erv}.    
Reflecting the integration domain across the line at an angle of $\pi/4$ gives further relations between vertices. For $\lambda\neq0$, reversing the order of the arguments must be accompanied by $\lambda \rightarrow -\lambda$. We use the subscript $\lambda$ to indicate the parameter value when needed:
\begin{align}
    m_{n,\lambda}(x_1,\ldots,x_n)=
(-1)^{n-1+\sum_{i<j}|x_i||x_j|}
m_{n,-\lambda}(x_n,\ldots,x_1)\,.
\end{align}
At $\lambda=0$, these relations give the usual reversal symmetry:
\begin{equation}
m_{n,0}(x_1,\ldots,x_n)
=(-1)^{\,n-1+\sum_{i<j}|x_i||x_j|}
m_{n,0}(x_n,\ldots,x_1)\,.
\label{eq:ctw-reversal}
\end{equation}
For the $\VV$-components this sign is minus at cubic order and plus
at quartic order:
\[
\VV_{3,\lambda=0}^{[3]}(\alpha ,a,b)=-\VV_{1,\lambda=0}^{[3]}(b,a,\alpha )\,,
\qquad
\VV_{6,\lambda=0}^{[4]}(\alpha ,\beta,b,a)=\VV_{1,\lambda=0}^{[4]}(a,b,\beta,\alpha )\,.
\]
The module-valued versions follow from cyclicity.

\paragraph{Shuffles.} For two nonempty tensor words $X,Y$, their graded shuffle
$X\amalg Y$ is the sum of all interlacings preserving the order
within each word, with the Koszul sign of each permutation.
The additional condition defining a $C_\infty$ structure inside
an $A_\infty$ structure is
\begin{equation}
\boxed{m_n(X\amalg Y)=0\,,\qquad |X|_{\mathrm{length}}+
 |Y|_{\mathrm{length}}=n\,.}
\label{eq:ctw-shuffle-condition}
\end{equation}
It is an additional symmetry condition on the operations, not a
replacement for their Stasheff equations. A \(C_\infty\)-algebra is an \(A_\infty\)-algebra with additional shuffle identities: it is the homotopy version of a commutative associative algebra. 

It is an observation of this paper that the shuffle relations \eqref{eq:ctw-shuffle-condition} are satisfied at $\lambda=0$. We delegate the proof to Appendix \ref{app:ShuffleProof}. Conditions
\eqref{eq:ctw-shuffle-condition} become relations between different
cyclic orderings of this tensor.  They are the graded counterparts
of the Kleiss--Kuijf shuffle relations familiar for cyclic
color-ordered quantities, see \cite{Bonezzi:2023xhn}. We see that it is important to set $\lambda=0$, a defect we will cure soon. Let us give some examples of the shuffle relations.

By cyclicity and the shuffle relations, one vertex, say $m(a,b,\alpha_1,...,\alpha_n)$, determines all the others at that order. Indeed, consider the shuffle of $(a,b,\alpha_1,...,\alpha_{n-1})$ and $\beta$. It contains the terms that are related to $m(a,b,\alpha_1,...,\alpha_{n-1},\beta)$ directly or via the dualities. It also contains a ``new'' vertex $m(a,\beta,b,\alpha_1,...,\alpha_{n-1})$, where one module element separates the two algebra elements. This allows us to solve for the latter. Next one considers the shuffle of $(a,b,\alpha_1,...,\alpha_{n-2})$ and $(\beta_1,\beta_2)$ to determine $m(a,\beta_1,\beta_2,b,\alpha_1,...,\alpha_{n-2})$ and so on. That there is just one vertex per each order in fields makes a lot of sense from the physics vantage point.

\paragraph{Cubic vertices.}   The cubic relation \eqref{eq:tcq-cubic-termwise} at $\lambda=0$ becomes
\[
\VV_{2,\lambda=0}^{[3]}(a,\alpha,b)
=\VV_{1,\lambda=0}^{[3]}(b,a,\alpha)-\VV_{1,\lambda=0}^{[3]}(a,b,\alpha)\,.
\]
Combining it with reversal gives ($\lambda=0$)
\begin{equation}
0=m_{3,0}(\alpha,a,b)+m_{3,0}(a,\alpha,b)+m_{3,0}(a,b,\alpha)=m_{3,0}\bigl(\alpha\amalg(a\otimes b)\bigr)\,.
\label{eq:ctw-cubic-shuffle}
\end{equation}
All three shuffle signs are positive because the module element $\alpha$ is even. 

\paragraph{Quartic order.} The quartic relation \eqref{eq:tcq-quartic-termwise}, after expressing its cyclically transported
seed terms with the same output, reads
\[
\VV_{2,\lambda=0}^{[4]}(a,\alpha,b,\beta)
=-\VV_{6,\lambda=0}^{[4]}(\alpha,\beta,b,a)
 -\VV_{1,\lambda=0}^{[4]}(a,b,\alpha,\beta)-\VV_{4,\lambda=0}^{[4]}(\alpha,a,b,\beta)\,.
\]
Using reversal once more at $\lambda=0$, we obtain
\begin{equation}
0=m_{4,0}(\alpha,a,b,\beta)+m_{4,0}(a,\alpha,b,\beta)+m_{4,0}(a,b,\alpha,\beta)+m_{4,0}(a,b,\beta,\alpha)
=m_{4,0}\bigl(\alpha\amalg(a\otimes b\otimes \beta)\bigr)\,.
\notag
\end{equation}
Thus the two and three seed contributions are exactly the other
terms of a three-term or four-term shuffle relation.
This explains how distinct cyclic orderings communicate:
cyclicity rotates a word, whereas shuffle vanishing imposes a
linear relation among several words. 

The remaining cubic and quartic shuffle conditions follow from
these identities, their relabelings, cyclicity and reversal.
At binary order, $\lambda=0$ gives the usual suspended
commutativity conditions
\[
m_{2,0}(a,b)-m_{2,0}(b,a)=0\,,\qquad
m_{2,0}(a,\alpha)+m_{2,0}(\alpha,a)=0\,,\qquad m_{2,0}(\alpha,\beta)=0\,.
\]

\paragraph{Symmetrization map.} It was observed in \cite{Sharapov:2022nps} that the symmetrization map that sends $A_\infty$ to $L_\infty$ gives vanishing maps at $\lambda=0$ provided there are no additional tensor factors. This property follows from the singleton shuffle relation.
Let $w=(w_1,\ldots,w_{r+1})$ be an ordered word containing
two algebra arguments and $r-1$ module arguments, and let $\alpha$
be one further module argument. Then
\begin{equation}\label{eq:slz-insertion}
 \sum_{j=0}^{r+1}
 m_{r+2,\lambda=0}(w_1,\ldots,w_j,\alpha,w_{j+1},\ldots,w_{r+1})=0\,.
\end{equation}
Each summand is a complete ordered vertex with two algebra
arguments and $r$ module arguments. All shuffle coefficients
are positive because $\alpha$ is even; the ordering-dependent signs
of the vertices are already included in $m_{r+2,0}$.

Now choose $\alpha=\alpha_r$ and
$w=(a,b,\alpha_1,\ldots,\alpha_{r-1})$.
Every permutation of $(w,\alpha)$ is uniquely obtained by permuting $w$
and then inserting $\alpha$ into one of its $n$ gaps. Moving the even
argument $\alpha$ produces no Koszul sign. Hence, the corresponding $L_\infty$-map vanishes
\begin{align}
 \ell_{n,\lambda=0}(w_1,\ldots,w_{n-1},\alpha)
 ={}&\sum_{\tau\in S_{n-1}}\epsilon(\tau;w)
     \sum_{j=0}^{n-1}
     m_{n,0}(w_{\tau(1)},\ldots,w_{\tau(j)},\alpha,
                   w_{\tau(j+1)},\ldots,w_{\tau(n-1)})\notag = 0\,.
\end{align}
There is no multiplicity factor: the decomposition counts each of the
$n!$ permutations exactly once. Therefore, all $L_\infty$-maps vanish at $\lambda=0$ unless there are tensor factors, i.e. we take $\mathcal{A}\otimes B$ for some associative (and sufficiently noncommutative) algebra $B$. For example, at cubic order the six terms separate into two vanishing
insertion sums:
\begin{align}
 \ell_{3,\lambda=0}^{\mathcal V}(a,b,\alpha)
 ={}&\bigl[m_{3,0}(a,b,\alpha)+m_{3,0}(a,\alpha,b)+m_{3,0}(\alpha,a,b)\bigr]\notag\\
    &-\bigl[m_{3,0}(b,a,\alpha)+m_{3,0}(b,\alpha,a)+m_{3,0}(\alpha,b,a)\bigr]
 =0\,.
\end{align}
The minus sign between the brackets comes from exchanging $a,b$;
there are no alternating signs inside either bracket.

The full module-shuffle identity gives a stronger intermediate result.
For a fixed order of $\alpha_1,\ldots,\alpha_r$ and $r\geq1$,
\begin{equation}\label{eq:slz-fixed-order}
 \sum_{k+m+l=r}
 m_{r+2,0}(\alpha_1,\ldots,\alpha_k,a,
       \alpha_{k+1},\ldots,\alpha_{k+m},b,
       \alpha_{k+m+1},\ldots,\alpha_r)=0\,.
\end{equation}
This is precisely the shuffle of $(a,b)$ with $(\alpha_1,\ldots,\alpha_r)$.
Thus cancellation holds even before summing over all module
permutations or antisymmetrizing $a,b$.

The case $r=0$ is separate, since there is no module to insert.
At $\lambda=0$ the algebra product is commutative:
\begin{equation}\label{eq:slz-binary-V}
 \ell_2^{\mathcal V,0}(a,b)=m_2^0(a,b)-m_2^0(b,a)=ab-ba=0\,.
\end{equation}

\paragraph{Implications for the equations of motion.} For the equations of motion, we tensor the $A_\infty$-algebra $\mathcal{A}$ with a suitable associative algebra $B$. Table \ref{tab:theories} lists the known examples of $B$. Note that an $A_\infty$-algebra can be tensored with any associative algebra. For the $4d$ chiral theory this additional factor $B$ is $A_1$.\footnote{In fact, it is more complicated than that since one has to project onto the even subalgebra/submodule.} On the
tensor product the ordered maps are
\begin{equation}\label{eq:slz-tensor-map}
 m_{n,0}^{B}(x_1\otimes b_1,\ldots,x_n\otimes b_n)
 =m_{n,0}(x_1,\ldots,x_n)\otimes b_1\cdots b_n\,.
\end{equation}
As a consequence of the shuffle relations, the $L_\infty$-maps can be expressed in terms of nested commutators in the $B$-factor. The physical content of the \(C_\infty\) relations is that the interactions depend on the spectator algebra $B$ through nested commutators. In other words, the vertices are expressible via the commutator Lie algebra $\mathrm{Lie}(B)$ of $B$, which is the content of the Kleiss--Kuijf relations for amplitudes.

\subsection{Cosmological constant via Drinfeld twist}
The cosmological constant leads to the ``area'' term in the exponent of all structure maps. Our observation is that the entire $\lambda$-dependent area factor can be generated by an
invertible differential operator (a twist) acting on the structure maps at $\lambda=0$. Indeed, on the symbol of an operation define, for each input slot $i$,
the commuting operators ($A/M$ means algebra/module slot)
\begin{equation}
\mathsf Q_i^A=
\begin{cases}
p_i^A\,,&\text{if slot $i$ belongs to }A\,,\\[2pt]
\displaystyle\partial_i^A
=\epsilon^{AB}\frac{\partial}{\partial p_i^B}\,,
 &\text{if slot $i$ belongs to }M\,,
\end{cases}
\qquad
K_{ij}:=\mathsf Q_i^A\mathsf Q_{jA}
=-\epsilon_{AB}\mathsf Q_i^A\mathsf Q_j^B\,.
\label{eq:ctw-generators}
\end{equation}
The module action satisfies
\[
\mathsf Q_i^A e^{a\cdot p_i}
=\epsilon^{AB}a^C\epsilon_{BC}\,e^{a\cdot p_i}
=-a^A e^{a\cdot p_i}\qquad(i\text{ a module slot})\,.
\]
Equivalently,
\begin{equation}
\begin{array}{c|c}
\text{colors of slots }(i,j)&K_{ij}\\ \hline
(A,A)&p_{ij}\\[2pt]
(A,M)&\displaystyle p_i^A\frac{\partial}{\partial p_j^A}\\[6pt]
(M,A)&\displaystyle -p_j^A\frac{\partial}{\partial p_i^A}\\[6pt]
(M,M)&\displaystyle
 -\epsilon^{AB}
 \frac{\partial}{\partial p_i^A}
 \frac{\partial}{\partial p_j^B}\,.
\end{array}
\label{eq:ctw-pair-operators}
\end{equation}
In particular, the sign in the last row is fixed by
\begin{equation}
K_{ij}e^{a\cdot p_i+b\cdot p_j}
=(a\cdot b)e^{a\cdot p_i+b\cdot p_j}
\qquad(i,j\text{ both module slots})\,.
\label{eq:ctw-MM-test}
\end{equation}
All $K_{ij}$ commute: a given slot carries either multiplication
operators or derivatives, never a mixture of the two.
Define
\begin{equation}
\boxed{
\mathcal T_n(\lambda)
=\exp\!\left(\lambda\sum_{1\le i<j\le n}K_{ij}\right)\,.
}
\label{eq:ctw-tensor-twist}
\end{equation}
It acts on input spinors only; its definition is the same at every
arity and in every ordering. For the symbols of the vertices, direct substitution gives
\begin{equation}
m_{n,\lambda}=\mathcal T_n(\lambda)m_{n,0}
\label{eq:ctw-source-twist}
\end{equation}
The formula includes all $V$- and $U$-components. For example, on the cubic word $AAM$ it says
\begin{equation}
\VV_{1,\lambda}^{[3]}(p_0,p_1,p_2,p_3)
=e^{\lambda p_{12}}
 \VV_{1,0}^{[3]}
 \bigl(p_0,p_1,p_2,p_3+\lambda(p_1+p_2)\bigr)\,.
\label{eq:ctw-cubic-twist}
\end{equation}
The module shift adds $\lambda(u-v)p_{12}$ to the exponent
of the triangular seed, while the multiplier contributes
$\lambda p_{12}$.  Together they give precisely
$\lambda(1+u-v)p_{12}$. The quartic seed makes the significance of the module--module
operator particularly clear:
\begin{equation}
\begin{aligned}
\VV_{1,\lambda}^{[4]}(p_0,p_1,p_2,p_3,p_4)
={}&e^{\lambda p_{12}}e^{\lambda K_{34}}\,
 \VV_{1,0}^{[4]}\bigl(p_0,p_1,p_2,p_3+\lambda(p_1+p_2),
 p_4+\lambda(p_1+p_2)\bigr)\,.
\end{aligned}
\label{eq:ctw-quartic-twist}
\end{equation}
In its integrand, the coefficients of $p_3$ and $p_4$ are
$u_1p_1+v_1p_2$ and $u_2p_1+v_2p_2$, respectively.
Equation~\eqref{eq:ctw-MM-test} therefore gives
\[
K_{34}\exp[u_1p_{13}+u_2p_{14}+v_1p_{23}+v_2p_{24}]
=p_{12}(u_1v_2-u_2v_1)
 \exp[u_1p_{13}+u_2p_{14}+v_1p_{23}+v_2p_{24}]\,.
\]
Combining the two shifts, the $AA$ multiplier and this
$MM$ contribution produces
\[
\lambda p_{12}
\bigl(1+u_1+u_2-v_1-v_2+u_1v_2-u_2v_1\bigr)\,,
\]
which is the entire quartic area polynomial.

\paragraph{Drinfeld twist.} This construction is an abelian Drinfeld twist.\footnote{Appendix \ref{app:Drinfeld} briefly reviews the Drinfeld twist using the Moyal-Weyl star-product as an example.} Indeed, 
let $\mathfrak t$ be the abelian Lie algebra generated by the two
even translation generators $t^A$.  They act on $A$ by
translations and on $M$ by the dual action.
The latter means explicitly
\[
\langle t^A a,\alpha\rangle+\langle a,t^A \alpha\rangle=0\,.
\]
Their action by precomposition on symbols is exactly
\eqref{eq:ctw-generators}. To be precise,
\begin{align}\label{taction}
    (t_A a)(y)&=\frac{\partial a(y)}{\partial y^A}\,,
& (t_A \alpha)(y)&=-y_A\alpha(y)\,, \qquad a\in A\,,\quad \alpha\in M\,.
\end{align}
Put
\[
r=t^A\otimes t_A=-\epsilon_{AB}t^A\otimes t^B\,,\qquad
\mathcal J_\lambda=e^{\lambda r}\,,
\qquad
\Delta t^A=t^A\otimes1+1\otimes t^A\,.
\]
Because the generators commute and have primitive coproduct,
\begin{equation}
(\mathcal J_\lambda\otimes1)(\Delta\otimes1)\mathcal J_\lambda
=(1\otimes\mathcal J_\lambda)(1\otimes\Delta)\mathcal J_\lambda
=e^{\lambda(r_{12}+r_{13}+r_{23})}\,.
\label{eq:ctw-twist-cocycle}
\end{equation}
Here $r_{ij}$ means $r$ acting on tensor factors $i,j$.
This is the abelian Drinfeld twist identity, with a choice of
sign for the deformation parameter. The $A_\infty$ maps are deformed as follows 
\begin{equation}
 \mathcal J_n(\lambda)
 =\exp\!\left(\lambda\sum_{1\leq i<j\leq n}
                       t_{(i)}^B t_{(j)B}\right)\,,
 \qquad m_{n,\lambda}=m_{n,0}\circ\mathcal J_n(\lambda)\,.
\end{equation}
or explicitly
\begin{equation}
\quad
 m_{n,\lambda}(x_1,\ldots,x_n)
 =m_{n,0}\!\left(
 \mathcal J_n(\lambda)
 [x_1\otimes\cdots\otimes x_n]\right)\,.
 \quad
 \label{eq:tis-evaluation}
\end{equation}
In the language of the corresponding symbols we have exactly
\begin{equation}
 \operatorname{symb}\!\left(m_{n,0}\circ\mathcal J_n(\lambda)\right)
 ={\exp\!\left(\lambda\sum_{i<j}K_{ij}\right)}
 \operatorname{symb}(m_{n,0})\,.
 \label{eq:tis-symbol-bridge}
\end{equation}

The $\lambda=0$ operations are equivariant for this action.
This can be checked directly from their exponents: for any vertex the coefficients multiplying all module spinors
sum to the sum of its algebra spinors, see e.g. \eqref{besttree}.
Equivariance means that acting on the output of an inserted
operation is equivalent to the sum of the actions on its inputs.
Thus, in a nested composition, the twist factors between the
outer inputs and the inserted output become the corresponding
factors between all original inputs.
Equation~\eqref{eq:ctw-twist-cocycle} guarantees that either
parenthesization gives the same factor.
More explicitly, for equivariant cochains $f_r,g_s$ and any
permitted insertion slot $i$,
\begin{equation}
\mathcal T_{r+s-1}(\lambda)(f_r\circ_i g_s)
=\bigl(\mathcal T_r(\lambda)f_r\bigr)
 \circ_i\bigl(\mathcal T_s(\lambda)g_s\bigr)\,.
\label{eq:ctw-insertion-compatibility}
\end{equation}
The generators are even, so the insertion signs are unchanged. Consequently the twist transports the Stasheff equations consistently. 

Now, we can extend the shuffle relations to $\lambda\neq0$. If $\mathsf S_0$ is any graded shuffle-sum operator on kernels,
define
\begin{equation}
\mathsf S_\lambda
=\mathcal T_n(\lambda)\mathsf S_0\mathcal T_n(\lambda)^{-1}\,,
\qquad
\mathsf S_0m_{n,0}=0
\ \Longrightarrow\
\mathsf S_\lambda m_{n,\lambda}=0\,.
\label{eq:ctw-braided-shuffle}
\end{equation}
This is the precise braided $C_\infty$ interpretation. To give some examples, for two algebra inputs, $K_{AA}=p_{12}$ ($A$ for algebra). Thus
\begin{equation}\label{eq:dtp-binary-AA}
e^{\lambda K_{AA}}e^{p_{01}+p_{02}}
=e^{p_{01}+p_{02}+\lambda p_{12}}\,,
\end{equation}
which fixes the normalization and sign of the twist. Therefore, the Drinfeld twist we use is exactly the one that yields the Moyal-Weyl star-product, see Appendix \ref{app:Drinfeld}. 
For the module actions one obtains, in the suspended convention,
\begin{align}\label{eq:dtp-binary-module}
e^{\lambda p_1^A\partial_{2A}}e^{p_{02}+p_{12}}
 &=e^{\lambda p_{01}+p_{02}+p_{12}}\,,\notag\\
e^{-\lambda p_2^A\partial_{1A}}\bigl(-e^{p_{01}-p_{12}}\bigr)
 &=-e^{p_{01}-\lambda p_{02}-p_{12}}\,.
\end{align}
This also checks that the module translation action has the correct sign. Lastly, it is easy to see that the pairing itself is twist-invariant. This also implies that all dualities survive the $\lambda$-deformation, which is already known. 

It is interesting that an apparently simple twist can change the ordinary relations substantially. A Drinfeld twist is not generally an ordinary field redefinition. It acts on tensor products of inputs and transports their exchange rule. In a minimal \(A_\infty\)-algebra, an ordinary invertible \(A_\infty\) transformation must identify the binary products through its arguments; it cannot turn a commutative product into a noncommutative one, which is exactly what the Drinfeld twist is doing.

\paragraph{Geometric interpretation.} Let us consider a general abelian twist induced by some commuting $t_I$, $I=1,\ldots,k$:
\begin{equation}
 r=\Theta^{IJ}t_I\otimes t_J\,,\qquad
 \Theta^{IJ}=-\Theta^{JI}\,,\qquad
 \beta(\xi,\eta):=\xi_I\Theta^{IJ}\eta_J\,.
 \label{eq:tcp-bilinear-form}
\end{equation}
It is instructive to realize the twist in terms of eigen functions of $t_I$. Consider simultaneous generalized
eigenvectors $t_Ix_i=\xi_{iI}x_i$. This is a spectral description,
not an assumption that the original polynomial spaces admit an
ordinary eigenbasis. In our realization, algebra translations have
exponential eigenfunctions $\exp[y\cdot \xi]$, while the module action $t_A=-y_A$
has distributional eigenvectors $\delta^2(y+\xi)$ supported at $y_A=-\xi_A$.

On a tensor of eigenvectors, the twist is multiplication by
\begin{equation}
 \mathcal J_N(\lambda)(x_1\otimes\cdots\otimes x_N)
 =E_\lambda(\boldsymbol\xi)\,
  x_1\otimes\cdots\otimes x_N\,,
 \qquad
 E_\lambda(\boldsymbol\xi)=e^{\lambda\Phi_\Theta(\boldsymbol\xi)}\,,
 \quad
 \Phi_\Theta(\boldsymbol\xi)
 =\sum_{1\leq i<j\leq N}\beta(\xi_i,\xi_j)\,.
 \label{eq:tcp-universal-factor}
\end{equation}
The phase $\Phi_\Theta(\boldsymbol\xi)$ can be interpreted as an oriented ``area'' of a polygon. It is well-defined whenever it is closed, i.e. $\sum \xi_i=0$. The closure is exactly the condition for a scalar-valued map (e.g., the master action $S(x_1,...,x_n)$, from which all structure maps can be obtained) to be equivariant. In general, we have
\begin{equation}
 t_I m_{n,\lambda}(x_1,\ldots,x_n)
 =P_I m_{n,\lambda}(x_1,\ldots,x_n)\,,
 \label{eq:tcp-output-charge}
\end{equation}
where $P=\sum_{i=1}^{n}\xi_i$ is the output eigenvalue.

\subsection{Reversal symmetry from Shuffles}
The reversal symmetry discussed earlier is a consequence of the shuffle relations. For example, at the cubic order the two shuffle identities
\begin{align}
 0=m_{3,0}\bigl(a\amalg(b\otimes \alpha )\bigr)
 &=m_{3,0}(a,b,\alpha )-m_{3,0}(b,a,\alpha )
   -m_{3,0}(b,\alpha ,a)\,,
 \label{eq:shrev-cubic-a}\\
 0=m_{3,0}\bigl(\alpha \amalg(b\otimes a)\bigr)
 &=m_{3,0}(\alpha ,b,a)+m_{3,0}(b,\alpha ,a)
   +m_{3,0}(b,a,\alpha )
 \label{eq:shrev-cubic-u}
\end{align}
already suffice.  In the first line, moving $a$ past $b$
produces a minus sign; moving it past the even element $\alpha$
produces no further sign.  In the second line, all signs are
positive because $\alpha$ is even.  Adding the two equations gives
\begin{equation}
m_{3,0}(\alpha ,b,a)=-m_{3,0}(a,b,\alpha )\,.
 \label{eq:shrev-cubic-reversal}
\end{equation}
Equivalently, after exchanging the names $a,b$,
\begin{equation}
 \VV_{3,0}^{[3]}(\alpha ,a,b)=-\VV_{1,0}^{[3]}(b,a,\alpha )\,.
 \label{eq:shrev-cubic-components}
\end{equation}
If $F=\VV_{1,0}^{[3]}$, the corresponding operator-symbol equation is
\begin{equation}
 \VV_{3,0}^{[3]}(p_0,p_1,p_2,p_3)
 =-F(p_0,p_3,p_2,p_1)\,.
 \label{eq:shrev-cubic-symbol}
\end{equation}

\paragraph{The general reversal identity.}
For arbitrary homogeneous inputs 
we have
\begin{equation}
 m_{n,0}(x_1,\ldots,x_n)
 =(-1)^{\,n-1+\sum_{i<j}|x_i||x_j|}
  m_{n,0}(x_n,\ldots,x_1)\,.
 \label{eq:shrev-general-reversal}
\end{equation}
Here the sum in the exponent records the sign from reversing
the order of all homogeneous inputs. For a proof, include the empty tensor $1$ and equip the tensor
space with the graded shuffle product and deconcatenation
coproduct.  The latter splits a tensor into a prefix and a
suffix in every possible position.  The corresponding
antipode is the signed reversal
\begin{equation}
 S(1)=1\,,\qquad
 S(x_1\otimes\cdots\otimes x_n)
 =(-1)^{\,n+\sum_{i<j}|x_i||x_j|}
 x_n\otimes\cdots\otimes x_1\,.
 \label{eq:shrev-antipode}
\end{equation}
This is the usual shuffle-antipode formula, with the Koszul
sign for graded inputs. 
For a nonempty tensor $w=x_1\otimes\cdots\otimes x_n$, the
antipode identity is explicitly
\begin{equation}
 \begin{aligned}
 0={}&w+S(w)+\sum_{k=1}^{n-1}
 S(x_1\otimes\cdots\otimes x_k)
 \amalg(x_{k+1}\otimes\cdots\otimes x_n)\,.
 \end{aligned}
 \label{eq:shrev-antipode-identity}
\end{equation}
All terms have tensor length $n$.  Apply the linear map
$m_{n,0}$ to this equality.  Every term in the sum vanishes, since both shuffle factors
are nonempty.  Consequently,
\begin{equation}
 m_{n,0}(w)+m_{n,0}(S(w))=0\,.
 \label{eq:shrev-antipode-applied}
\end{equation}
Substitution of \eqref{eq:shrev-antipode} proves
\eqref{eq:shrev-general-reversal}, because $n+1$ and $n-1$
have the same parity.

\paragraph{The signs for $\VV$- and $\UU$-vertices.}
For an algebra-valued vertex there are two odd algebra
arguments and all remaining arguments are even.  Thus
$\sum_{i<j}|x_i||x_j|$ is odd, and
\begin{equation}
 m_{r+2,0}(\alpha_r,\ldots,\alpha_1,b,a)
 =(-1)^r m_{r+2,0}(a,b,\alpha_1,\ldots,\alpha_r)\,.
 \label{eq:shrev-V-sign}
\end{equation}
The same sign applies to any ordering containing two algebra
arguments.  In particular,
\begin{equation}
m_{4,0}(\beta,\alpha,b,a)=m_{4,0}(a,b,\alpha,\beta)\,,
 \label{eq:shrev-quartic-reversal}
\end{equation}
which is the quartic reversal symmetry of the $V$-vertices.
For a module-valued vertex there is only one odd algebra
argument, so the Koszul reversal sign is positive:
\begin{equation}
 m_{r+1,0}(\alpha_r,\ldots,\alpha_1,a)
 =(-1)^r m_{r+1,0}(a,\alpha_1,\ldots,\alpha_r)\,.
 \label{eq:shrev-U-sign}
\end{equation}
One can also verify the quartic $V$-relation directly, without
introducing the antipode.  In the following tensor identity,
juxtaposition denotes tensor concatenation only:
\begin{equation}
 ab\alpha\beta-\beta\alpha{}ba
 =a\amalg(b\alpha\beta)+(ba)\amalg(\alpha\beta)-(\alpha{}ba)\amalg \beta\,.
 \label{eq:shrev-quartic-tensors}
\end{equation}
For clarity, the three graded shuffles expand as
\begin{align}
 a\amalg(b\alpha\beta)&=ab\alpha\beta-ba\alpha\beta-b\alpha{}a\beta-b\alpha\beta{}a\,,\notag\\
 (ba)\amalg(\alpha\beta)&=ba\alpha\beta+b\alpha{}a\beta+b\alpha\beta{}a+\alpha{}ba\beta+\alpha{}b\beta{}a+\alpha\beta{}ba\,,\notag\\
 (\alpha{}ba)\amalg \beta&=\alpha{}ba\beta+\alpha{}b\beta{}a+\alpha\beta{}ba+\beta\alpha{}ba\,.
 \label{eq:shrev-quartic-expanded}
\end{align}
Applying $m_{4,0}$ kills the three terms on
the right, which gives
\eqref{eq:shrev-quartic-reversal}.

\subsection{Translation invariance}
In this section we show that the same abelian group of translations that generates the Drinfeld twist automatically leads to an additional symmetry of the structure maps. 

Let $\mathfrak t$ be an abelian Lie algebra and choose
a linear map $s\mapsto D_s$ from $\mathfrak t$ to degree-zero
unary endomorphisms $D_s$ of $V$.  Strict equivariance means
\begin{equation}
 [D_s,D_t]=0\,,\qquad [D_s,m_n]=0
 \quad\text{for all }s,t\in\mathfrak t\text{ and }n\geq1\,.
 \label{eq:invtrans-strict}
\end{equation}
The second equation is the ordinary derivation rule for each
multilinear operation:
\begin{equation}
 D_s m_n(v_1,\ldots,v_n)
 =\sum_{i=1}^n
 m_n(v_1,\ldots,D_s v_i,\ldots,v_n)\,.
 \label{eq:invtrans-leibniz}
\end{equation}
There are no extra signs in this formula because $D_s$ has degree
zero. 

Suppose $V$ carries the nondegenerate graded pairing that defines
cyclicity.  The additional requirement on the action is
\begin{equation}
 \langle D_s a,w\rangle+\langle a,D_s w\rangle=0\,.
 \label{eq:invtrans-pairing}
\end{equation}
Again there is no degree-dependent sign because $|D_s|=0$.
Combining \eqref{eq:invtrans-pairing} with
\eqref{eq:invtrans-leibniz} gives invariance of the ``master action'':
\begin{align}
 0={}&\langle D_s v_0,m_n(v_1,\ldots,v_n)\rangle+\sum_{i=1}^n
 \langle v_0,m_n(v_1,\ldots,D_s v_i,\ldots,v_n)\rangle\,.
 \label{eq:invtrans-cyclic-tensor}
\end{align}
Let us use the same abelian group \eqref{taction} that leads to the Drinfeld twist, which is just a group of translations in $\mathbb{R}^2$. In oscillator coordinates this becomes
\begin{equation}
 D_s^A a=s\cdot\partial_y a\,,
 \qquad D_s^M \alpha=(y\cdot s)\alpha\,.
 \label{eq:invtrans-oscillator-generators}
\end{equation}
Obviously, one can try to exponentiate the action of $D_s$, which gives
\begin{equation}
 (\tau_s^A a)(y)=a(y+s)\,,\qquad
 (\tau_s^M \alpha)(y)=e^{y\cdot s}\alpha(y)\,.
 \label{eq:invtrans-finite}
\end{equation}
For example, for the cubic vertex we find ($F$ is the symbol of $\mathcal{V}_{1,\lambda}(\omega,\omega,C)$)
\begin{equation}
 F_\lambda(p_0+s,p_1,p_2,p_3-s)
 =e^{s\cdot(p_1+p_2)}F_\lambda(p_0,p_1,p_2,p_3)\,.
 \label{eq:invtrans-symbol}
\end{equation}
Together with the already imposed linear symplectic action (in practice this means that the indices are contracted via $\epsilon^{AB}$), these
derivations form the affine symplectic Lie algebra
\begin{equation}
 \mathfrak{sp}(2)\ltimes\mathfrak t\,.
 \label{eq:invtrans-affine}
\end{equation}
Requiring all higher products to respect this action is therefore
an invariant strengthening of $\mathfrak{sp}(2)$-equivariance.

The translation symmetry is very useful since it eliminates one variable. Indeed, at the level of the integrand $K_D$ we have 
\begin{equation}
 K_D(p_a,p_b;\{p_i-s\}_{i=1}^{N})
 =e^{s\cdot(p_a+p_b)}
  K_D(p_a,p_b;\{p_i\}_{i=1}^{N})\,.
 \label{eq:sec-cyclic-symbol-shift}
\end{equation}
Let $\mathbf p_M$ denote the list of module \emph{input} spinors,
and let $\mathbf p_M-s$ mean that $s$ is subtracted from every entry.
Using $p_{C_0}=-p_0$ to extract an algebra output gives
\begin{equation}
\quad
 \mathcal V_\lambda(p_0+s,p_a,p_b;\mathbf p_M-s)
 =e^{s\cdot(p_a+p_b)}
  \mathcal V_\lambda(p_0,p_a,p_b;\mathbf p_M)\,.
 \quad
 \label{eq:sec-V-shift}
\end{equation}
For a module output, extraction uses $p_b=p_0$ and gives instead
\begin{equation}
\quad
 \mathcal U_\lambda(p_0,p_a;\mathbf p_M-s)
 =e^{s\cdot(p_a+p_0)}
  \mathcal U_\lambda(p_0,p_a;\mathbf p_M)\,.
 \quad
 \label{eq:sec-U-shift}
\end{equation}
The translation invariance of this kind is a simple consequence of the fact that the configuration space is that of closed polygons together with a particular way the coordinates of these polygons enter the exponential of the symbol. In \eqref{besttree}, for instance, shifting the module variables in $\sum_i u_i p_{ai}$ cancels the part of the output shift in $(1-\sum_i u_i)p_{01}$ that depends on the integration variables. This cancellation is already visible in \cite{Sharapov:2022awp}. While the translation symmetry is present in the vertices \cite{Sharapov:2022awp,Sharapov:2022wpz}, in a clean way it was identified in \cite{Didenko:2022qga}.

The algebra product already illustrates this symmetry. Pairing its output with an element of the dual module gives $\exp[p_{0a}+p_{0b}+\lambda p_{ab}]$. The shifted expression $\exp[(p_0+s)\cdot(p_a+p_b)+\lambda p_{ab}]$ differs from the original by the factor $\exp[s\cdot(p_a+p_b)]$. 
At cubic order the translation invariance eliminates one variable since the symbol $F$ is, in fact, a function of just three variables
\[
F_\lambda(p_0,p_1,p_2,p_3)=e^{p_{01}+p_{02}}f_\lambda(p_1,p_2,p_0+p_3)\,.
\]
If we also impose $sp(2)$-invariance (aka Lorentz invariance), the remaining function depends on just three scalar invariants:
\[
F_\lambda
=e^{p_{01}+p_{02}}\,
\phi_\lambda\!\left(
p_{12},\,p_{13}-p_{01},\,p_{23}-p_{02}
\right)\,.
\]
Note that the factorized vertices do not have the translation invariance. Also, the translation invariance favours locality as we see no $p_{03}$ in the vertex above, which implies no $p_{23}$ in $\UU_1(\omega,C,C)$ by the duality.

\paragraph{Redefinitions.} Let $G$ be an invertible degree-zero coalgebra map describing a
formal change of field variables. The transported structure and
symmetry are
\begin{equation}
 m'=GmG^{-1}\,,\qquad
 \mathcal D'_s=GD_sG^{-1}\,.
 \label{eq:invtrans-conjugation}
\end{equation}
They obey $[m',\mathcal D'_s]=0$ and
$[\mathcal D'_s,\mathcal D'_t]=0$.  A nonlinear $G$ generally
produces higher Taylor components in $\mathcal D'_s$.  Therefore
the existence of the symmetry survives the change of variables,
while its strict unary realization need not survive.
A sufficient condition for preserving the original translation invariance identity
is $GD_s=D_sG$.  In terms of a degree-zero generator $g$, with
$G=e^g$, this is ensured by
\begin{equation}
 [D_s,g]=0\quad\text{for every }s\in\mathfrak t\,.
 \label{eq:invtrans-redefinitions}
\end{equation}
For cyclic structures $G$ must additionally preserve the pairing;
for $C_\infty$ structures it must respect the shuffle structure.

What is important is that the translation invariance can be uplifted to higher maps once it is present for the lower ones. 
Indeed, for example, the cubic translation symmetry identities say that the relevant cubic maps
intertwine this action. Composing two intertwiners gives another
intertwiner: the two occurrences of the transformation on the
internal leg cancel. In terms of coderivations, strict
equivariance of $m_3$ gives
\begin{equation}
 \begin{aligned}
 \bigl[D_s,[m_3,m_3]\bigr]
 =[[D_s,m_3],m_3]+[m_3,[D_s,m_3]]=0\,.
 \end{aligned}
 \label{eq:AAAMMH-Jacobi-shift}
\end{equation}

\subsection{Properties of the chiral vertices}
With the results obtained in this section together with the earlier ones we believe that all ``interesting'' properties of the vertices have been revealed. Let us collect them below.

\begin{itemize}
    \item vertices are $sp(2)$-invariant, i.e. they depend on $p_{ij}=p_i \cdot p_j$, which is what local Lorentz symmetry implies;

    \item vertices do not have any $p_{ij}$ that contract any two module elements (zero-forms in the corresponding FDA); 

    \item $V$-vertices have $(p_{ab})^n$ as an overall factor, where $a$, $b$ correspond to the two one-forms and $n$ is the number of zero-forms;

    \item vertices are related by dualities, which implies that the $A_\infty$-algebra is cyclic. If we define the master action by
    \[
    S(x_1,\ldots,x_{n+1})
    =\langle m_n(x_1,\ldots,x_n),x_{n+1}\rangle\,,
    \]
    then cyclicity means
    \begin{equation}
    S(x_1,\ldots,x_{n+1})
    =(-1)^{|x_1|\sum_{j=2}^{n+1}|x_j|}
     S(x_2,\ldots,x_{n+1},x_1)\,.
    \label{eq:ctw-cyclic-conventionA}
    \end{equation} 

    \item duality excludes one more type of $p_{ij}$ from $V$. A term containing $p_{0i}$ with a zero-form in slot $i$ would, by $V-U$ duality, give a contraction between two zero-forms in $U$.

    \item at $\lambda=0$, the vertices satisfy the shuffle relations that define a $C_\infty$-algebra:
    \begin{equation}
    m_n(X\amalg Y)=0\,,\qquad |X|_{\mathrm{length}}+
     |Y|_{\mathrm{length}}=n\,.
    \label{eq:ctw-shuffle-conditionA}
    \end{equation}

    \item reversal symmetry (both at $\lambda=0$ and $\lambda\neq0$ where one also needs to flip $\lambda$)\footnote{At $\lambda=0$ this is in fact a simple consequence of the Shuffle symmetry.}
    \begin{equation}
    m_{n,\lambda}(x_1,\ldots,x_n)
    =(-1)^{\,n-1+\sum_{i<j}|x_i||x_j|}
    m_{n,-\lambda}(x_n,\ldots,x_1)\,.
    \label{eq:ctw-reversalA}
    \end{equation}

    \item there is an abelian Drinfeld twist that restores the $\lambda$-dependence 
    \begin{equation}
    m_{n,\lambda}=\mathcal T_n(\lambda)m_{n,0}    
    \label{eq:ctw-source-twistA}
    \end{equation}
    The strongest additional statement is that the twist transports the entire translation-equivariant deformation theory, including its obstruction equations, field redefinitions and homotopy transfer, not only the individual vertices.

    \item the vertices are equivariant under oscillator translations, which act contragrediently on the module. The transformations are $a(y)\rightarrow a(y+s)$, $\alpha(y)\rightarrow e^{y\cdot s} \alpha(y)$.\footnote{As shown below, this symmetry gives the differential its Alexander--Spanier form at $\lambda=0$.} Together with $sp(2)$, the translation generators form a symplectic analogue of the Poincar\'e algebra, $sp(2)\ltimes \mathbb{R}^2$. Another remark is that after an appropriate Fourier transform $\mathcal{F}$ of the module elements, the statement is just the usual translation invariance of the vertices under $a(y+s)$, $\mathcal{F}(\alpha)(y+s)$. These transformations exhaust all linear symmetries of the vertices.
    
\end{itemize}

Finally, duality, the shuffle relations and strict locality\footnote{``Strict locality'' is the absence of $p_{ij}$ that contract any two module arguments. For locality it is sufficient not to have such $p_{ij}$ in the exponent. } do not fix the vertices completely. However, if one adds on top the property that the vertices are proportional to $(p_{ab})^n$, then they are uniquely fixed. Namely, the space of coboundaries becomes trivial under such assumptions.

\section{From algebra to geometry}
\label{sec:planimetry}
Let us come back to the motivating example from the Introduction. The associativity of the star-product has a simple geometric interpretation: the area of a quadrilateral can be represented as the sum of the areas of two triangles obtained by cutting along the diagonal in two different ways since there are two diagonals. The Hochschild differential then goes over into the Alexander--Spanier one. On the other hand, the star-product is just the $m_2$-map of the $A_\infty$-algebra $\mathcal{A}$ for $\lambda\neq0$. The higher maps are defined in terms of swallowtails, which are maximally concave polygons. The swallowtail without any concave points is a fixed triangle and the corresponding structure map is the star-product. Can we express all $A_\infty$-relations as simple operations on polygons? How do the algebraic properties of the vertices appear in the geometry of the polygons? We will answer both questions using elementary plane geometry.

The plan for this section is to find the Alexander--Spanier frame for cubic vertices and find out what is the image of the chiral vertices. Next, it is crucial to extend this to quartic vertices, where a nontrivial source appears, $\gers{m_2,m_4}=-\tfrac12 \gers{m_3,m_3}$, which introduces a nonlinear structure in the AS-frame. Lastly, we extend the results to all orders.

\subsection{Chiral cubic vertices}

\subsubsection{Chiral cubic vertices, vanishing cosmological constant}
Since the cosmological constant can be introduced via the Drinfeld twist, we first consider the vertices at $\lambda=0$. It will still be instructive to come back to $\lambda\neq0$ since the problem is a bit singular at $\lambda=0$.  

Write $V_1,V_2,V_3$ for the symbols with input types $AAM$, $AMA$,
$MAA$, and $U_1,U_2,U_3$ for those with types $AMM$, $MAM$, $MMA$. We assume all the ``nice'' properties listed in the previous section and, most importantly: (a) the dualities; (b) the shuffle symmetries and we do not yet assume (c) the translation invariance. 
The assumed symmetries (a)-(b) reconstruct the vertices as
\begin{equation}\label{eq:flr-reconstruction}
\begin{aligned}
 V_1(p)&=f(p_0,p_1,p_2,p_3)\,,\\
 V_2(p)&=f(p_0,p_3,p_1,p_2)-f(p_0,p_1,p_3,p_2)\,,\\
 V_3(p)&=-f(p_0,p_3,p_2,p_1)\,,
\end{aligned} \qquad\qquad
\begin{aligned}
 U_1(p)&=f(-p_3,p_0,p_1,p_2)\,,\\
 U_2(p)&=V_2(-p_3,p_0,p_1,p_2)\,,\\
 U_3(p)&=-f(-p_2,p_3,p_0,p_1)\,.
\end{aligned}
\end{equation}
It is easy to see that the complete system for the ``seed'' $f$ is
\begin{subequations}\label{eq:flr-minimal}
\begin{align}
0={}&-e^{p_{01}}f(p_0,p_2,p_3,p_4)
 +f(p_0,p_1+p_2,p_3,p_4)\notag\\
 &-f(p_0,p_1,p_2+p_3,p_4)
 +e^{p_{34}}f(p_0,p_1,p_2,p_4)\,,
 \label{eq:flr-AAAM}\\
 f(p_0,p_1,p_2,p_3)&=-f(-p_3,p_2,p_1,-p_0)\,.
 \label{eq:flr-seed-duality}
\end{align}
\end{subequations}
The first equation is the $AAAM$ Stasheff identity; the second is
the compatibility of reconstruction with all cyclic dualities.
There is no further independent cubic Stasheff equation.

Indeed, at $\lambda=0$ the binary operation itself annihilates
graded shuffles, as does $m_3$. Their Gerstenhaber bracket
$R=[m_2,m_3]$ therefore also annihilates shuffles. If
$E(a,b,c;\alpha)=R(a,b,c,\alpha)$, the shuffle of $(a,b,\alpha)$ with $c$ gives
\begin{equation}\label{eq:flr-residual-reduction}
 R(a,b,\alpha,c)=-E(a,b,c;\alpha)+E(a,c,b;\alpha)-E(c,a,b;\alpha)\,.
\end{equation}
Further shuffles give the remaining algebra-valued components;
cyclic duality gives the module-valued ones. Equivalently, after
pairing the output, the two cyclic arrangements $AAAMM$ and
$AAMAM$ are related by \eqref{eq:flr-residual-reduction}.
This argument uses no translation identity. 

\paragraph{The Alexander--Spanier frame.}
The following change of cochain coordinates is invertible:
\begin{equation}\label{eq:flr-h-chart}
\begin{aligned}
 f(p)&=e^{p_{03}+p_{13}+p_{23}}
 h_{p_0+p_3}(p_0,p_0+p_1,p_0+p_1+p_2)\,,\\
 h_Q(x,y,z)&=e^{-x\cdot z-z\cdot Q}
 f(x,y-x,z-y,Q-x)\,.
\end{aligned}
\end{equation}
Substituting in \eqref{eq:flr-AAAM} gives, with $Q$ fixed,
\begin{equation}\label{eq:flr-D}
\begin{aligned}
 (D_Qh_Q)(x,y,z,w):={}&e^{-(y-x)\cdot Q}
 h_Q(x,x+z-y,x+w-y)\\
 &-h_Q(x,z,w)+h_Q(x,y,w)-h_Q(x,y,z)=0\,.
\end{aligned}
\end{equation}
which is an ``almost Alexander--Spanier'' differential. It is the first term that is ``anomalous''. 
The seed compatibility condition becomes
\begin{equation}\label{eq:flr-reflection-unrestricted}
 h_Q(x,y,z)=-e^{-(x+z)\cdot Q}
 h_{-Q}(x-Q,x+z-y-Q,z-Q)\,.
\end{equation}
Now impose the additional translation invariance
\begin{equation}\label{eq:flr-symbol-shift}
 f(p_0+t,p_1,p_2,p_3-t)
 =e^{t\cdot(p_1+p_2)}f(p_0,p_1,p_2,p_3)\,.
\end{equation}
In the $h$-coordinates this is precisely
\begin{equation}\label{eq:flr-h-shift}
 h_Q(x+t,y+t,z+t)=e^{-t\cdot Q}h_Q(x,y,z)\,.
\end{equation}
Take $t=y-x$. The first term of \eqref{eq:flr-D} then equals
$h_Q(y,z,w)$, and the complete system simplifies to
\begin{equation}\label{eq:flr-AS-system}
\boxed{\begin{aligned}
\dAS h_Q&=0\,,\\
 h_Q(x+t,y+t,z+t)=&e^{-t\cdot Q}h_Q(x,y,z)\,,\\
 h_Q(x,y,z)&=-h_{-Q}(-z,-y,-x)\,,
\end{aligned}}
\end{equation}
where the standard Alexander--Spanier differential is
\begin{align}\label{theasdifferential}
     (d_{\rm AS}h_Q)(x,y,z,w)
 =h_Q(y,z,w)-h_Q(x,z,w)+h_Q(x,y,w)-h_Q(x,y,z)\,.
\end{align}
Thus the shift law makes $(D_Qh_Q)$ \eqref{eq:flr-D} equal to the ordinary
Alexander--Spanier differential on this subspace.

\subsubsection{Chiral cubic vertices, nonvanishing cosmological constant}
Consider the case $\lambda\neq0$. We assume: (a) the dualities split vertices into two orbits, say $m_3(a,b,\alpha)$ and $m_3(a,\alpha,b)$; (b) the twisted/braided shuffle relations relate the two and we can assume that $m_3(a,b,\alpha)$ is the only independent data. 

Fix $\lambda\neq0$, and write $f(p_0,p_1,p_2,p_3)$ for the symbol of $m_3(a,b,\alpha)$. Write $V_1,V_2,V_3$ for the symbols of types
$AAM$, $AMA$, $MAA$. On these types the twist acts as
\begin{align}
 (\mathcal T_{AAM}(\lambda)F)(p)
 &=e^{\lambda p_{12}}F(p_0,p_1,p_2,p_3+\lambda(p_1+p_2))\,,\notag\\
 (\mathcal T_{AMA}(\lambda)F)(p)
 &=e^{\lambda p_{13}}F(p_0,p_1,p_2+\lambda(p_1-p_3),p_3)\,,\notag\\
 (\mathcal T_{MAA}(\lambda)F)(p)
 &=e^{\lambda p_{23}}F(p_0,p_1-\lambda(p_2+p_3),p_2,p_3)\,.
 \label{eq:cnr-three-twists}
\end{align}
Twisting the flat reconstruction
formulas therefore gives
\begin{equation}\label{eq:cnr-reconstruction}
\begin{aligned}
 V_1(p)&=f(p)\,,\\
 V_2(p)&=e^{2\lambda p_{13}}
 f(p_0,p_3,p_1,p_2-2\lambda p_3)
 -f(p_0,p_1,p_3,p_2-2\lambda p_3)\,,\\
 V_3(p)&=-e^{2\lambda p_{23}}
 f(p_0,p_3,p_2,p_1-2\lambda(p_2+p_3))\,.
\end{aligned}
\end{equation}
The assumed cyclic dualities then determine the symbols with input
types $AMM,MAM,MMA$:
\begin{equation}\label{eq:cnr-U}
\begin{aligned}
 U_1(p)&=f(-p_3,p_0,p_1,p_2)\,, &
 U_2(p)&=V_2(-p_3,p_0,p_1,p_2)\,, &
 U_3(p)&=-f(-p_2,p_3,p_0,p_1)\,.
\end{aligned}
\end{equation}
Consistency of all these dualities imposes a symmetry on the seed,
given below in a simpler form. 

\paragraph{The Alexander--Spanier frame.} Define the invertible change\footnote{The actual solution is the same $h_Q(x_0,x_1,x_2)$ as in the triangle-containment
subsection \ref{subsec:trianglecont} below.}
\begin{equation}\label{eq:cnr-AS-gauge}
\begin{aligned}
 f(p)&=e^{E_1(p)}
 h_Q\!\left(\frac{p_0}{\lambda},\frac{p_0}{\lambda}+p_1,
                  \frac{p_0}{\lambda}+p_1+p_2\right)\,,\\
 E_1(p)&=p_{01}+p_{02}+\lambda^{-1}p_{03}
          +\lambda p_{12}+p_{13}+p_{23}\,,\\
 Q&=p_0+\lambda p_1+\lambda p_2+p_3\,.
\end{aligned}
\end{equation}
Explicitly,
\[
 p_0=\lambda x_0\,,\qquad p_1=x_1-x_0\,,\qquad
 p_2=x_2-x_1\,,\qquad p_3=Q-\lambda x_2\,.
\]
This redefinition of the coordinates is singular at $\lambda=0$. The $AAAM$ equation for the seed $f$, which is nonsingular at $\lambda=0$, is
\begin{align}
0={}&-e^{p_{01}}f(p_0+\lambda p_1,p_2,p_3,p_4)
 +e^{\lambda p_{12}}f(p_0,p_1+p_2,p_3,p_4)\notag\\
 &-e^{\lambda p_{23}}f(p_0,p_1,p_2+p_3,p_4)
 +e^{p_{34}}f(p_0,p_1,p_2,p_4+\lambda p_3)\,.
 \label{eq:cnr-AAAM-symbol}
\end{align} 
Substitution of \eqref{eq:cnr-AS-gauge} removes a common nonzero
exponential and turns this equation into $d_{\rm AS}h_Q=0$, where the Alexander--Spanier (AS) differential acts as in \eqref{theasdifferential}. 
The label $Q$ is held fixed by this differential. Appendix \ref{app:completeLambdaCubic} treats the remaining Stasheff relations and shows that 
the necessary and sufficient conditions coincide with the flat-space conditions of \eqref{eq:flr-AS-system}.

The last equation in \eqref{eq:flr-AS-system} is the seed compatibility required by the assumed
dualities. Thus the remaining Stasheff conditions are the AS-closure and
the weighted translation law. Note that the appearance of the translation law was to be expected since the twisted shuffle relations originate from the same abelian group that generates the translation invariance.

\subsubsection{Triangle containment function}
\label{subsec:trianglecont}
We have just checked that both in the cases of $\lambda=0$ and $\lambda\neq0$, the complete system of equations that determine the cubic structure maps is equivalent to \eqref{eq:flr-AS-system}. Given that we already know possibly the best representatives, the chiral vertices, we can just read off $h_Q(a,b,c)$. It turns out that $h_Q(a,b,c)$ is closely related to the indicator function that checks whether a point belongs to a triangle with vertices $a^A,b^A,c^A$, which is the same as the indicator of the swallowtail with one concave vertex (the one that is indeed responsible for the cubic chiral vertices). 

\paragraph{The signed indicators $\Delta$ and $\Delta_Q$.} The parent function for everything below is the signed indicator\footnote{The same triangle indicator appeared in the higher-spin literature in \cite{Vasiliev:1989xz}. See also \cite{Vasiliev:1989yr,Vasiliev:1990vu}. Note, however, that this was done in the context of (nonlocal) factorized vertices and not the (local) chiral vertices. It seems that there exists a more general link between the Hochschild and Alexander--Spanier differentials that would apply to structure maps of all types (e.g. chiral and factorized), but we are not going to explore this possibility in the present paper. }
\begin{equation}
 \Delta(a,b,c)
 =\operatorname{sgn}\bigl((b-a)_A(c-a)^A\bigr)\,
 \boldsymbol{1}_{\{0\in\operatorname{int}\operatorname{conv}(a,b,c)\}}\,.
 \label{eq:delta:indicator}
\end{equation}
It checks whether the origin belongs to the triangle $a^A,b^A,c^A$. It returns $0$ if it does not and returns the orientation sign if it does. At the boundary, i.e. whenever the origin belongs to one of the edges, the value of the indicator is undefined (can be set to zero to avoid ambiguity), but this will not create any difficulties as we will need an integrated indicator. 

There is a more useful form of the indicator function. For real spinors, normalize the delta distribution by
\[
 \int d^2R\,\delta^{(2)}(R)\,\varphi(R)=\varphi(0)\,.
\]
It is easy to see that \cite{Vasiliev:1989xz}
\begin{equation}
 \Delta(a,b,c)
 =(b-a)_A(c-a)^A
 \int_{\substack{\beta,\gamma\geq0\\\beta+\gamma\leq1}}
 d\beta\,d\gamma\,
 \delta^{(2)}\!\bigl(a+\beta(b-a)+\gamma(c-a)\bigr)
 \label{eq:delta:barycentric}
\end{equation}
What we will actually need is the translated indicator function that does not make the origin feel special
\begin{align}
    \Delta_Q(a,b,c) ={\Delta}(a+Q,b+Q,c+Q)
\end{align}
This triangle containment function checks whether $-Q$ belongs to the triangle $(a,b,c)$:
\begin{align}
     \Delta_Q(a,b,c)=\operatorname{sgn}\bigl((b-a)_A(c-a)^A\bigr)\,
 \mathbf1_{\{-Q\in\operatorname{int}\operatorname{conv}(a,b,c)\}}\,.
\end{align}
The triangle containment function is alternating in $a,b,c$ and obeys
\begin{align}
 \Delta_R(-a,-b,-c)&=\Delta_{-R}(a,b,c)\,,\notag\\
 \Delta_R(a+t,b+t,c+t)&=\Delta_{R+t}(a,b,c)\,,\notag\\
 d_{AS}\Delta_R\equiv \Delta_R(b,c,d)-\Delta_R(a,c,d)
 +\Delta_R(a,b,d)-\Delta_R(a,b,c)&=0\,.
 \label{eq:cct-Delta-properties}
\end{align}
The last identity, which is very similar to the one for the star-product, follows from cancellation of the oriented triangle
boundaries: every edge occurs twice with opposite orientation.
For a point off the edges, the corresponding signed containment
numbers therefore sum to zero. This also proves the identity as
an equality of distributions in $R$. Therefore, $\Delta_R$ is an Alexander--Spanier cocycle, $d_{AS}\Delta_R=0$. 

\begin{figure}[htbp]
\begin{minipage}[c]{0.48\linewidth}
\centering
\begin{tikzpicture}[scale=0.8,line cap=round,line join=round,font=\large]
  \definecolor{supportblue}{HTML}{2869B8}
  \definecolor{supportorange}{HTML}{D47A1D}

  \coordinate (a) at (0,0);
  \coordinate (b) at (6,0);
  \coordinate (c) at (2.25,5.25);
  \coordinate (X) at (2,1.25);

  \fill[supportblue,opacity=.17] (a)--(X)--(c)--(b)--cycle;

  \draw[gray!50,dashed,line width=.7pt] (a)--(c);
  \draw[supportorange,line width=1.2pt] (b)--(c);
  \draw[supportblue,line width=1.2pt] (a)--(b);

  \draw[black,line width=1pt] (a)--(X)--(c);

  \foreach \p in {a,b,c}
    \fill[black] (\p) circle (2pt);
  \node[below left,inner sep=4pt] at (a) {$a$};
  \node[below right,inner sep=4pt] at (b) {$b$};
  \node[above,inner sep=5pt] at (c) {$c$};

  \filldraw[fill=supportblue,draw=white,line width=1pt]
    (X) circle (3.2pt);
  \node[below,text=supportblue,inner sep=5pt] at (X) {$X$};
\end{tikzpicture}
\end{minipage}
\begin{minipage}[c]{0.48\linewidth}
\caption{The triangle containment function $\Delta_{-X}(a,b,c)$ can also be interpreted as an indicator function of the simplest swallowtail with $a,b,c$ being the three convex vertices. }
\label{fig:swallowtail3}
\end{minipage}
\end{figure}
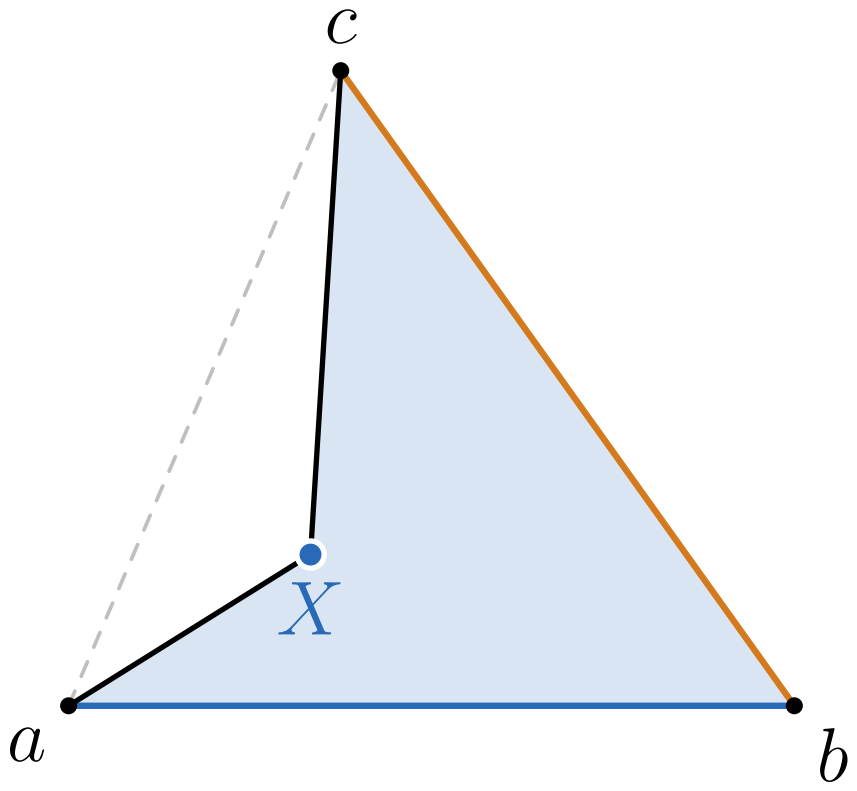
Lastly, let us note, see Figure \ref{fig:swallowtail3}, that $\Delta_{-X}(a,b,c)$ should better be interpreted as the indicator function of the swallowtail with just one concave vertex. In this degenerate case, the requirement for $X$ to be concave is equivalent to $X$ just being inside the triangle $a,b,c$.

\paragraph{Structure maps/vertices. } Let us recall that the symbol of $m_{3,\lambda}(a,b,\alpha)$ is
\begin{equation}\label{eq:cct-chiral-seed}
\begin{aligned}
 f_\lambda(p_0,p_1,p_2,p_3)
 ={}&p_{12}\int_{0\leq\sigma\leq\tau\leq1}
 d\sigma\,d\tau\,
 \exp\!\Bigl[(1-\sigma)p_{01}+(1-\tau)p_{02}\\
 &\hspace{24mm}+\sigma p_{13}+\tau p_{23}
       +\lambda(1+\sigma-\tau)p_{12}\Bigr]\,.
\end{aligned}
\end{equation}
In particular, $f_0|_{p_0=p_3=0}=p_{12}/2$. We can easily see that
\begin{equation}\label{eq:cct-h-ordered}
 h_Q(a,b,c)=(b-a)\cdot(c-a)
 \int_{0\leq\sigma\leq\tau\leq1}d\sigma\,d\tau\,
 e^{-[\sigma a+(\tau-\sigma)b+(1-\tau)c]\cdot Q}\,.
\end{equation}
It is $\lambda$-independent! The exact reconstruction formula, valid for every $\lambda$, is\footnote{To make contact with the previous section, for the chiral representative, $h_Q$ is exactly the
$\lambda$-independent triangle moment \eqref{eq:cct-h-ordered}:
using its translation law, \eqref{eq:cnr-AS-gauge} reduces to
\eqref{eq:cct-reconstruct}, since
$
 E_1(p)-\lambda^{-1}p_0\cdot Q
 =\lambda p_{12}+p_{13}+p_{23}
$.}
\begin{equation}\label{eq:cct-reconstruct}
 f_\lambda(p)
 =e^{\lambda p_{12}+p_{13}+p_{23}}
 h_{p_0+p_3+\lambda(p_1+p_2)}(0,p_1,p_1+p_2)\,.
\end{equation}
Expanding its exponential reproduces every term in
\eqref{eq:cct-chiral-seed}. Conversely, the same $h_Q$ can be
read directly from any member of the chiral family:
\begin{equation}\label{eq:cct-extract}
 h_Q(a,b,c)=e^{-a\cdot Q-\lambda(b-a)\cdot(c-a)}
 f_\lambda\bigl(Q-\lambda(c-a),\ b-a,\ c-b,\ 0\bigr)\,.
\end{equation}
This inverse formula uses the translation law of the triangle
integral and contains no inverse power of $\lambda$. 

The subscript of $h_Q$ is dual to the translation parameter of
$\Delta_R$. Using different letters for these two roles, their
relation is
\begin{equation}\label{eq:cct-moment}
\boxed{\begin{aligned}
 h_Q(a,b,c)
 &=-\int_{\mathbb R^2}d^2R\,e^{R\cdot Q}\Delta_R(a,b,c)
\end{aligned}}
\end{equation}
The symbol $f_\lambda$ of the structure map $m_3(a,b,\alpha)$ can be written as
\begin{equation}\label{eq:cct-vertex-indicator}
\begin{aligned}
 f_\lambda(p)=-\int d^2R\,
 \exp\!\Bigl[&R\cdot p_0+(R+p_1+p_2)\cdot p_3\\
             &+\lambda\bigl(p_{12}+R\cdot(p_1+p_2)\bigr)\Bigr]
 \Delta_R(0,p_1,p_1+p_2)\,.
\end{aligned}
\end{equation}
We see, as expected, that the $\lambda$-dependence decouples from the indicator into an overall exponential factor. One clear advantage of the AS-frame is that it knows nothing about $\lambda$. Taking the exponential moment of the identities  \eqref{eq:cct-Delta-properties} gives
\begin{equation}\label{eq:cct-h-properties}
\begin{gathered}
 h_Q(b,c,d)-h_Q(a,c,d)+h_Q(a,b,d)-h_Q(a,b,c)=0\,,\\
 h_Q(a+t,b+t,c+t)=e^{-t\cdot Q}h_Q(a,b,c)\,,\\
 h_Q(a,b,c)=-h_{-Q}(-c,-b,-a)\,.
\end{gathered}
\end{equation}
These are exactly the AS-closure, weighted
translation covariance and the seed duality. The previously
established reconstruction therefore supplies all six cubic
components and their Stasheff compatibility equations.

There is also a direct construction without distributions. Integrate
the closed two-form
\begin{equation}\label{eq:cct-two-form}
 \omega_Q(X)=\frac12e^{-X\cdot Q}\,dX^A\wedge dX_A
\end{equation}
over the oriented affine triangle $[a,b,c]$. Its pullback is
$(b-a)\cdot(c-a)e^{-X\cdot Q}d\alpha\wedge d\beta$, where
\begin{equation}\label{eq:cct-triangle-data}
 \Sigma_2:=\{(\alpha,\beta):\alpha,\beta\geq0\,,\ \alpha+\beta\leq1\}\,, \qquad  
 X(\alpha,\beta):=(1-\alpha-\beta)a+\alpha b+\beta c\,.
\end{equation}
The integral gives 
$h_Q(a,b,c)$. Stokes' theorem gives the AS-closure. More generally,
triangle integration of any two-form on the plane gives an AS-cocycle. Within this integration ansatz, requiring the weighted
translation law forces a density of the form
$c(Q)e^{-X\cdot Q}$, and seed duality requires $c(-Q)=c(Q)$.
The chiral normalization chooses $c(Q)=1$.

\subsection{Chiral quartic vertices}
Set $\lambda=0$ and impose (a) the dualities, (b) the shuffle relations and (c) translation invariance. These assumptions determine all other quartic vertices from the seed $m_4(a,b,\alpha,\beta)$. What is the smallest set of equations for the seed that implies all the remaining Stasheff relations? Define the operations
\[
 F(a,b,\alpha,\beta):=m_4(a,b,\alpha,\beta)\,,\qquad f(a,b,\alpha):=m_3(a,b,\alpha)\,,
 \qquad a,b\in A\,,\quad \alpha,\beta\in M\,.
\]
At the quartic level, it suffices to impose the $AAAMM$ and $AAMAM$ Stasheff relations. Let us consider the first one here and delegate the $AAMAM$-case to Appendix \ref{app:completeLambdaQuartic}. We will use index $i=1,2$ in the formulas below whenever they are true for both $AAAMM$ and $AAMAM$ cases. Let $p_1,p_2,p_3$ always denote algebra momenta and $u,v$ module momenta. The seed compatibility is
\begin{align}
    F(p_0,p_1,p_2,u,v)=F(-u,p_2,p_1,-p_0,v)
\end{align}
Let us use the translation invariance. It implies
\begin{equation}
 F(p_0+t,p_1,p_2,u-t,v-t)
 =e^{t\cdot(p_1+p_2)}F(p_0,p_1,p_2,u,v)\,.
\label{eq:qdAS-Ward}
\end{equation}
Consequently, with $\xi=p_0+u$ and $\eta=p_0+v$,
\begin{equation}
 F(p_0,p_1,p_2,u,v)
 =e^{p_0\cdot(p_1+p_2)}F(0,p_1,p_2,\xi,\eta)\,.
\label{eq:qdAS-reduction}
\end{equation}
The same shift covariance holds for the cubic insertion sources, since compositions of equivariant maps are equivariant. Let
$S_i$ denote the full sources for the $AAAMM$ and $AAMAM$ equations. The reduced version we will need is
\begin{equation}
 \mathcal S_1(p_1,p_2,p_3;\xi,\eta)=S_1(0,p_1,p_2,p_3,\xi,\eta)\,.
\end{equation}
The source is 
\begin{equation}
 \begin{aligned}
S_1(a,b,c,\alpha,\beta)
 ={}&\mathcal V_1(a,b,\mathcal U_1(c,\alpha,\beta))-\mathcal V_1(a,\mathcal V_1(b,c,\alpha),\beta)\,.
 \end{aligned}
 \label{eq:qmin-S1-operator}
\end{equation}
To build the source we introduce the sewing operation
\begin{equation}
 \mathcal C[A(r),B(z)]
 :=\left.e^{\epsilon^{AB}\partial_A^r \partial_B^z}
 A(r)B(z)\right|_{r=z=0}\,,
\label{eq:qdAS-sewing}
\end{equation}
with a fresh pair $r,z$ for each contraction. The reduced source is
\begin{align}
    \mathcal S_1&=
 \mathcal C[f(0,p_1,p_2,r),f(-\eta,z,p_3,\xi)]
 -\mathcal C[f(0,p_1,r,\eta),f(z,p_2,p_3,\xi)]\,,
 \label{eq:qdAS-S1}
\end{align}
After removing the common factor $e^{p_0\cdot (p_1+p_2+p_3)}$, the $AAAMM$ equation is
\begin{align}
0={}&-F(0,p_2,p_3,\xi,\eta)
 +F(0,p_1+p_2,p_3,\xi,\eta)\notag\\
 &-F(0,p_1,p_2+p_3,\xi,\eta)
 +e^{p_3\cdot\xi}F(0,p_1,p_2,\xi,\eta)
 +\mathcal S_1\,,
\label{eq:qdAS-first-reduced}
\end{align}
Set
\begin{equation}
 p_1=b-a\,,\qquad p_2=c-b\,,\qquad p_3=d-c\,,
 \qquad
 h^{(4)}_{\xi,\eta}(a,b,c)
 :=e^{-c\cdot\xi}F(0,b-a,c-b,\xi,\eta)\,.
\label{eq:qdAS-chart}
\end{equation}
The exact inverse, including the output dependence, is
\begin{equation}
 F(p_0,p_1,p_2,u,v)
 =e^{(p_1+p_2)\cdot u}
 h^{(4)}_{p_0+u,p_0+v}(0,p_1,p_1+p_2)\,.
\label{eq:qdAS-inverse}
\end{equation}
The redundant base point is
controlled by
\begin{align}
 h^{(4)}_{\xi,\eta}(a+t,b+t,c+t)
 &=e^{-t\cdot\xi}h^{(4)}_{\xi,\eta}(a,b,c)\,,
 \label{eq:qdAS-translation}\\
 h^{(4)}_{\xi,\eta}(a,b,c)
 &=h^{(4)}_{-\xi,\eta-\xi}(-c,-b,-a)\,.
 \label{eq:qdAS-reflection}
\end{align}
The second identity is the seed compatibility. No alternation
of $h^{(4)}$ or symmetry between $\xi$ and $\eta$ is assumed. At fixed $\xi,\eta$, define
\begin{equation}
\begin{aligned}
 (d_{\rm AS}h^{(4)})_{\xi,\eta}(a,b,c,d)
 ={}&h^{(4)}_{\xi,\eta}(b,c,d)
 -h^{(4)}_{\xi,\eta}(a,c,d)+h^{(4)}_{\xi,\eta}(a,b,d)
 -h^{(4)}_{\xi,\eta}(a,b,c)\,.
\end{aligned}
\label{eq:qdAS-d}
\end{equation}
Multiplication of the four linear terms in
\eqref{eq:qdAS-first-reduced} by $e^{-d\cdot\xi}$ gives,
in their displayed order,
\[
 -h^{(4)}(b,c,d)+h^{(4)}(a,c,d)
 -h^{(4)}(a,b,d)+h^{(4)}(a,b,c)
 =-d_{\rm AS}h^{(4)}\,.
\]
This is the entire reduction of the first differential. Define the AS-source, with its normalization fixed, by
\begin{equation}
 \mathcal J_{i;\xi,\eta}(a,b,c,d)
 :=e^{-d\cdot\xi}
 \mathcal S_i(b-a,c-b,d-c;\xi,\eta)\,.
\label{eq:qdAS-J}
\end{equation}
The resulting $AAAMM$-equation is exactly
\begin{equation}
\dAS h^{(4)}=\mathcal J_1\,.
\label{eq:qdAS-system}
\end{equation}
In order to evaluate the source we take $f$ in terms of $\Delta_R$-function to find
\begin{equation}
 \mathcal J_{i;\xi,\eta}(a,b,c,d)
 =\int_{\mathbb R^2}d^2X\int_{\mathbb R^2}d^2Y\,
 E_{\xi,\eta}(X,Y)K_i(a,b,c,d;X,Y)\,,
\label{eq:qdAS-source-integrals}
\end{equation}
where $E_{\xi,\eta}(X,Y)=e^{-X\cdot\eta-Y\cdot(\xi-\eta)}$ and
\begin{equation}
\begin{aligned}
 K_1={}&\Delta_{-X}(a,b,c)\Delta_{-Y}(X,c,d)-\Delta_{-X}(a,b,Y)\Delta_{-Y}(b,c,d)\,.
\end{aligned}
\label{eq:qdAS-K1}
\end{equation}
To summarize, the $AAAMM$ Stasheff relation can be massaged in such a way that the Hochschild differential goes over into the Alexander--Spanier one and the source can be expressed in terms of the oriented triangle indicator function.

\paragraph{Exactness of the source.} Consistency of \eqref{eq:qdAS-system} requires $\dAS \mathcal J_1=0$. To prove that a solution exists, we must also establish exactness, $\mathcal J_1=\dAS \bullet$.  Let us keep $X$, $Y$ as fixed labels and let $\dAS$ act on arguments $a,b,c,d$. We define
\begin{align}
 \alpha(a,b,c)& =\Delta_{-X}(a,b,c)\,, &
 \beta(a,b,c)&=\Delta_{-Y}(a,b,c)\,,\\
 \alpha_Y(a,b)&=\alpha(Y,a,b)\,, &
 \beta_X(a,b)&=\beta(X,a,b)\,.
\end{align}
Let us also introduce the cup product: given any two cochains $g$ and $k$ we define
\begin{align}
     (g\smile k)(x_0,\ldots,x_{r+s})=g(x_0,\ldots,x_r)k(x_r,\ldots,x_{r+s})\,,
\end{align}
It is associative, has the constant zero-cochain $1$ as its unit,
and satisfies the graded Leibniz rule
\begin{equation}
\dAS(g\smile k)=\dAS g\smile k+(-1)^r g\smile \dAS k\,.
\label{eq:cupAS-Leibniz}
\end{equation}
Thus cocycles multiply to cocycles,
and the product descends to cohomology. It is generally not
graded commutative on cochains. 

The cocycle identity implies $d_{\rm AS}\alpha_Y=\alpha$ and
$d_{\rm AS}\beta_X=\beta$. Let us split the source $K_1$ as follows
\begin{equation}
 \begin{aligned}
 A_{X,Y}(a,b,c,d)
 &:=\Delta_{-X}(a,b,c)\Delta_{-Y}(X,c,d)\,, &
 B_{X,Y}(a,b,c,d)
 &:=\Delta_{-X}(a,b,Y)\Delta_{-Y}(b,c,d)\,.
 \end{aligned}
\notag
\end{equation}
Then $K_1=A_{X,Y}-B_{X,Y}$. We have $A=\alpha\smile\beta_X$ and
$B=\alpha_Y\smile\beta$, since $\alpha(Y,a,b)=\alpha(a,b,Y)$.
The graded Leibniz rule gives $\dAS A=\dAS B=\alpha\smile\beta$ and, more strongly,\footnote{For an AS-cochain $F$ of degree $q\geq1$, define a homotopy ($\boldsymbol{Z}$ denotes other parameters, like $X,Y$ above)
\begin{equation}
 (H_tF)(a_0,\ldots,a_{q-1};\boldsymbol Z)
 :=F(t,a_0,\ldots,a_{q-1};\boldsymbol Z),
 \qquad
 d_{\rm AS}H_t+H_t d_{\rm AS}=\mathrm{id}.
 \label{eq:chiral-AS-contraction}
\end{equation} The potential is then $P=H_Y K_1$. }
\begin{align}
K_1& =\dAS P\,, & P(a,b,c;X,Y)&=\Delta_{-X}(Y,a,b)\Delta_{-Y}(X,b,c)
\end{align}
Consequently $\mathcal J_1=d_{\rm AS}\mathcal P$, with the explicit
(two-cochain) primitive
\begin{equation}
 \mathcal P_{\xi,\eta}(a,b,c)=
 \int d^2X\,d^2Y\,E_{\xi,\eta}(X,Y)
 \Delta_{-X}(Y,a,b)\Delta_{-Y}(X,b,c)\,.
\end{equation}

\paragraph{Solution.} The exactness of the source immediately gives the particular solution
\begin{equation}
\begin{aligned}
 h^{(4)}_{\xi,\eta}(a,b,c)
 =\int_{\mathbb R^2}d^2X\int_{\mathbb R^2}d^2Y\,
 &e^{-X\cdot\eta-Y\cdot(\xi-\eta)}\Delta_{-X}(Y,a,b)\Delta_{-Y}(X,b,c)\,.
 \end{aligned}
 \label{eq:qconv-h}
\end{equation}
Indeed, the phase contains no external AS-point, so
$d_{\mathrm{AS}}h^{(4)}_{\xi,\eta}=\mathcal J_1$ follows by passing the
finite alternating sum under the integral. One can also add a coboundary to $K_1$, which we avoid for now. The inverse AS-transformation is \eqref{eq:qdAS-inverse}. 
Finally, the symbol of the $m_4(a,b,\alpha,\beta)$ map is
\begin{equation}
\begin{aligned}
 F_*(p_0,p_1,p_2,p_3,p_4)=\int d^2X\,d^2Y\,
 &e^{-X\cdot p_0+(p_1+p_2-Y)\cdot p_3+(Y-X)\cdot p_4}\\[-2pt]
 &\times\Delta_{-X}(Y,0,p_1)
 \Delta_{-Y}(X,p_1,p_1+p_2)\,,
 \end{aligned}
 \label{eq:qconv-F}
\end{equation}
where the translation invariance was used to simplify the arguments of $\Delta$s. Indeed, one can set $a=0$ in $h^{(4)}_{\xi,\eta}(a,b,c)$ without losing any information due to \eqref{eq:qdAS-translation}. One can also see that \eqref{eq:qdAS-translation} and \eqref{eq:qdAS-reflection} are satisfied. Indeed, in the integral for
$h^{(4)}_{\xi,\eta}(a+t,b+t,c+t)$, make the change
$X'=X+t$, $Y'=Y+t$. It has unit Jacobian, and the indicator product satisfies
\[
 P(a+t,b+t,c+t;X+t,Y+t)=P(a,b,c;X,Y)\,.
\]
The phase transforms as
\[
 E_{\xi,\eta}(X+t,Y+t)
 =e^{-t\cdot\eta-t\cdot(\xi-\eta)}E_{\xi,\eta}(X,Y)
 =e^{-t\cdot\xi}E_{\xi,\eta}(X,Y)\,.
\]
Put together, we recover \eqref{eq:qdAS-translation}. To prove \eqref{eq:qdAS-reflection} we make the change $X'=-Y$, $Y'=-X$ and use 
\[
 E_{-\xi,\eta-\xi}(-Y,-X)
 =e^{Y\cdot(\eta-\xi)-X\cdot\eta}
 =E_{\xi,\eta}(X,Y)\,.
\]
\begin{figure}[htbp]
\begin{minipage}[c]{0.48\linewidth}
    \centering
\begin{tikzpicture}[scale=0.8, line cap=round,line join=round,font=\large]
  \definecolor{supportblue}{HTML}{2869B8}
  \definecolor{supportorange}{HTML}{D47A1D}

  \coordinate (a) at (0,0);
  \coordinate (b) at (6,0);
  \coordinate (c) at (2.25,5.25);
  \coordinate (X) at (2,1.25);
  \coordinate (Y) at (2.7,2.7);

  \fill[supportorange,opacity=.16] (X)--(b)--(c)--cycle;
  \fill[supportblue,opacity=.17] (a)--(b)--(Y)--cycle;
  \draw[gray!50,dashed,line width=.7pt] (a)--(c);
  \draw[supportorange,line width=1.2pt] (X)--(b)--(c)--cycle;
  \draw[supportblue,line width=1.2pt] (a)--(b)--(Y)--cycle;

  \foreach \p in {a,b,c}
    \fill[black] (\p) circle (2pt);
  \node[below left,inner sep=4pt] at (a) {$a$};
  \node[below right,inner sep=4pt] at (b) {$b$};
  \node[above,inner sep=5pt] at (c) {$c$};

  \filldraw[fill=supportblue,draw=white,line width=1pt]
    (X) circle (3.2pt);
  \begin{scope}[shift={(Y)}]
    \filldraw[fill=supportorange,draw=white,line width=1pt]
      (0,4.5pt)--(4.5pt,0)--(0,-4.5pt)--(-4.5pt,0)--cycle;
  \end{scope}
  \node[below,text=supportblue,inner sep=5pt] at (X) {$X$};
  \node[above right,text=supportorange,inner sep=3pt] at (Y) {$Y$};
\end{tikzpicture}
\end{minipage}
\begin{minipage}[c]{0.48\linewidth}
    \centering
\begin{tikzpicture}[scale=0.8, line cap=round,line join=round,font=\large]
  \definecolor{supportblue}{HTML}{2869B8}
  \definecolor{supportorange}{HTML}{D47A1D}

  \coordinate (a) at (0,0);
  \coordinate (b) at (6,0);
  \coordinate (c) at (2.25,5.25);
  \coordinate (X) at (2,1.25);
  \coordinate (Y) at (2.7,2.7);

  \fill[supportorange,opacity=.16] (X)--(b)--(c)--cycle;
  \fill[supportblue,opacity=.17] (a)--(b)--(Y)--cycle;
  \draw[gray!50,dashed,line width=.7pt] (a)--(c);
  \draw[supportorange,line width=1.2pt] (X)--(b)--(c)--cycle;
  \draw[supportblue,line width=1.2pt] (a)--(b)--(Y)--cycle;

  \draw[black,line width=1pt] (a)--(X)--(Y)--(c);

  \foreach \p in {a,b,c}
    \fill[black] (\p) circle (2pt);
  \node[below left,inner sep=4pt] at (a) {$a$};
  \node[below right,inner sep=4pt] at (b) {$b$};
  \node[above,inner sep=5pt] at (c) {$c$};

  \filldraw[fill=supportblue,draw=white,line width=1pt]
    (X) circle (3.2pt);
  \begin{scope}[shift={(Y)}]
    \filldraw[fill=supportorange,draw=white,line width=1pt]
      (0,4.5pt)--(4.5pt,0)--(0,-4.5pt)--(-4.5pt,0)--cycle;
  \end{scope}
  \node[below,text=supportblue,inner sep=5pt] at (X) {$X$};
  \node[above right,text=supportorange,inner sep=3pt] at (Y) {$Y$};
\end{tikzpicture}
\end{minipage}
\caption{The left panel illustrates the compactness of the integration domain. $X$ must be in the blue triangle to prevent $\Delta_{-X}(Y,a,b)$ from vanishing and $Y$ must be in the orange triangle to prevent $\Delta_{-Y}(X,b,c)$ from vanishing. Clearly, the domain of $X$, $Y$ is compact. The right panel confirms that the domain is an example of a swallowtail. }
\label{pic:quarticDomain}
\end{figure}
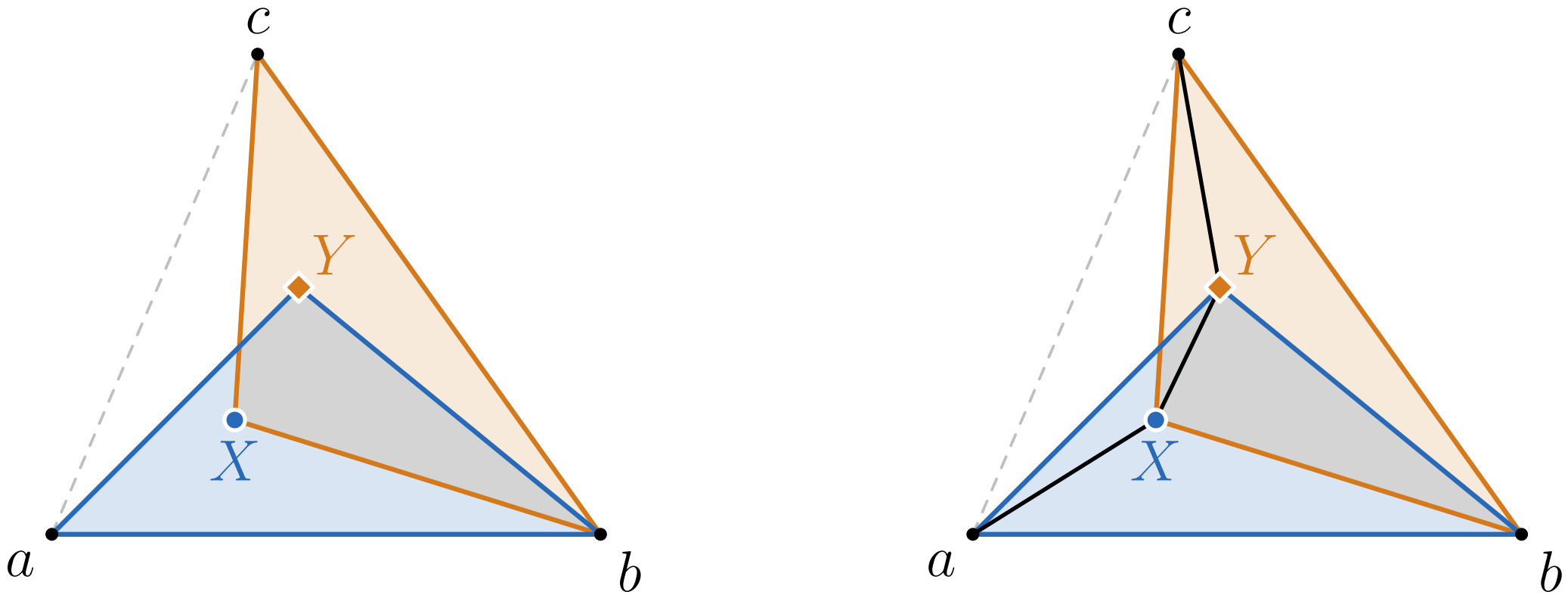
The integration support is compact for a fixed real triangle $a,b,c$. 
Indeed, the two factors impose, see also Figure \ref{pic:quarticDomain},
\begin{equation}
 X\in\operatorname{conv}(Y,a,b)\,,\qquad
 Y\in\operatorname{conv}(X,b,c)\,.
\label{eq:qtri-support}
\end{equation}
Both $X,Y$ lie in
$\operatorname{conv}(a,b,c)$. Thus the integral in $h^{(4)}_{\xi,\eta}(a,b,c)$ is entire in
$\xi,\eta$ for fixed real geometric data. The domain is nothing but a swallowtail with $a,b,c$ being the convex vertices. 

\paragraph{Swallowtail coordinates.} It is clear that the integration domain is just a swallowtail, but a generic one that is not yet mapped to the standard representative where the edges $a-b$ and $b-c$ are of unit lengths and are along the horizontal and vertical axes.

It turns out that \eqref{eq:qconv-F} is nothing but the chiral quartic vertex $m_4(a,b,\alpha,\beta)$. In other words, the simplest way to remove $\dAS$, i.e. without adding any coboundary, gives what we want. Therefore, the $AAMAM$ Stasheff relation is also satisfied, but we delay the proof to a later section. 

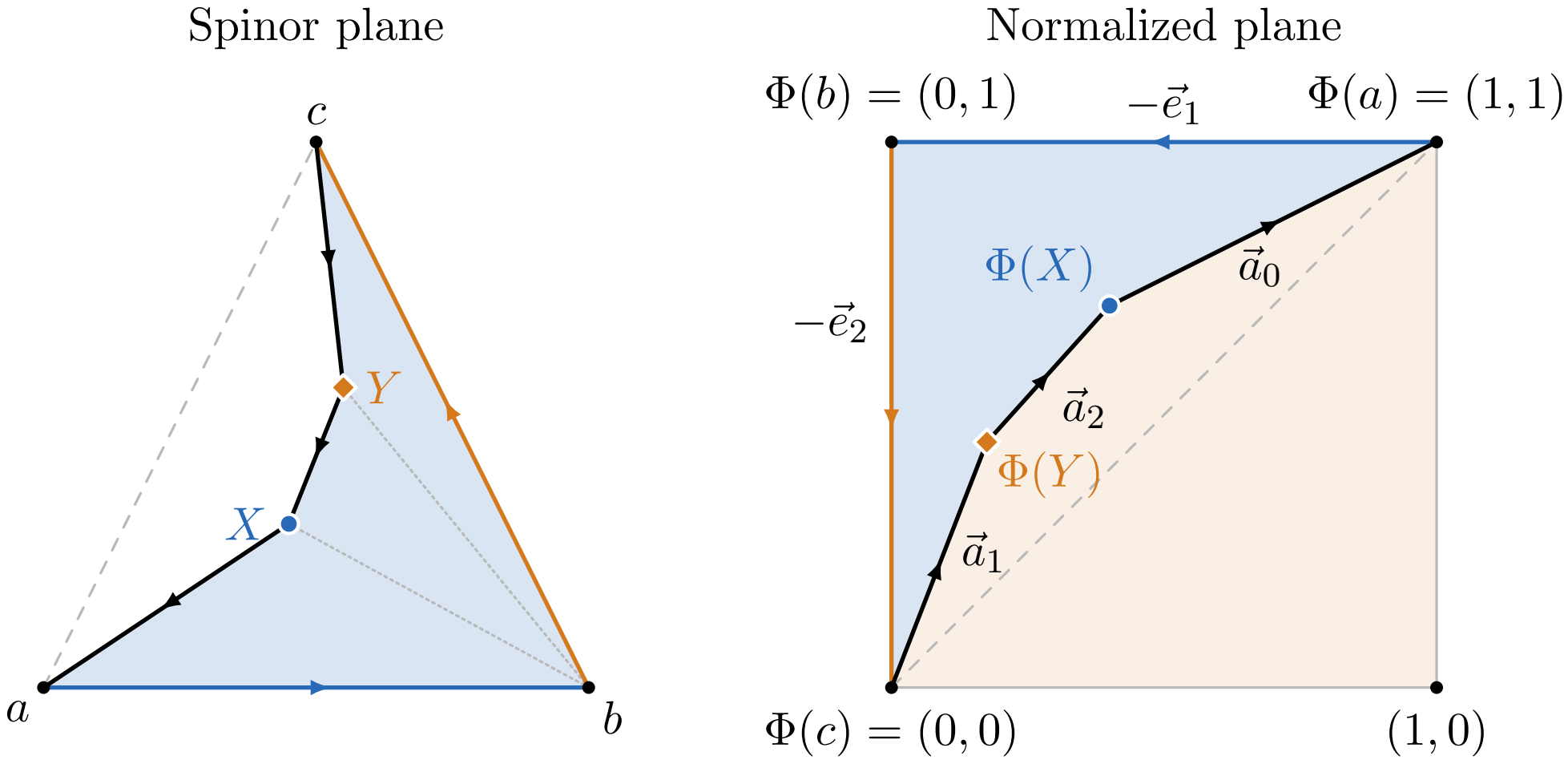
\begin{figure}[htbp]
\centering
\begin{tikzpicture}[
  font=\small,line cap=round,line join=round,
  directed/.style={line width=1pt,
    postaction={decorate},
    decoration={markings,mark=at position .53 with
      {\arrow{Latex[length=1.8mm,width=1.3mm]}}}}
]
\definecolor{supportblue}{HTML}{2869B8}
\definecolor{supportorange}{HTML}{D47A1D}

\begin{scope}[scale=.75]
  \coordinate (a) at (0,0);
  \coordinate (b) at (6,0);
  \coordinate (c) at (3,6);
  \coordinate (X) at (2.7,1.8);
  \coordinate (Y) at (3.3,3.3);
  \node at (3,7.25) {Spinor plane};

  \fill[supportblue,opacity=.17] (a)--(b)--(c)--(Y)--(X)--cycle;
  \draw[gray!55,dashed,line width=.6pt] (a)--(c);
  \draw[gray!55,densely dotted,line width=.6pt] (X)--(b)--(Y);
  \draw[directed,supportblue] (a)--(b);
  \draw[directed,supportorange] (b)--(c);
  \draw[directed,black] (c)--(Y);
  \draw[directed,black] (Y)--(X);
  \draw[directed,black] (X)--(a);

  \foreach \p in {a,b,c} \fill[black] (\p) circle (2pt);
  \filldraw[fill=supportblue,draw=white,line width=.8pt]
    (X) circle (3pt);
  \begin{scope}[shift={(Y)}]
    \filldraw[fill=supportorange,draw=white,line width=.8pt]
      (0,4pt)--(4pt,0)--(0,-4pt)--(-4pt,0)--cycle;
  \end{scope}
  \node[below left,inner sep=3pt] at (a) {$a$};
  \node[below right,inner sep=3pt] at (b) {$b$};
  \node[above,inner sep=4pt] at (c) {$c$};
  \node[left,text=supportblue,inner sep=5pt] at (X) {$X$};
  \node[right,text=supportorange,inner sep=5pt] at (Y) {$Y$};
\end{scope}

\begin{scope}[xshift=7cm,x=4.5cm,y=4.5cm]
  \coordinate (aa) at (1,1);
  \coordinate (bb) at (0,1);
  \coordinate (cc) at (0,0);
  \coordinate (dd) at (1,0);
  \coordinate (XX) at (.4,.7);
  \coordinate (YY) at (.175,.45);
  \node at (.5,1.2083) {Normalized plane};

  \fill[supportblue,opacity=.17]
    (aa)--(bb)--(cc)--(YY)--(XX)--cycle;
  \fill[supportorange,opacity=.12]
    (cc)--(dd)--(aa)--(XX)--(YY)--cycle;
  \draw[gray!55,line width=.6pt] (cc)--(dd)--(aa);
  \draw[gray!55,dashed,line width=.6pt] (cc)--(aa);
  \draw[directed,supportblue] (aa)--(bb);
  \draw[directed,supportorange] (bb)--(cc);
  \draw[directed,black] (cc)--(YY);
  \draw[directed,black] (YY)--(XX);
  \draw[directed,black] (XX)--(aa);

  \foreach \p in {aa,bb,cc,dd} \fill[black] (\p) circle (1.5pt);
  \filldraw[fill=supportblue,draw=white,line width=.8pt]
    (XX) circle (2.25pt);
  \begin{scope}[shift={(YY)}]
    \filldraw[fill=supportorange,draw=white,line width=.8pt]
      (0,3pt)--(3pt,0)--(0,-3pt)--(-3pt,0)--cycle;
  \end{scope}
  \node[above,inner sep=5pt] at (aa) {$\Phi(a)=(1,1)$};
  \node[above,inner sep=5pt] at (bb) {$\Phi(b)=(0,1)$};
  \node[below,inner sep=5pt] at (cc) {$\Phi(c)=(0,0)$};
  \node[below,inner sep=5pt] at (dd) {$(1,0)$};
  \node[above left,text=supportblue,inner sep=3pt] at (XX) {$\Phi(X)$};
  \node[below right,text=supportorange,inner sep=2pt] at (YY) {$\Phi(Y)$};

  \node[above,inner sep=4pt] at (.5,1) {$-\vec e_1$};
  \node[left,inner sep=5pt] at (0,.67) {$-\vec e_2$};
  \node[right,inner sep=5pt,yshift=3pt] at (.0875,.225) {$\vec a_1$};
  \node[below right,inner sep=3pt] at (.2875,.575) {$\vec a_2$};
  \node[below,inner sep=5pt,xshift=-3pt] at (.7,.85) {$\vec a_0$};
\end{scope}
\end{tikzpicture}
\caption{The same polygon $a\to b\to c\to Y\to X\to a$
in two affine frames. The blue region is the concave pentagon;
the orange region is its convex complement in the normalized square.
The vertex integral runs over polygon shapes, not over the area inside
one polygon.}
\label{fig:quartic-affine-polygon}
\end{figure}

Let us demonstrate that the two-triangle formula for \eqref{eq:qconv-F} is the known $m_4(a,b,\alpha,\beta)$. Initially take $p_1,p_2$ real and linearly independent. Introduce
four scalar integration coordinates $u_{1,2}$, $v_{1,2}$ by
\begin{equation}
\begin{aligned}
 Y&=(1-u_1)p_1+(1-v_1)p_2\,,\\
 X&=u_0p_1+v_0p_2\,,\qquad
 u_0=1-u_1-u_2\,,\quad v_0=1-v_1-v_2\,.
\end{aligned}
\label{eq:qrep-change}
\end{equation}
The scalars $u_i,v_i$ are integration variables; the module spinors
$p_3,p_4$ remain external arguments. Define
$\vec a_i=(u_i,v_i)$ for $i=0,1,2$.
The affine map, see Figure \ref{fig:quartic-affine-polygon},
\begin{equation}
 p_1+p_2-z=\Phi_1(z)p_1+\Phi_2(z)p_2
\label{eq:qrep-affine}
\end{equation}
sends $(a,b,c)=(0,p_1,p_1+p_2)$ to $((1,1),(0,1),(0,0))$, and sends
$Y$ to $\vec a_1$ and $X$ to $\vec a_1+\vec a_2$.
Thus the polygon $a\to b\to c\to Y\to X\to a$ has normalized
edge matrix
\begin{equation}
 Q=(-e_1,-e_2,\vec a_1,\vec a_2,\vec a_0)
 =\begin{pmatrix}
 -1&0&u_1&u_2&u_0\\
 0&-1&v_1&v_2&v_0
 \end{pmatrix}\,.
\label{eq:qrep-Q}
\end{equation}
The two containment conditions
$X\in\operatorname{conv}(Y,a,b)$ and
$Y\in\operatorname{conv}(X,b,c)$ become precisely the seed domain
\begin{equation}
\mathcal D=\left\{
\begin{gathered}
 u_i,v_i\geq0\,,\quad(i=0,1,2)\,,\\
 \det(\vec a_1,\vec a_2)\leq0\,,\quad
 \det(\vec a_1,\vec a_0)\leq0\,,\quad
 \det(\vec a_2,\vec a_0)\leq0
\end{gathered}\right\}\,.
\label{eq:qrep-domain}
\end{equation}
Closure $\vec a_1+\vec a_2+\vec a_0=(1,1)$ is already built into
\eqref{eq:qrep-change}. 
The two oriented triangle determinants are
$(1-v_1)\det(p_1,p_2)$ and $(u_1+u_2)\det(p_1,p_2)$.
Their signs agree, so almost everywhere
\begin{equation}
 \Delta_{-X}(Y,0,p_1)\Delta_{-Y}(X,p_1,s)
 =\mathbf 1_{\mathcal D}\,,\qquad
 d^2X\,d^2Y=p_{12}^{\,2}\,du_1\,du_2\,dv_1\,dv_2\,.
\label{eq:qrep-indicator-measure}
\end{equation}
Finally, $p_1+p_2-Y=u_1p_1+v_1p_2$ and $Y-X=u_2p_1+v_2p_2$.
The original integral becomes
\begin{equation}
\begin{aligned}
 F(p_0,p_1,p_2,p_3,p_4)
 ={}&p_{12}^{\,2}\int_{\mathcal D}
 du_1\,du_2\,dv_1\,dv_2\\[-3pt]
 &\times\exp\!\bigl[
 u_0p_{01}+v_0p_{02}
 +u_1p_{13}+v_1p_{23}+u_2p_{14}+v_2p_{24}
 \bigr]\,.
\end{aligned}
\label{eq:qrep-chiral-F}
\end{equation}
This is exactly the $n=2$ chiral seed at $\lambda=0$, including its
output-momentum dependence and normalization. 

\subsection{Chiral all-order vertices}
First, we show how the seed $n$-point vertices can be written in the AS-frame, which manifests a product of the triangle functions that is the indicator of swallowtails. Next, we prove the $AAAM...M$ Stasheff relations with the help of a simple planimetry. 

\subsubsection{Vertices via triangle indicators}
Because we have passed the quartic threshold, we can write an explicit formula for the seed vertex $m_{n+2}(a,b,\alpha_1,...,\alpha_n)$ at $\lambda=0$ in terms of the indicator functions without any further ado. Let its symbol be $F$. Set $n=m+2$ and fix the two endpoints
\begin{equation}
 Z_0=p_1+p_2\,,\qquad Z_{m+1}=0\,,
 \label{eq:nchain-endpoints}
\end{equation}
and integrate only over the $m$ independent planar points
$Z_1,\ldots,Z_m$. The flat seed is exactly
\begin{equation}
 \boxed{\begin{aligned}
 F_n(p_0,\ldots,p_n)
 ={}&(-1)^m\int_{(\mathbb R^2)^m}\prod_{i=1}^m d^2Z_i\,
 \exp\!\left[-Z_m\cdot p_0+
       \sum_{i=1}^m(Z_{i-1}-Z_i)\cdot p_{i+2}\right]\\
 &\hspace{13mm}\times
 \prod_{i=1}^m\Delta_{-Z_i}(Z_{i+1},p_1,Z_{i-1})\,.
 \end{aligned}}
 \label{eq:nchain-full-vertex}
\end{equation}
There are precisely $m$ $\Delta$-cocycles. Each tests the position of one
moving vertex relative to its two neighbours and the fixed vertex
$p_1$. This is a multiple convolution with coupled triangle arguments.
The endpoints in \eqref{eq:nchain-endpoints} are fixed data, not extra
integration variables.

\paragraph{Swallowtail coordinates.} Let us show that \eqref{eq:nchain-full-vertex} is indeed the seed vertex \eqref{besttree}. 
For real linearly independent $p_1,p_2$, replace the integration points
by $2m$ scalar coordinates through
\begin{equation}
 Z_i=\left(1-\sum_{j=1}^i u_j\right)p_1
     +\left(1-\sum_{j=1}^i v_j\right)p_2\,,
 \qquad i=1,\ldots,m\,.
 \label{eq:nchain-coordinate-change}
\end{equation}
The two lists $(Z_1,\ldots,Z_m)$ and
$(u_1,v_1,\ldots,u_m,v_m)$ are alternative coordinates on the same
space. The last edge has the determined components
$(1-\sum_i u_i,1-\sum_i v_i)$. Let $\mathcal D_m$ be the closure of the strict domain in which all
these edge components are positive and
\begin{equation}
 0<\frac{u_1}{v_1}<\frac{u_2}{v_2}<\cdots
 <\frac{u_m}{v_m}
 <\frac{1-\sum_i u_i}{1-\sum_i v_i}<\infty\,.
 \label{eq:nchain-domain}
\end{equation}
This is precisely the polygon domain of the seed formula. Describing
the boundary by closure is useful: if an intermediate edge vanishes,
adjacent weak determinant inequalities alone can lose an ordering
condition. Equivalently, the closed domain is given by nonnegative
edge components and all pairwise ordered minors, including those with
the determined final edge. 

\begin{figure}[tbp]
\centering
\begingroup
\definecolor{triangleone}{HTML}{0072B2}
\definecolor{triangletwo}{HTML}{D55E00}
\definecolor{trianglethree}{HTML}{009E73}

\tikzset{
  fixed triangle/.style={draw=black!30,densely dashed,line width=.45pt},
  chain/.style={draw=black!70,line width=.8pt,line join=round},
  first triangle/.style={draw=triangleone,line width=1.15pt},
  second triangle/.style={draw=triangletwo,line width=1.15pt,dashed},
  third triangle/.style={draw=trianglethree,line width=1.15pt,dash dot},
  orientation/.style={
    postaction={decorate},
    decoration={markings,mark=at position .55 with
      {\arrow{Stealth[length=1.7mm,width=1.3mm]}}}
  },
  point label/.style={font=\small,inner sep=2pt},
  factor/.style={font=\normalsize,inner sep=0pt}
}

\newcommand{\MThreeCoordinates}{%
  \coordinate (P)  at (3,5);
  \coordinate (Z0) at (6,0);
  \coordinate (Z1) at (4.4,1.5);
  \coordinate (Z2) at (3,2);
  \coordinate (Z3) at (1.6,1.5);
  \coordinate (Z4) at (0,0);
}
\newcommand{\MThreeBackground}{%
  \draw[fixed triangle] (Z4)--(P)--(Z0)--cycle;
  \draw[chain] (Z0)--(Z1)--(Z2)--(Z3)--(Z4);
}
\newcommand{\MThreePoints}{%
  \foreach \q in {P,Z0,Z1,Z2,Z3,Z4}
    \fill[black!65] (\q) circle[radius=1.5pt];
  \node[point label,above]       at (P)  {$p_1$};
  \node[point label,below]       at (Z0) {$p_1+p_2$};
  \node[point label,below left=5pt] at (Z1) {$Z_1$};
  \node[point label,above right=1pt] at (Z2) {$Z_2$};
  \node[point label,below right=5pt] at (Z3) {$Z_3$};
  \node[point label,below]       at (Z4) {$0$};
}
\newcommand{\MThreeTestPoint}[2]{%
  \fill[white] (#1) circle[radius=3.8pt];
  \fill[#2] (#1) circle[radius=2.7pt];
}

\resizebox{.98\linewidth}{!}{%
\begin{tikzpicture}[line cap=round,line join=round]

\begin{scope}[shift={(3.38,5.15)},scale=0.8]
  \MThreeCoordinates
  \fill[triangleone,opacity=.14]   (Z2)--(P)--(Z0)--cycle;
  \fill[trianglethree,opacity=.14] (Z4)--(P)--(Z2)--cycle;
  \fill[triangletwo,opacity=.16]   (Z3)--(P)--(Z1)--cycle;
  \draw[fixed triangle] (Z4)--(P)--(Z0)--cycle;
  \draw[first triangle]  (Z2)--(P)--(Z0)--cycle;
  \draw[second triangle] (Z3)--(P)--(Z1)--cycle;
  \draw[third triangle]  (Z4)--(P)--(Z2)--cycle;
  \draw[chain] (Z0)--(Z1)--(Z2)--(Z3)--(Z4);
  \foreach \q in {P,Z0,Z4}
    \fill[black] (\q) circle[radius=1.9pt];
  \MThreeTestPoint{Z1}{triangleone}
  \MThreeTestPoint{Z2}{triangletwo}
  \MThreeTestPoint{Z3}{trianglethree}
  \node[above=4pt]       at (P)  {$p_1$};
  \node[below right=3pt] at (Z0) {$Z_0=p_1+p_2$};
  \node[below left=5pt,text=triangleone]   at (Z1) {$Z_1$};
  \node[above right=0pt,text=triangletwo]  at (Z2) {$Z_2$};
  \node[below right=5pt,text=trianglethree] at (Z3) {$Z_3$};
  \node[below left=3pt]  at (Z4) {$Z_4=0$};
\end{scope}

\begin{scope}[scale=.56]
  \MThreeCoordinates
  \fill[triangleone,opacity=.18] (Z2)--(P)--(Z0)--cycle;
  \MThreeBackground
  \draw[first triangle,orientation] (Z2)--(P);
  \draw[first triangle,orientation] (P)--(Z0);
  \draw[first triangle,orientation] (Z0)--(Z2);
  \MThreePoints
  \MThreeTestPoint{Z1}{triangleone}
\end{scope}
\node[factor,text=triangleone] at (1.68,-.9)
  {$\Delta_{-Z_1}(Z_2,p_1,p_1+p_2)$};

\begin{scope}[shift={(5,0)},scale=.56]
  \MThreeCoordinates
  \fill[triangletwo,opacity=.18] (Z3)--(P)--(Z1)--cycle;
  \MThreeBackground
  \draw[second triangle,orientation] (Z3)--(P);
  \draw[second triangle,orientation] (P)--(Z1);
  \draw[second triangle,orientation] (Z1)--(Z3);
  \MThreePoints
  \MThreeTestPoint{Z2}{triangletwo}
\end{scope}
\node[factor,text=triangletwo] at (6.68,-.9)
  {$\Delta_{-Z_2}(Z_3,p_1,Z_1)$};

\begin{scope}[shift={(10,0)},scale=.56]
  \MThreeCoordinates
  \fill[trianglethree,opacity=.18] (Z4)--(P)--(Z2)--cycle;
  \MThreeBackground
  \draw[third triangle,orientation] (Z4)--(P);
  \draw[third triangle,orientation] (P)--(Z2);
  \draw[third triangle,orientation] (Z2)--(Z4);
  \MThreePoints
  \MThreeTestPoint{Z3}{trianglethree}
\end{scope}
\node[factor,text=trianglethree] at (11.68,-.9)
  {$\Delta_{-Z_3}(0,p_1,Z_2)$};

\end{tikzpicture}%
}

\endgroup
\caption{The three triangle factors for $m=3$, shown together and separately.
Each coloured point $Z_i$ lies strictly inside the triangle tested by
$\Delta_{-Z_i}$. Arrows follow the vertex order in each factor.}
\label{fig:m3-triangle-chain}
\end{figure}
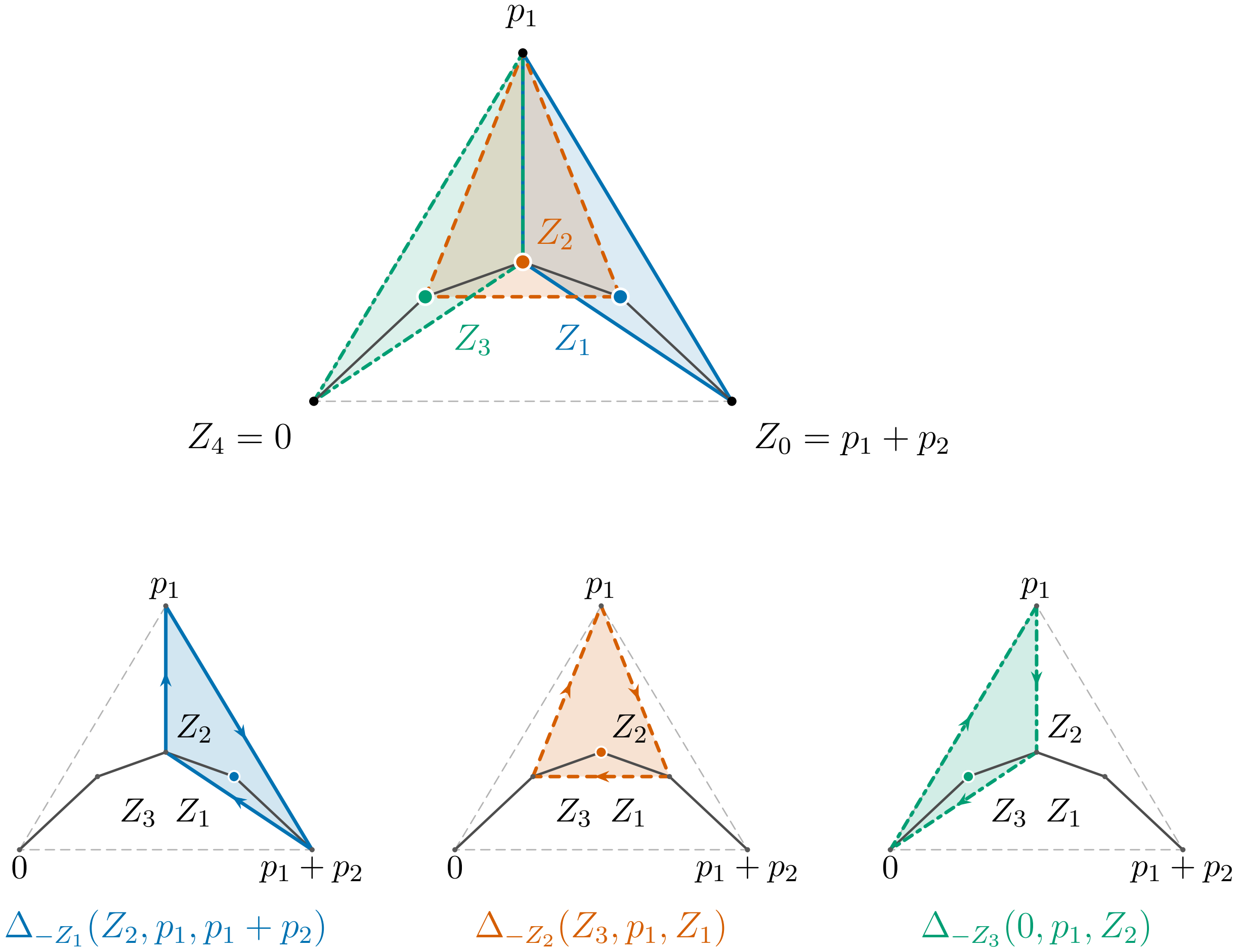

Alternatively, define the affine normalization by
\begin{equation}
 p_1+p_2-z=\Phi_1(z)p_1+\Phi_2(z)p_2\,.
 \label{eq:nchain-affine-normalization}
\end{equation}
It maps the three fixed vertices to
\[
 \Phi(Z_0)=(0,0)\,,\qquad
 \Phi(p_1)=(0,1)\,,\qquad
 \Phi(Z_{m+1})=(1,1)\,.
\]
The variables $u_i,v_i$ are the components of the successive
closing edges in the normalized plane:
\begin{equation}
 \begin{aligned}
 \Phi(Z_i)-\Phi(Z_{i-1})&=(u_i,v_i)\,, &
 Z_{i-1}-Z_i&=u_i p_1+v_i p_2\,,
 \qquad i=1,\ldots,m+1\,.
 \end{aligned}
 \label{eq:nchain-edge-components}
\end{equation}
Only the first $m$ pairs are independent. Closure fixes the last pair:
\begin{equation}
 u_{m+1}=1-\sum_{i=1}^m u_i\,,\qquad
 v_{m+1}=1-\sum_{i=1}^m v_i\,.
 \label{eq:nchain-last-edge}
\end{equation}
Summing \eqref{eq:nchain-edge-components} from $1$ to $i$ gives \eqref{eq:nchain-coordinate-change}. Consequently, the normalized vertices are the cumulative sums
\begin{equation}
 \Phi(Z_i)=
 \left(\sum_{j=1}^i u_j,\ \sum_{j=1}^i v_j\right)\,,
 \qquad i=0,\ldots,m+1\,,
 \label{eq:nchain-normalized-vertices}
\end{equation}
where empty sums vanish. Under the affine normalization defined above, the polygon boundary
\begin{equation}
 0\longrightarrow p_1\longrightarrow p_1+p_2
 \longrightarrow Z_1\longrightarrow\cdots\longrightarrow Z_m
 \longrightarrow0
 \label{eq:nchain-polygon}
\end{equation}
has the canonical edge matrix
\begin{equation}
 \begin{pmatrix}
 -1&0&u_1&\cdots&u_m&1-\sum_i u_i\\
 0&-1&v_1&\cdots&v_m&1-\sum_i v_i
 \end{pmatrix}\,.
 \label{eq:nchain-edge-matrix}
\end{equation}
It has three fixed convex corners and $m$ moving reflex corners.
The assertion to prove is that the $m$ triangle tests impose exactly
this domain, without admitting additional configurations. Instead of a boring symbolic proof, let us refer to the three pictures: \ref{fig:swallowtail3} for $m=1$, \ref{pic:quarticDomain} for $m=2$ and to \ref{fig:m3-triangle-chain} for $m=3$, the latter being a quite generic case to illustrate how the triangle indicators make all $Z_i$-vertices concave. The main idea is that the concavity/convexity is a local relation and can be formulated via three adjacent vertices $Z_{i-1}$, $Z_{i}$, $Z_{i+1}$ together with the base point that is the tip of the cone of the base triangle.

\paragraph{Orientation, Jacobian, and the seed kernel.}
In normalized coordinates every triangle
$(\Phi(Z_{i+1}),(0,1),\Phi(Z_{i-1}))$ has positive orientation. Transforming back gives
\begin{equation}
 \prod_{i=1}^m\Delta_{-Z_i}(Z_{i+1},p_1,Z_{i-1})
 =\bigl[\operatorname{sgn}\det(p_1,p_2)\bigr]^m
   \mathbf1_{\mathcal D_m}(u_1,v_1,\ldots,u_m,v_m)
 \label{eq:nchain-indicator}
\end{equation}
almost everywhere. The cumulative-sum transformation is triangular
with unit determinant:
\begin{equation}
 \prod_{i=1}^m d^2Z_i
 =|\det(p_1,p_2)|^m\prod_{i=1}^m du_i\,dv_i\,.
 \label{eq:nchain-jacobian}
\end{equation}
Combining the signs with the Jacobian produces
\begin{equation}
 (-1)^m|\det(p_1,p_2)|^m
   \bigl[\operatorname{sgn}\det(p_1,p_2)\bigr]^m
 =p_{12}^{\,m}\,.
 \label{eq:nchain-sign}
\end{equation}
This explains the overall sign in \eqref{eq:nchain-full-vertex}.

\paragraph{Cosmological constant.} The same cocycle product \eqref{eq:nchain-full-vertex} also represents the full seed formula for $\lambda\neq0$. We just need to multiply the
integrand of \eqref{eq:nchain-full-vertex} by
\begin{equation}
 \exp\!\left\{\lambda\left[
 p_{12}+\sum_{i=1}^m Z_{i-1}\cdot Z_i\right]\right\}\,.
 \label{eq:nchain-area-weight}
\end{equation}
which gives (recall that $Z_0=p_1+p_2$, $Z_{m+1}=0$, $n=m+2$)
\begin{equation}
\begin{aligned}
 F_n(p_0,\ldots,p_n)&
 ={}(-1)^m\int_{(\mathbb R^2)^m}\prod_{i=1}^m d^2Z_i\,
 \prod_{i=1}^m\Delta_{-Z_i}(Z_{i+1},p_1,Z_{i-1}) \times\\
 &\times\exp\!\left[-Z_m\cdot p_0+
       \sum_{i=1}^m(Z_{i-1}-Z_i)\cdot p_{i+2}+\lambda\big(
 p_{12}+\sum_{i=1}^m Z_{i-1}\cdot Z_i\big)\right]\,.
\end{aligned}
 \label{eq:nchain-full-vertexlambda}
\end{equation}
Thus the domain is unchanged and the full area-dependent
weight is reproduced. Of course, the $\lambda$-dependence can also be recovered via the Drinfeld twist, but it is remarkable that the twist does not get into the topological matters. 

\subsubsection{Vertices via swallowtail indicators}
First, let us define the swallowtail indicator function, which have already materialized from the product of the triangle indicators. Let $a,b,c$ be the three convex vertices and $Z_1$, ..., $Z_m$ be a series of concave ones. We define
\begin{equation}
 \begin{aligned}
 D_m(a,b,c;Z_1,\ldots,Z_m)
 &=\prod_{i=1}^m\Delta_{-Z_i}(Z_{i+1},b,Z_{i-1})\,,
 &Z_0&=c\,,\quad Z_{m+1}=a\,,
 \end{aligned}
\end{equation}
We will also need the following exponent that takes care of arguments in the module 
\begin{equation}
 \begin{aligned}
 E_{\boldsymbol\xi}(\boldsymbol Z)
 &=\exp\!\left[-\sum_{i=1}^m Z_i\cdot(\xi_i-\xi_{i+1})\right]\,,
 &\xi_{m+1}&=0\,.
 \end{aligned}
 \label{eq:AAAM-concise-density}
\end{equation}
For $m=2$, our
conventions give $D_2(a,b,c;Y,X)=P(a,b,c;X,Y)$ and the phase
$E_{\xi,\eta}(X,Y)$ used for the quartic vertex. Now, the symbol of the seed vertex $m_{m+2}(a,b,\alpha_1,...,\alpha_m)$ is
\begin{equation}
\begin{aligned}
 F_n(p_0,\ldots,p_n)
 ={}&(-1)^m e^{(p_1+p_2)\cdot p_3}
 \int_{(\mathbb R^2)^m}\prod_{i=1}^m d^2Z_i\\
 &\quad\times
 E_{p_0+p_3,\ldots,p_0+p_n}(Z_1,\ldots,Z_m)\,
 D_m(0,p_1,p_1+p_2;Z_1,\ldots,Z_m)\,.
 \end{aligned}
 \label{eq:AAAM-concise-full-symbol}
\end{equation}
where $n=m+2$. Thus the labels of $E$ are
$\xi_i=p_0+p_{i+2}$ for $i=1,\ldots,m$, with the
terminal convention $\xi_{m+1}=0$ unchanged. Equivalently, the complete symbol of $m_{m+2}(a,b,\alpha_1,...,\alpha_m)$ at $\lambda=0$ is
\begin{equation}
\begin{aligned}
 F_n(p_0,\ldots,p_n)
 ={}&(-1)^m\int_{(\mathbb R^2)^m}\prod_{i=1}^m d^2Z_i\,
 \exp\!\left[
 -Z_m\cdot p_0+
 \sum_{i=1}^m(Z_{i-1}-Z_i)\cdot p_{i+2}
 \right]\\
 &\hspace{12mm}\times
 D_m(0,p_1,p_1+p_2;Z_1,\ldots,Z_m)\,,
 \end{aligned}
 \label{eq:AAAM-concise-full-symbolC}
\end{equation}
where $Z_0=p_1+p_2$, and $Z_{m+1}=0$. For completeness let us write down the symbol of $m_{m+2}(a,b,\alpha_1,...,\alpha_m)$ at $\lambda\neq0$
\begin{equation}
\boxed{\begin{aligned}
 F_n(p_0,\ldots,p_n)
 ={}&(-1)^m\int_{(\mathbb R^2)^m}\prod_{i=1}^m d^2Z_i\,
 \exp\!\left[
 -Z_m\cdot p_0+
 \sum_{i=1}^m(Z_{i-1}-Z_i)\cdot p_{i+2}
 \right]\\
 &\times
 D_m(0,p_1,p_1+p_2;Z_1,\ldots,Z_m) \times\exp\!\left\{\lambda\left[
 p_{12}+\sum_{i=1}^m Z_{i-1}\cdot Z_i\right]\right\}\,.
 \end{aligned}}
 \label{eq:AAAM-concise-full-symbolB}
\end{equation}
Thanks to the translation invariance we can work with a reduced vertex
\begin{equation}
\begin{aligned}
 h^{(n)}_{\boldsymbol\xi}(a,b,c)
 &=e^{-c\cdot\xi_1}F_n(0,b-a,c-b,\xi_1,\ldots,\xi_m)=(-1)^m\int\prod_{i=1}^m d^2Z_i\,
       E_{\boldsymbol\xi}(\boldsymbol Z)D_m(a,b,c;\boldsymbol Z)\,.
 \end{aligned}
 \label{eq:AAAM-concise-AS}
\end{equation}
In particular,
\begin{equation}
 F_n(p_0,\ldots,p_n)
 =e^{(p_1+p_2)\cdot p_3}
 h^{(n)}_{p_0+p_3,\ldots,p_0+p_n}(0,p_1,p_1+p_2)\,.
 \label{eq:AAAM-concise-inverse}
\end{equation}

\paragraph{Homotopy.} Instead of extracting the $D$-function from the known chiral vertices one could try to discover this family by solving the Stasheff relations order by order, which we did up to the quartic order. In doing so the following observation is useful. For $n\geq2$, the ``chiral indicator'' satisfies
\begin{equation}
 (H_{Z_1}D_n)(a,b;\boldsymbol Z)
 =D_n(Z_1,a,b;Z_1,\ldots,Z_n)=0
 \label{eq:chiral-homotopy-normalization}
\end{equation}
for generic moving points. In the triangle-chain representation,
\begin{equation}
 D_n(Z_1,a,b;Z_1,\ldots,Z_n)
 =\Delta_{-Z_1}(Z_2,a,b)
   D_{n-1}(Z_1,a,Z_1;Z_2,\ldots,Z_n),
\end{equation}
and the last factor has a degenerate outer triangle.
Consequently,
\begin{equation}
 D_n(a,b,c;\boldsymbol Z)
 =(H_{Z_1}d_{\rm AS}D_n)(a,b,c;\boldsymbol Z)
 =(d_{\rm AS}D_n)(Z_1,a,b,c;\boldsymbol Z),
 \qquad n\geq2.
 \label{eq:chiral-all-orders-homotopy}
\end{equation}
Thus inserting $Z_1$ into the first AS-slot of the known 
source selects the same potential as the chiral vertices at every higher order.

\subsubsection{AAAM...M Stasheff relation}
\label{sec:AAAMMStasehff}
The relation of type $AAAM...M$ is
\begin{equation}
 \begin{aligned}
 0={}&- a\,m_n( b, c,\alpha_1,\ldots,\alpha_m)
      +m_n( a b, c,\alpha_1,\ldots,\alpha_m)\\
 &-m_n( a, b c,\alpha_1,\ldots,\alpha_m)
      +m_n( a, b, c \alpha_1,\alpha_2,\ldots,\alpha_m)
      +\mathcal S^{(n)}\,,
 \end{aligned}
 \label{eq:AAAM-concise-word}
\end{equation}
where
\begin{equation}
 \begin{aligned}
 \mathcal S^{(n)}=\sum_{r=1}^{m-1}\Big[&
 m_{m-r+2}\bigl( a, b,
 m_{r+2}( c,\alpha_1,\ldots,\alpha_{r+1}),\alpha_{r+2},\ldots,\alpha_m\bigr)\\
 &-m_{m-r+2}\bigl( a,
 m_{r+2}( b, c,\alpha_1,\ldots,\alpha_r),
 \alpha_{r+1},\ldots,\alpha_m\bigr)\Big]\,.
 \end{aligned}
 \label{eq:AAAM-concise-source-operators}
\end{equation}
All the structure maps that participate in $\mathcal S^{(n)}$ are either the seed or its simple duality rotation. 

Set the algebra momenta to $b-a,c-b,d-c$. Multiplication of the
output-zero symbol equation by $e^{-d\cdot\xi_1}$ turns its four
linear terms into
\[
 -h^{(n)}(b,c,d)+h^{(n)}(a,c,d)
 -h^{(n)}(a,b,d)+h^{(n)}(a,b,c)
 =-d_{\rm AS}h^{(n)}(a,b,c,d)\,,
\]
with $\boldsymbol\xi$ fixed. Denote the correspondingly transformed
symbol of \eqref{eq:AAAM-concise-source-operators} by
$\mathcal J^{(n)}_{\boldsymbol\xi}$. Direct sewing gives
\begin{equation}
\begin{aligned}
 \mathcal J^{(n)}_{\boldsymbol\xi}(a,b,c,d)&
 =(-1)^m\int\prod_{i=1}^m d^2Z_i\,
 E_{\boldsymbol\xi}(\boldsymbol Z)\sum_{r=1}^{m-1}\Big[\\
 &\quad D_r(Z_{r+1},c,d;Z_1,\ldots,Z_r)
          D_{m-r}(a,b,c;Z_{r+1},\ldots,Z_m)\\
 &\quad-D_r(b,c,d;Z_1,\ldots,Z_r)
          D_{m-r}(a,b,Z_r;Z_{r+1},\ldots,Z_m)\Big]\,.
 \end{aligned}
 \label{eq:AAAM-concise-source}
\end{equation}
After removing the integrals and the common exponential factor, we obtain the following Stasheff relation in the AS-frame
\begin{equation}
\begin{aligned}
 &(d_{\rm AS}D_n)(a,b,c,d;Z_1,\ldots,Z_n)\\
 &\quad=\sum_{r=1}^{n-1}\Big[
 D_r(Z_{r+1},c,d;Z_1,\ldots,Z_r)\,
 D_{n-r}(a,b,c;Z_{r+1},\ldots,Z_n)\\
 &\hspace{35mm}
 -D_r(b,c,d;Z_1,\ldots,Z_r)\,
 D_{n-r}(a,b,Z_r;Z_{r+1},\ldots,Z_n)
 \Big].
 \end{aligned}
 \label{eq:AAAM-AS-indicator-Stasheff}
\end{equation}

We give two proofs of the $AAAM^m$ Stasheff relation. The first uses the triangle cocycle identity to obtain a telescoping sum for the product defining $D$. The second gives a geometric partition of the domain of $D$.

\paragraph{One telescoping identity proves the relation.}
Fix $Z_1,\ldots,Z_m$ and, in the following calculation, set
$Z_0=d$, $Z_{m+1}=a$. The triangle cocycle gives
\begin{equation}
 \begin{aligned}
 &\Delta_{-Z_i}(Z_{i+1},b,Z_{i-1})
       -\Delta_{-Z_i}(Z_{i+1},c,Z_{i-1})=\Delta_{-Z_i}(Z_{i+1},b,c)
       -\Delta_{-Z_i}(b,c,Z_{i-1})\,.
 \end{aligned}
 \label{eq:AAAM-concise-local}
\end{equation}
Apply this identity to the difference of the two products:
\begin{equation}
 \begin{aligned}
 &D_m(a,b,d;\boldsymbol Z)-D_m(a,c,d;\boldsymbol Z)=\sum_{i=1}^m
 \left[\prod_{j<i}\Delta_{-Z_j}(Z_{j+1},c,Z_{j-1})\right]\times\\
 &\quad\times\Bigl[
       \Delta_{-Z_i}(Z_{i+1},b,c)-\Delta_{-Z_i}(b,c,Z_{i-1})
       \Bigr]
 \left[\prod_{j>i}\Delta_{-Z_j}(Z_{j+1},b,Z_{j-1})\right]\,.
 \end{aligned}
 \label{eq:AAAM-concise-telescope}
\end{equation}
The positive term at $i=1$ is $D_m(a,b,c;\boldsymbol Z)$, and the negative term
at $i=m$ is $-D_m(b,c,d;\boldsymbol Z)$. They supply the two remaining AS-faces.
The internal positive terms, with $r=i-1$, and negative terms, with
$r=i$, are exactly the two cut products in
\eqref{eq:AAAM-concise-source}. Geometrically, the two cut products attach the swallowtails along
$[c,Z_{r+1}]$ and $[b,Z_r]$, respectively; the four AS faces are
the endpoint cuts. The proof holds for every generic real external
configuration, and all supports lie in $\operatorname{conv}(a,b,c,d)^m$.

\paragraph{A picturesque swallowtail-based proof.} We give a second proof of the flat $AAAM^m$ relation, using the
geometric meaning of $D_m$ throughout. Recall that
$D_r(x,y,z;Z_1,\ldots,Z_r)$ tests the ordered swallowtail
\[
 x\longrightarrow y\longrightarrow z\longrightarrow Z_1
 \longrightarrow\cdots\longrightarrow Z_r\longrightarrow x\,.
\]
The marked vertices $x,y,z$ are convex, the moving vertices $Z_i$ are reflex, and
the boundary is simple. Equivalently, the moving points lie inside
$\operatorname{conv}(x,y,z)$ and the pocket
$(x,z,Z_1,\ldots,Z_r)$ is strictly convex with the opposite
orientation. On this domain $D_r$ equals
$[\operatorname{sgn}\bigl((z-x)\cdot (y-x)\bigr)]^r$, and it vanishes elsewhere.
We use $D_0=1$ for a triangular piece with no moving vertices.

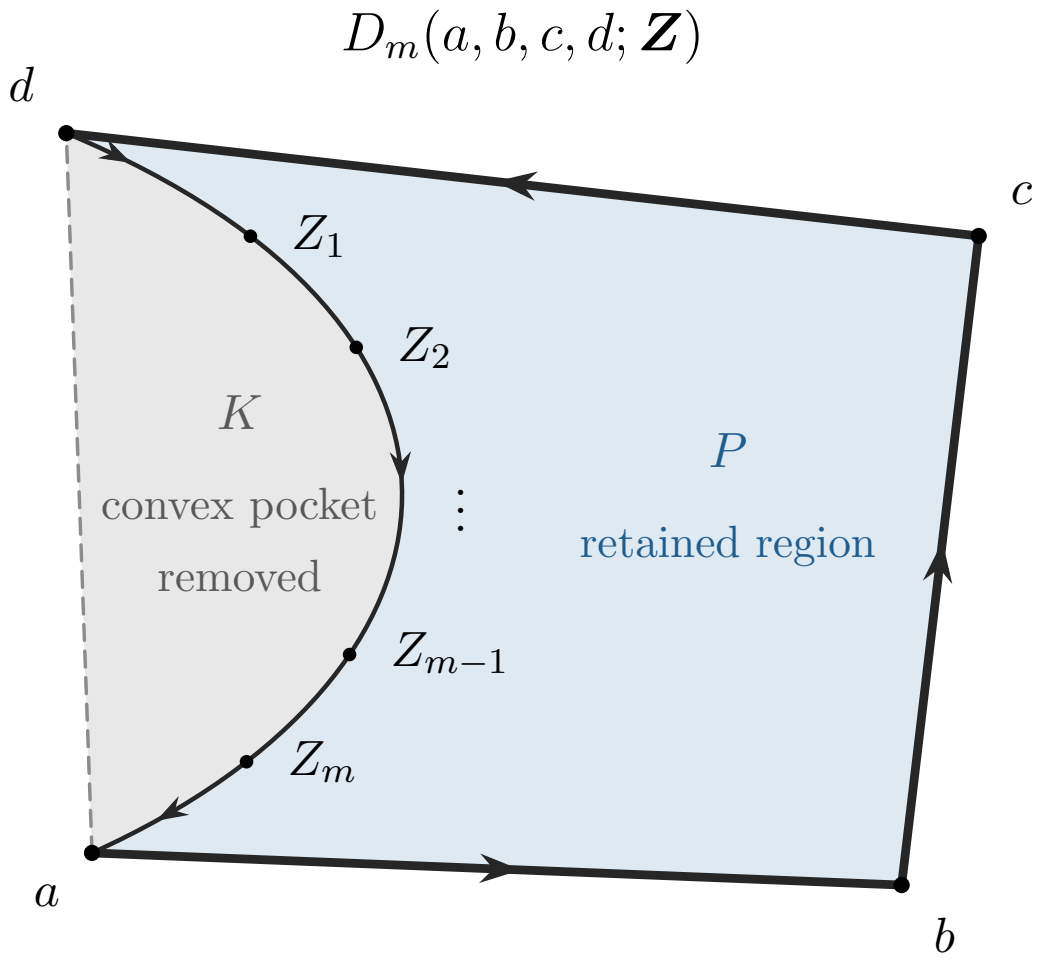
\begin{figure}[htbp]
\centering
\begin{tikzpicture}[scale=.85,transform shape,font=\small,
  line cap=round,line join=round,
  marked/.style={draw=black!85,line width=1.65pt,
    postaction={decorate},decoration={markings,
      mark=at position .53 with {\arrow{Stealth[length=2.7mm,width=1.9mm]}}}},
  reflex/.style={draw=black!85,line width=.85pt,
    postaction={decorate},decoration={markings,
      mark=at position .07 with {\arrow{Stealth[length=2.1mm,width=1.4mm]}},
      mark=at position .50 with {\arrow{Stealth[length=2.1mm,width=1.4mm]}},
      mark=at position .93 with {\arrow{Stealth[length=2.1mm,width=1.4mm]}}}},
  auxiliary/.style={draw=black!45,line width=.65pt,densely dashed}]
  \definecolor{FourCornerBlue}{RGB}{38,109,166}

  \coordinate (a) at (0,0);
  \coordinate (b) at (6.3,-.25);
  \coordinate (c) at (6.9,4.8);
  \coordinate (d) at (-.2,5.6);
  \coordinate (h1) at (3.4,4.1);
  \coordinate (h2) at (3.1,1.4);

  \fill[FourCornerBlue!15] (a)--(b)--(c)--(d)--cycle;
  \fill[black!9] (a)--(d)
    .. controls (h1) and (h2) .. (a)--cycle;

  \draw[auxiliary] (a)--(d);
  \draw[marked] (a)--(b);
  \draw[marked] (b)--(c);
  \draw[marked] (c)--(d);
  \draw[reflex] (d).. controls (h1) and (h2) ..(a);

  \fill (a) circle (1.8pt) node[below left=3pt] {$a$};
  \fill (b) circle (1.8pt) node[below right=3pt] {$b$};
  \fill (c) circle (1.8pt) node[above right=3pt] {$c$};
  \fill (d) circle (1.8pt) node[above left=3pt] {$d$};

  \coordinate (Zfirst) at (1.232986,4.798080);
  \coordinate (Zsecond) at (2.056400,3.933517);
  \coordinate (Zpenultimate) at (2.004300,1.543500);
  \coordinate (Zlast) at (1.202288,.709313);
  \fill (Zfirst) circle (1.5pt) node[right=5pt] {$Z_1$};
  \fill (Zsecond) circle (1.5pt) node[right=5pt] {$Z_2$};
  \fill (Zpenultimate) circle (1.5pt) node[right=5pt] {$Z_{m-1}$};
  \fill (Zlast) circle (1.5pt) node[right=5pt] {$Z_m$};
  \node at (2.87,2.77) {$\vdots$};

  \node[align=center,text=black!65] at (1.15,2.80)
    {$K$\\[3pt]\footnotesize convex pocket\\[-1pt]\footnotesize removed};
  \node[align=center,text=FourCornerBlue!85!black] at (4.95,2.75)
    {$P$\\[3pt]\footnotesize retained region};

  \node[font=\normalsize] at (3.35,6.35)
    {$D_m(a,b,c,d;\boldsymbol Z)$};
\end{tikzpicture}
\caption{A generic configuration in the support of the 
``crescent moon'' indicator $D_m(a,b,c,d;\boldsymbol Z)$. The four marked points are convex
corners of the blue region
$P={\operatorname{conv}(a,b,c,d)\setminus K}$.
The smooth thin curve schematically represents the ordered reflex
chain $d\to Z_1\to\cdots\to Z_m\to a$; the grey pocket
$K=(a,d,Z_1,\ldots,Z_m)$ is convex.
The dashed chord $[a,d]$ closes the pocket and is auxiliary.
The arrows follow the boundary order
$a\to b\to c\to d\to Z_1\to\cdots\to Z_m\to a$.}
\label{fig:D-four-convex-corners}
\end{figure}

\paragraph{The four-vertex generalization (crescent moon).}
Initially let $(a,b,c,d)$ be a strictly convex ordered quadrilateral,
and put $\sigma=\operatorname{sgn}\bigl((c-a)\cdot(b-a)\bigr)$.
Extend the same notation by defining
\begin{equation}
 D_m(a,b,c,d;\boldsymbol Z)
 =\sigma^m\,\boldsymbol 1_{\left\{
 \begin{smallmatrix}
 Z_i\in\operatorname{int}\operatorname{conv}(a,b,c,d)\,,\\
 (a,d,Z_1,\ldots,Z_m)\text{ is strictly convex}\rule{0pt}{11pt}\\
 \text{with orientation }-\sigma
 \end{smallmatrix}\right\}}\,.
 \label{eq:AAAM-geom-four-indicator}
\end{equation}
It tests the polygon (it looks a bit like the crescent moon)
\begin{equation}
 a\longrightarrow b\longrightarrow c\longrightarrow d
 \longrightarrow Z_1\longrightarrow\cdots\longrightarrow Z_m
 \longrightarrow a\,,
 \label{eq:AAAM-geom-four-boundary}
\end{equation}
whose four marked corners are convex and whose moving corners are
reflex. Its region is the outer quadrilateral with the convex pocket
$K=(a,d,Z_1,\ldots,Z_m)$ removed, see Figure \ref{fig:D-four-convex-corners}. Thus the additional marked argument
of $D_m$ has a direct geometric meaning. For the geometric proof we restrict ourselves to the case
where $(a,b,c,d)$ is a strictly convex ordered quadrilateral. 
The algebraic proof above applies to arbitrary generic
configurations of the four points.

\paragraph{Two tangent-cut decompositions.}
Set $Z_0=d$ and $Z_{m+1}=a$. The geometric identity we need is
\begin{equation}
\begin{aligned}
 D_m(a,b,c,d;\boldsymbol Z)
 &=\sum_{r=0}^m
 D_r(Z_{r+1},c,d;Z_1,\ldots,Z_r)
 D_{m-r}(a,b,c;Z_{r+1},\ldots,Z_m)\\
 &=\sum_{r=0}^m
 D_r(b,c,d;Z_1,\ldots,Z_r)
 D_{m-r}(a,b,Z_r;Z_{r+1},\ldots,Z_m)\,.
 \end{aligned}
 \label{eq:AAAM-geom-two-partitions}
\end{equation}
Each sum partitions the same space of ordered configurations. On
its support exactly one term of each sum is nonzero, with value $\sigma^m$.

\begin{figure}[htbp]
\centering
\begin{tikzpicture}[x=1.1cm,y=1.1cm,font=\small,
  line cap=round,line join=round]
  \definecolor{AAAMcutblue}{RGB}{31,105,160}
  \definecolor{AAAMcutorange}{RGB}{205,119,31}
  \begin{scope}
    \coordinate (a) at (0,0);
    \coordinate (b) at (4,0);
    \coordinate (c) at (4,4);
    \coordinate (d) at (0,4);
    \coordinate (Z1) at (1.8,3.5);
    \coordinate (Z2) at (2.05,2);
    \coordinate (Z3) at (1.1,.8);
    \path[fill=gray!13] (a)--(d)--(Z1)--(Z2)--(Z3)--cycle;
    \path[fill=AAAMcutorange,fill opacity=.24]
      (b)--(c)--(d)--(Z1)--cycle;
    \path[fill=AAAMcutblue,fill opacity=.20]
      (a)--(b)--(Z1)--(Z2)--(Z3)--cycle;
    \draw[gray!55,line width=.5pt] (a)--(d);
    \draw[line width=.9pt] (a)--(b)--(c)--(d)--(Z1)--(Z2)--(Z3)--cycle;
    \draw[dash pattern=on 4pt off 2.5pt,line width=1pt] (b)--(Z1);
    \fill (a) circle (1.5pt) node[below left=2pt] {$a$};
    \fill (b) circle (1.5pt) node[below right=2pt] {$b$};
    \fill (c) circle (1.5pt) node[above right=2pt] {$c$};
    \fill (d) circle (1.5pt) node[above left=2pt] {$d$};
    \fill (Z1) circle (1.6pt) node[above right=0pt] {$Z_1$};
    \fill (Z2) circle (1.6pt) node[right=3pt] {$Z_2$};
    \fill (Z3) circle (1.6pt) node[below right=2pt] {$Z_3$};
    \node[anchor=south] at (2,4.55) {Cut from $b$};
    \node[anchor=south] at (0.8,2) {$K$};
  \end{scope}
  \begin{scope}[xshift=6.2cm]
    \coordinate (a) at (0,0);
    \coordinate (b) at (4,0);
    \coordinate (c) at (4,4);
    \coordinate (d) at (0,4);
    \coordinate (Z1) at (1.8,3.5);
    \coordinate (Z2) at (2.05,2);
    \coordinate (Z3) at (1.1,.8);
    \path[fill=gray!13] (a)--(d)--(Z1)--(Z2)--(Z3)--cycle;
    \path[fill=AAAMcutorange,fill opacity=.24]
      (Z3)--(c)--(d)--(Z1)--(Z2)--cycle;
    \path[fill=AAAMcutblue,fill opacity=.20]
      (a)--(b)--(c)--(Z3)--cycle;
    \draw[gray!55,line width=.5pt] (a)--(d);
    \draw[line width=.9pt] (a)--(b)--(c)--(d)--(Z1)--(Z2)--(Z3)--cycle;
    \draw[dash pattern=on 4pt off 2.5pt,line width=1pt] (c)--(Z3);
    \fill (a) circle (1.5pt) node[below left=2pt] {$a$};
    \fill (b) circle (1.5pt) node[below right=2pt] {$b$};
    \fill (c) circle (1.5pt) node[above right=2pt] {$c$};
    \fill (d) circle (1.5pt) node[above left=2pt] {$d$};
    \fill (Z1) circle (1.6pt) node[above right=0pt] {$Z_1$};
    \fill (Z2) circle (1.6pt) node[above left=2pt] {$Z_2$};
    \fill (Z3) circle (1.6pt) node[below right=2pt] {$Z_3$};
    \node[anchor=south] at (2,4.55) {Cut from $c$};
    \node[anchor=south] at (0.8,2) {$K$};
  \end{scope}
\end{tikzpicture}
\caption{Two internal cuts of the same four-corner configuration,
with the same convex pocket $K$ removed (light grey).
The left partition gives
$D_1(b,c,d;Z_1)D_2(a,b,Z_1;Z_2,Z_3)$;
the right partition gives
$D_2(Z_3,c,d;Z_1,Z_2)D_1(a,b,c;Z_3)$. 
Both products equal $D_3(a,b,c,d;Z_1,Z_2,Z_3)=1$ here.
The orange and blue polygons display the two factors in each product:
the cuts realize two factorizations of the same configuration indicator.}
\label{fig:AAAM-four-corner-internal-cuts}
\end{figure}
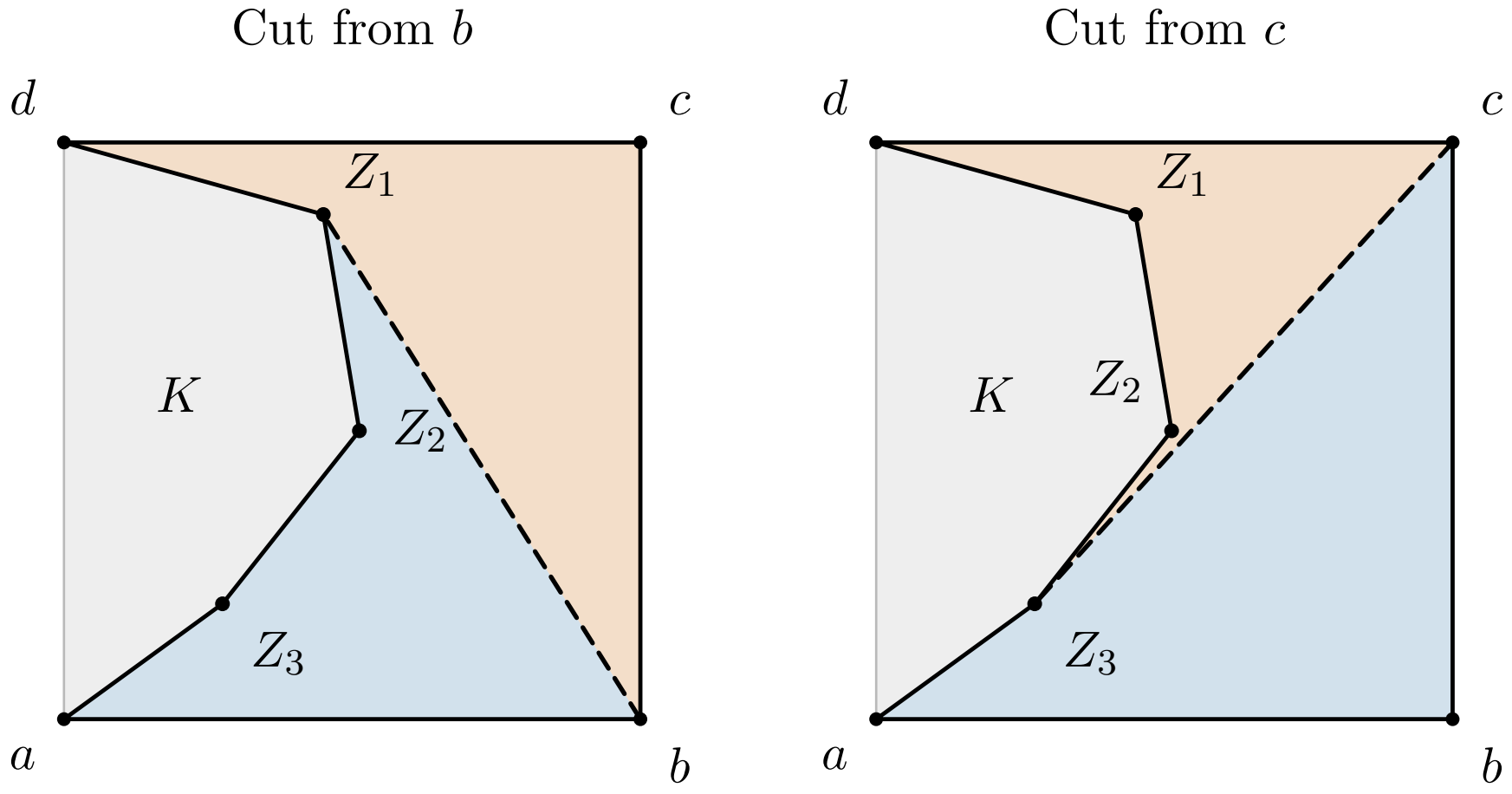

It is easier to see that this is true from the Figure \ref{fig:AAAM-four-corner-internal-cuts}, but let us add a few words as well. First take counterclockwise orientation. From $b$,
one supporting (``supporting'' means ``tangent'', but in the discrete sense, since we have piecewise linear curves) ray to the convex pocket $K$ touches $a$, since
$ab$ is an outer edge. The other supporting ray touches a unique
vertex $Z_r$, with $0\leq r\leq m$. The segment $[b,Z_r]$ lies
outside the pocket and cuts the polygon into
\begin{equation}
 (b,c,d,Z_1,\ldots,Z_r)\,,\qquad
 (a,b,Z_r,Z_{r+1},\ldots,Z_m)\,.
 \label{eq:AAAM-geom-b-pieces}
\end{equation}
At an internal contact, the first piece retains a reflex angle at
$Z_r$, while the second has a convex marked corner there. All other
moving corners remain reflex. These are exactly the two swallowtails
in the second sum of \eqref{eq:AAAM-geom-two-partitions}.
The contact is unique because a convex polygon has two extreme
supporting directions from an external point; one is already fixed.
Contacts along an entire edge occur only on excluded walls.

The same construction from $c$ has the fixed supporting ray towards
$d$. Its other supporting ray touches a unique $Z_{r+1}$,
$0\leq r\leq m$, and the cut produces
\begin{equation}
 (Z_{r+1},c,d,Z_1,\ldots,Z_r)\,,\qquad
 (a,b,c,Z_{r+1},\ldots,Z_m)\,.
 \label{eq:AAAM-geom-c-pieces}
\end{equation}
These give the first sum. At an endpoint contact one of the pieces
is an ordinary triangle and contributes $D_0=1$. These terms at $r=0,m$ give four terms (two from the first line of \eqref{eq:AAAM-geom-two-partitions} and two from the second one). They have one factor with no moving
arguments. Since $D_0=1$, $Z_0=d$, and $Z_{m+1}=a$, they reduce to
\[
\begin{aligned}
 \text{first sum}\,,\quad r=0:\quad&
 D_0(Z_1,c,d)\,D_m(a,b,c;\boldsymbol Z)
 =D_m(a,b,c;\boldsymbol Z)\,,\\
 \text{first sum}\,,\quad r=m:\quad&
 D_m(a,c,d;\boldsymbol Z)\,D_0(a,b,c)
 =D_m(a,c,d;\boldsymbol Z)\,,\\
 \text{second sum}\,,\quad r=0:\quad&
 D_0(b,c,d)\,D_m(a,b,d;\boldsymbol Z)
 =D_m(a,b,d;\boldsymbol Z)\,,\\
 \text{second sum}\,,\quad r=m:\quad&
 D_m(b,c,d;\boldsymbol Z)\,D_0(a,b,Z_m)
 =D_m(b,c,d;\boldsymbol Z)\,.
\end{aligned}
\]
Geometrically, these cuts separate off the triangular pieces
$(Z_1,c,d)$, $(a,b,c)$, $(b,c,d)$, and $(a,b,Z_m)$, respectively.
The other piece retains all $m$ moving arguments. The endpoint contribution of the second sum minus that of the first
is precisely
\begin{align}
 D_m(b,c,d;\boldsymbol Z)-D_m(a,c,d;\boldsymbol Z)
 +D_m(a,b,d;\boldsymbol Z)-D_m(a,b,c;\boldsymbol Z)
 =(d_{\rm AS}D_m)(a,b,c,d;\boldsymbol Z)\,.
\end{align}
Consequently, equality of the two decompositions identifies this
AS-differential with the internal terms of the first sum minus
those of the second, with $1\leq r\leq m-1$.

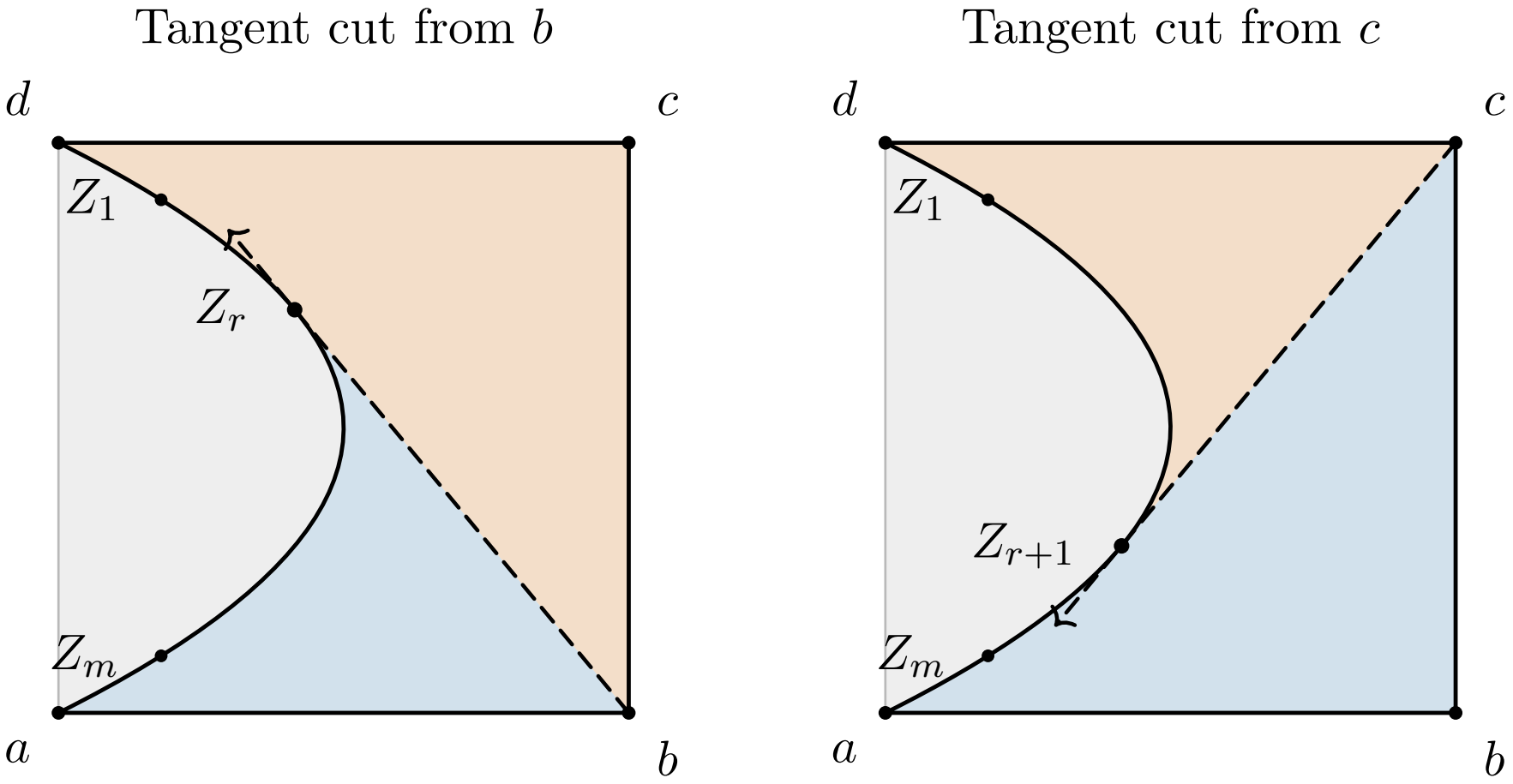
\begin{figure}[htbp]
\centering
\begin{tikzpicture}[x=1.1cm,y=1.1cm,font=\small,
  line cap=round,line join=round]
  \definecolor{AAAMcutblue}{RGB}{31,105,160}
  \definecolor{AAAMcutorange}{RGB}{205,119,31}
  \foreach \panel in {0,1}{
    \begin{scope}[shift={({5.8*\panel},0)}]
      \coordinate (a) at (0,0);
      \coordinate (b) at (4,0);
      \coordinate (c) at (4,4);
      \coordinate (d) at (0,4);
      \ifnum\panel=0
        \pgfmathsetmacro{\qy}{2*sqrt(2)}
      \else
        \pgfmathsetmacro{\qy}{4-2*sqrt(2)}
      \fi
      \pgfmathsetmacro{\qx}{4*sqrt(2)-4}
      \coordinate (q) at (\qx,\qy);
      \coordinate (u1) at ({2*(4-\qy)/3},{(8+\qy)/3});
      \coordinate (u2) at
        ({\qx+(4-\qy)*(2-\qy)/3},{(4+2*\qy)/3});
      \coordinate (l1) at ({\qx-\qy*(2-\qy)/3},{2*\qy/3});
      \coordinate (l2) at ({2*\qy/3},{\qy/3});
      \path[fill=gray!13] (a)--(d)
        .. controls (u1) and (u2) .. (q)
        .. controls (l1) and (l2) .. (a)--cycle;
      \ifnum\panel=0
        \path[fill=AAAMcutorange,fill opacity=.24]
          (b)--(c)--(d) .. controls (u1) and (u2) .. (q)--cycle;
        \path[fill=AAAMcutblue,fill opacity=.20]
          (a)--(b)--(q) .. controls (l1) and (l2) .. (a)--cycle;
        \node[anchor=south] at (2,4.5) {Tangent cut from $b$};
      \else
        \path[fill=AAAMcutorange,fill opacity=.24]
          (q)--(c)--(d) .. controls (u1) and (u2) .. (q)--cycle;
        \path[fill=AAAMcutblue,fill opacity=.20]
          (a)--(b)--(c)--(q)
          .. controls (l1) and (l2) .. (a)--cycle;
        \node[anchor=south] at (2,4.5) {Tangent cut from $c$};
      \fi
      \draw[gray!55,line width=.5pt] (a)--(d);
      \draw[line width=.9pt] (a)--(b)--(c)--(d)
        .. controls (u1) and (u2) .. (q)
        .. controls (l1) and (l2) .. (a);
      \ifnum\panel=0
        \draw[->,dash pattern=on 4pt off 2.5pt,line width=.85pt]
          (b)--({\qx+.20*(\qx-4)},{1.20*\qy});
        \fill (q) circle (1.7pt) node[left=6pt] {$Z_r$};
      \else
        \draw[->,dash pattern=on 4pt off 2.5pt,line width=.85pt]
          (c)--({\qx+.20*(\qx-4)},{\qy+.20*(\qy-4)});
        \fill (q) circle (1.7pt) node[left=6pt] {$Z_{r+1}$};
      \fi
      \fill (.72,3.6) circle (1.4pt)
        node[left=5pt] {$Z_1$};
      \fill (.72,.4) circle (1.4pt)
        node[left=5pt] {$Z_m$};
      \fill (a) circle (1.5pt) node[below left=2pt] {$a$};
      \fill (b) circle (1.5pt) node[below right=2pt] {$b$};
      \fill (c) circle (1.5pt) node[above right=2pt] {$c$};
      \fill (d) circle (1.5pt) node[above left=2pt] {$d$};
    \end{scope}
  }
\end{tikzpicture}
\caption{A smooth schematic of the ordered reflex chain
$d\to Z_1\to\cdots\to Z_m\to a$, bounding the grey convex pocket.
The dashed supporting rays touch the curve at $Z_r$ and $Z_{r+1}$;
the segments up to these contacts are the two types of cut.
Orange and blue indicate the two swallowtail factors in each
decomposition. Each panel uses its own cut index $r$.}
\label{fig:AAAM-smooth-tangent-cuts}
\end{figure}

\begin{figure}[htbp]
\centering
\begin{tikzpicture}[x=1.1cm,y=1.1cm,font=\small,
  line cap=round,line join=round]
  \definecolor{AAAMcutblue}{RGB}{31,105,160}
  \definecolor{AAAMcutorange}{RGB}{205,119,31}
  \foreach \panel in {0,1}{
    \begin{scope}[shift={({5.8*\panel},0)}]
      \coordinate (a) at (0,0);
      \coordinate (b) at (4,0);
      \coordinate (c) at (4,4);
      \coordinate (d) at (0,4);
      \ifnum\panel=0
        \pgfmathsetmacro{\qy}{2.2}
      \else
        \pgfmathsetmacro{\qy}{1.8}
      \fi
      \pgfmathsetmacro{\qx}{2*\qy-\qy*\qy/2}
      \coordinate (q) at (\qx,\qy);
      \coordinate (u1) at ({2*(4-\qy)/3},{(8+\qy)/3});
      \coordinate (u2) at
        ({\qx+(4-\qy)*(2-\qy)/3},{(4+2*\qy)/3});
      \coordinate (l1) at ({\qx-\qy*(2-\qy)/3},{2*\qy/3});
      \coordinate (l2) at ({2*\qy/3},{\qy/3});
      \path[fill=gray!13] (a)--(d)
        .. controls (u1) and (u2) .. (q)
        .. controls (l1) and (l2) .. (a)--cycle;
      \ifnum\panel=0
        \path[fill=AAAMcutorange,fill opacity=.24]
          (b)--(c)--(d) .. controls (u1) and (u2) .. (q)--cycle;
        \path[fill=AAAMcutblue,fill opacity=.20]
          (a)--(b)--(q) .. controls (l1) and (l2) .. (a)--cycle;
        \node[anchor=south] at (2,4.5) {Non-tangent cut from $b$};
      \else
        \path[fill=AAAMcutorange,fill opacity=.24]
          (q)--(c)--(d) .. controls (u1) and (u2) .. (q)--cycle;
        \path[fill=AAAMcutblue,fill opacity=.20]
          (a)--(b)--(c)--(q)
          .. controls (l1) and (l2) .. (a)--cycle;
        \node[anchor=south] at (2,4.5) {Non-tangent cut from $c$};
      \fi
      \draw[gray!55,line width=.5pt] (a)--(d);
      \draw[line width=.9pt] (a)--(b)--(c)--(d)
        .. controls (u1) and (u2) .. (q)
        .. controls (l1) and (l2) .. (a);
      \ifnum\panel=0
        \draw[dash pattern=on 4pt off 2.5pt,line width=.85pt]
          (b)--(q);
        \fill (q) circle (1.7pt) node[left=6pt] {$Z_r$};
        \pgfmathsetmacro{\angA}{atan2(-\qy,4-\qx)}
        \pgfmathsetmacro{\angB}{atan2(1,2-\qy)}
        \node[text=red!70!black] at (3,3.2) {$D_r=0$};
      \else
        \draw[dash pattern=on 4pt off 2.5pt,line width=.85pt]
          (c)--(q);
        \fill (q) circle (1.7pt) node[left=6pt] {$Z_{r+1}$};
        \pgfmathsetmacro{\angA}{atan2(-1,\qy-2)}
        \pgfmathsetmacro{\angB}{atan2(4-\qy,4-\qx)}
        \node[text=red!70!black] at (3,.8) {$D_{m-r}=0$};
      \fi
      \draw[red!70!black,line width=.8pt]
        (q) ++(\angA:.38) arc (\angA:\angB:.38);
      \node[text=red!70!black,font=\scriptsize] at
        ({\qx+.66*cos((\angA+\angB)/2)},
         {\qy+.66*sin((\angA+\angB)/2)}) {$<\pi$};
      \fill (.72,3.6) circle (1.4pt)
        node[left=5pt] {$Z_1$};
      \fill (.72,.4) circle (1.4pt)
        node[left=5pt] {$Z_m$};
      \fill (a) circle (1.5pt) node[below left=2pt] {$a$};
      \fill (b) circle (1.5pt) node[below right=2pt] {$b$};
      \fill (c) circle (1.5pt) node[above right=2pt] {$c$};
      \fill (d) circle (1.5pt) node[above left=2pt] {$d$};
    \end{scope}
  }
\end{tikzpicture}
\caption{Non-tangent cuts of the same smooth schematic of the reflex
chain. The marked angle is convex, whereas the corresponding moving
vertex must be reflex. Thus the orange factor on the left satisfies
$D_r(b,c,d;Z_1,\ldots,Z_r)=0$, and the blue factor on the right satisfies
$D_{m-r}(a,b,c;Z_{r+1},\ldots,Z_m)=0$.
Each cut therefore gives a zero product. The cut index $r$ is
independent in the two panels.}
\label{fig:AAAM-nontangent-zero-cuts}
\end{figure}
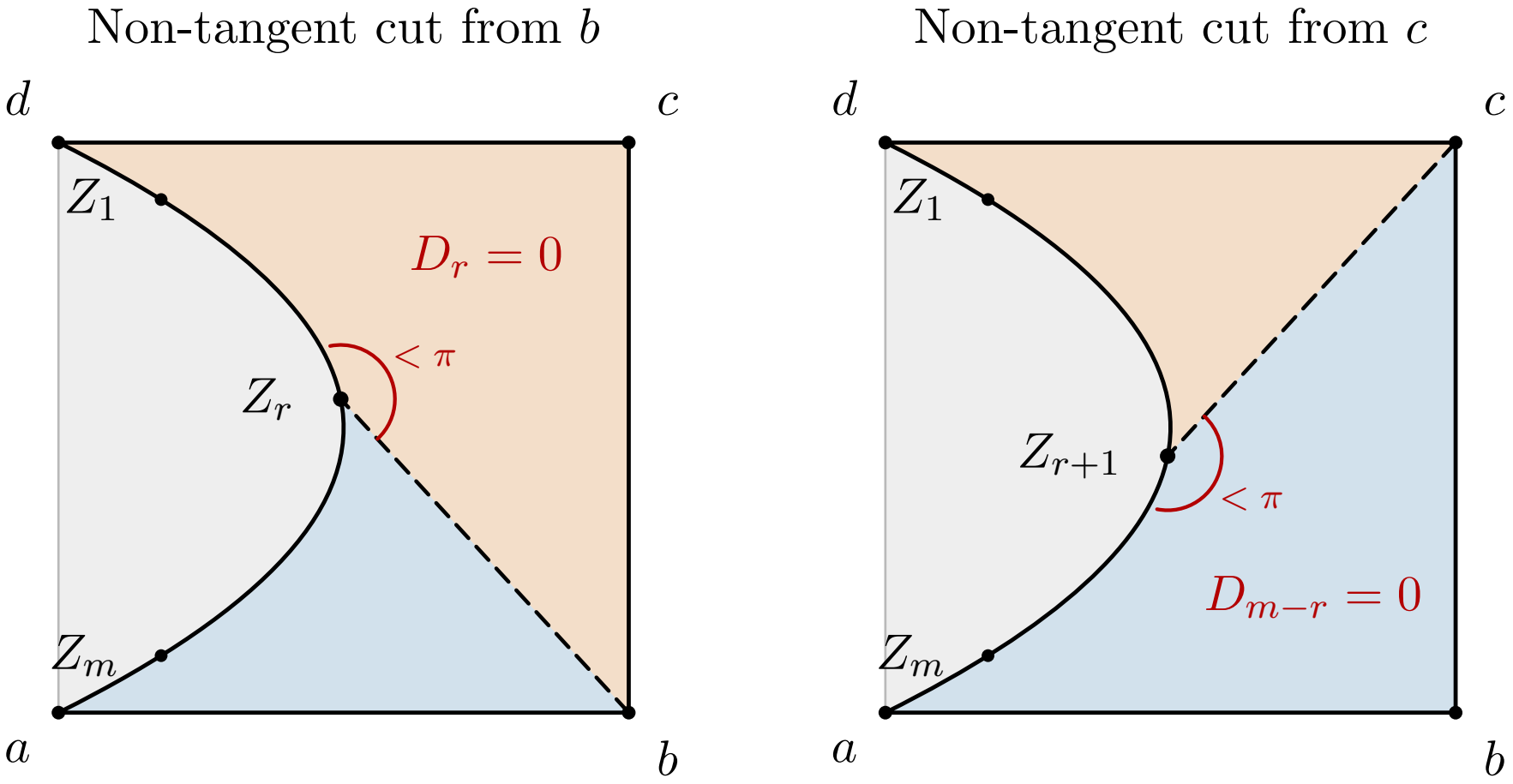

An illustration better adapted to the most general case is on Figure \ref{fig:AAAM-smooth-tangent-cuts}. Here, an arbitrary sequence of concave vertices is replaced by a concave curve. It is clear that only the cut along the supporting/tangent ray contributes.\footnote{In reality, for a finite number of points, a tangent cut is along the ray that passes through vertex such that all other vertices are on one side with respect to it. } A cut along any other ray gives zero since some segments are not concave, see Figure \ref{fig:AAAM-nontangent-zero-cuts}.

\subsection{Master action}
The ``master action'' $S(x_1,...,x_n)$ is a very convenient object to work with since it does not make the output argument special and it also incorporates the dualities for the same reason. In addition, the Stasheff relations can nicely be written in terms of $S$ \cite{Sharapov:2023erv}. Therefore, we expect to get more insight by working with the master action. 

Work in the flat AS-frame and define the scalar-valued map (``master action'') as before (we first consider the case when the algebra arguments are adjacent)
\begin{equation}
 S( a, b,\alpha_1,\ldots,\alpha_m,\alpha_{m+1})
 :=\big\langle m_{m+2}( a, b,\alpha_1,\ldots,\alpha_m),\alpha_{m+1}\big\rangle\,,
 \qquad m\geq1\,.
 \label{eq:scalar-D-functional}
\end{equation}
We order the pairing with the algebra-valued output first.
The paired module is labelled $\alpha_{m+1}$ because it is appended on
the right; its label and position agree with the cyclic boundary
order. 
Since $\langle f,\alpha\rangle=-\langle \alpha,f\rangle$, reversing this
order multiplies every scalar formula below by one overall minus
sign. Let $p_1,p_2$ label the algebra arguments and
$q_1,\ldots,q_{m+1}$ the module arguments. The symbol is defined
by evaluating \eqref{eq:scalar-D-functional} on the corresponding
plane waves $e^{y\cdot p_i}$ and $e^{y\cdot q_j}$.

\paragraph{The complete scalar symbol.}
In our pairing convention, contraction with $\alpha_{m+1}$ replaces the
output spinor by $p_0=-q_{m+1}$. Consequently,
\begin{equation}
 S(p_1,p_2;q_1,\ldots,q_{m+1})
 =F_{m+2}(-q_{m+1},p_1,p_2,q_1,\ldots,q_m)\,,
 \label{eq:scalar-D-from-F}
\end{equation}
where $F$ is the symbol of the vertex, and the full symbol is
\begin{equation}
 \boxed{\begin{aligned}
 S(p_1,p_2;q_1,\ldots,q_{m+1})
 ={}&(-1)^m\int_{(\mathbb R^2)^m}\prod_{i=1}^{m}d^2Z_i\,
 D_m(0,p_1,p_1+p_2;Z_1,\ldots,Z_m)\\
 &\quad\times\exp\!\left[
 \sum_{i=1}^{m+1}(Z_{i-1}-Z_i)\cdot q_i\right]\,,\\
 &\hspace{25mm}Z_0=p_1+p_2\,,\qquad Z_{m+1}=0\,.
 \end{aligned}}
 \label{eq:scalar-D-full-symbol}
\end{equation}
The meaning of the module labels is particularly transparent if
only the algebra arguments are plane waves. For
$\mathsf a(y)=e^{y\cdot p_1}$ and
$\mathsf b(y)=e^{y\cdot p_2}$, the same formula reads
\begin{equation}\notag
 \begin{aligned}
 &S(\mathsf a,\mathsf b,\alpha_1,\ldots,\alpha_m,\alpha_{m+1})
 =(-1)^m\int\prod_{i=1}^{m}d^2Z_i\,
 D_m(0,p_1,p_1+p_2;\boldsymbol Z)\,
 \prod_{i=1}^{m+1}\alpha_i(Z_{i-1}-Z_i)\,.
 \end{aligned}
\end{equation}
Thus the module functions are evaluated on integration edges;
the external spinors $q_i$ are their dual symbol variables, not
the positions $Z_i$. The Eq. above prefers the origin to the rest of the points, which can be avoided. Choose any three points satisfying
$p_1=x_1-x_0$ and $p_2=x_2-x_1$.  Then the complete adjacent scalar
symbol is
\begin{equation}
\begin{aligned}
 &S(x_1-x_0,x_2-x_1;q_1,\ldots,q_{m+1})\\
 &\quad=(-1)^m\int\prod_{i=1}^{m}d^2Z_i\,
 D_m(x_0,x_1,x_2;Z_1,\ldots,Z_m)
 \exp\!\left[-\sum_{i=1}^{m+1}e_i\cdot q_i\right]\,,\\
 &\hspace{20mm}Z_0=x_2\,,\qquad Z_{m+1}=x_0\,,\qquad
 e_i=Z_i-Z_{i-1}\,.
 \end{aligned}
 \label{eq:of2-adjacent-unanchored}
\end{equation}
Every quantity is invariant under a simultaneous translation of
$x_0,x_1,x_2,Z_1,\ldots,Z_m$. The cosmological constant can be added as follows
\begin{equation}
\begin{aligned}
 &S_\lambda(x_1-x_0,x_2-x_1;q_1,\ldots,q_{m+1})\\
 &\quad=(-1)^m\int\prod_{i=1}^{m}d^2Z_i\,
 D_m(x_0,x_1,x_2;Z_1,\ldots,Z_m)
 \exp\!\left[
 -\sum_{i=1}^{m+1}e_i\cdot q_i
 +\lambda\mathcal A
 \right],\\
 &\hspace{15mm}
 Z_0=x_2,\qquad Z_{m+1}=x_0,\qquad
 e_i=Z_i-Z_{i-1},
 \end{aligned}
 \label{eq:of2-adjacent-unanchored-lambda}
\end{equation}
The area factor has the equivalent expressions
\begin{equation}
\begin{aligned}
 \mathcal A
 &=x_0\cdot x_1+x_1\cdot x_2
   +\sum_{i=1}^{m+1}Z_{i-1}\cdot Z_i=(x_1-x_0)\cdot(x_2-x_1)
   +\sum_{1\le i<j\le m+1}e_i\cdot e_j.
 \end{aligned}
 \label{eq:of2-adjacent-area}
\end{equation}

\begin{figure}[htbp]
\centering
\begin{tikzpicture}[x=1.2cm,y=1.15cm,font=\small,
  line cap=round,line join=round,
  directed/.style={line width=.95pt,
    postaction={decorate},
    decoration={markings,mark=at position .53 with {\arrow{Latex}}}},
  edge label/.style={fill=white,fill opacity=.92,text opacity=1,
    inner sep=1.5pt},
  point label/.style={fill=white,fill opacity=.88,text opacity=1,
    inner sep=1pt}]
  \definecolor{SwallowBlue}{RGB}{31,105,160}
  \coordinate (x0) at (0,0);
  \coordinate (x1) at (7,0);
  \coordinate (x2) at (6.1,4.6);
  \coordinate (z1) at (5.76,3.655);
  \coordinate (z2) at (5.215,2.8);
  \coordinate (zp) at (4.175,1.8);
  \coordinate (zi) at (2.775,.96);
  \coordinate (zm) at (1.489,.435);

  \path[fill=SwallowBlue!20]
    (x0)--(x1)--(x2)--(z1)--(z2)
    .. controls (4.92,2.47) and (4.56,2.11) .. (zp)
    --(zi)
    .. controls (2.39,.77) and (1.96,.59) .. (zm)
    --cycle;

  \path[fill=gray!7]
    (x0)--(x2)--(z1)--(z2)
    .. controls (4.92,2.47) and (4.56,2.11) .. (zp)
    --(zi)
    .. controls (2.39,.77) and (1.96,.59) .. (zm)
    --cycle;
  \path[pattern=north east lines,pattern color=gray!40]
    (x0)--(x2)--(z1)--(z2)
    .. controls (4.92,2.47) and (4.56,2.11) .. (zp)
    --(zi)
    .. controls (2.39,.77) and (1.96,.59) .. (zm)
    --cycle;
  \draw[gray!65,densely dashed] (x0)--(x2);

  \draw[directed,SwallowBlue,line width=1.15pt] (x0)--(x1)
    node[midway,below=9pt,text=SwallowBlue] {$p_1=x_1-x_0$};
  \draw[directed,SwallowBlue,line width=1.15pt] (x1)--(x2)
    node[midway,right=9pt,text=SwallowBlue] {$p_2=x_2-x_1$};

  \draw[directed] (x2)--(z1)
    node[midway,left=7pt,edge label] {$e_1$};
  \draw[directed] (z1)--(z2)
    node[midway,left=7pt,edge label] {$e_2$};
  \draw[directed] (z2)
    .. controls (4.92,2.47) and (4.56,2.11) .. (zp);
  \node[edge label,rotate=43] at (4.43,2.63) {$\cdots$};
  \draw[directed] (zp)--(zi)
    node[midway,below right=6pt,edge label] {$e_i$};
  \draw[directed] (zi)
    .. controls (2.39,.77) and (1.96,.59) .. (zm);
  \node[edge label,rotate=22] at (2.08,1.03) {$\cdots$};
  \draw[directed] (zm)--(x0)
    node[midway,above left=5pt,edge label] {$e_{m+1}$};

  \fill (x0) circle (1.7pt) node[below left=5pt] {$x_0=Z_{m+1}$};
  \fill (x1) circle (1.7pt) node[below right=5pt] {$x_1$};
  \fill (x2) circle (1.7pt) node[above=5pt] {$x_2=Z_0$};
  \fill (z1) circle (1.5pt) node[left=11pt,point label] {$Z_1$};
  \fill (z2) circle (1.5pt) node[right=6pt,point label] {$Z_2$};
  \fill (zp) circle (1.5pt) node[above left=5pt,point label] {$Z_{i-1}$};
  \fill (zi) circle (1.5pt) node[below right=5pt,point label] {$Z_i$};
  \fill (zm) circle (1.5pt) node[above=5pt,point label] {$Z_m$};
\end{tikzpicture}
\caption{A generic swallowtail in the domain of
  $D_m(x_0,x_1,x_2;Z_1,\ldots,Z_m)$.
  The arrows follow $x_0\to x_1\to x_2\to Z_1\to\cdots\to Z_m\to x_0$,
  with $e_i=Z_i-Z_{i-1}$, so $p_1+p_2+\sum_{i=1}^{m+1}e_i=0$.
  The hatched convex pocket is removed from the supporting triangle;
  the curved portions represent omitted intermediate vertices.}
\label{fig:adjacent-unanchored-swallowtail}
\end{figure}
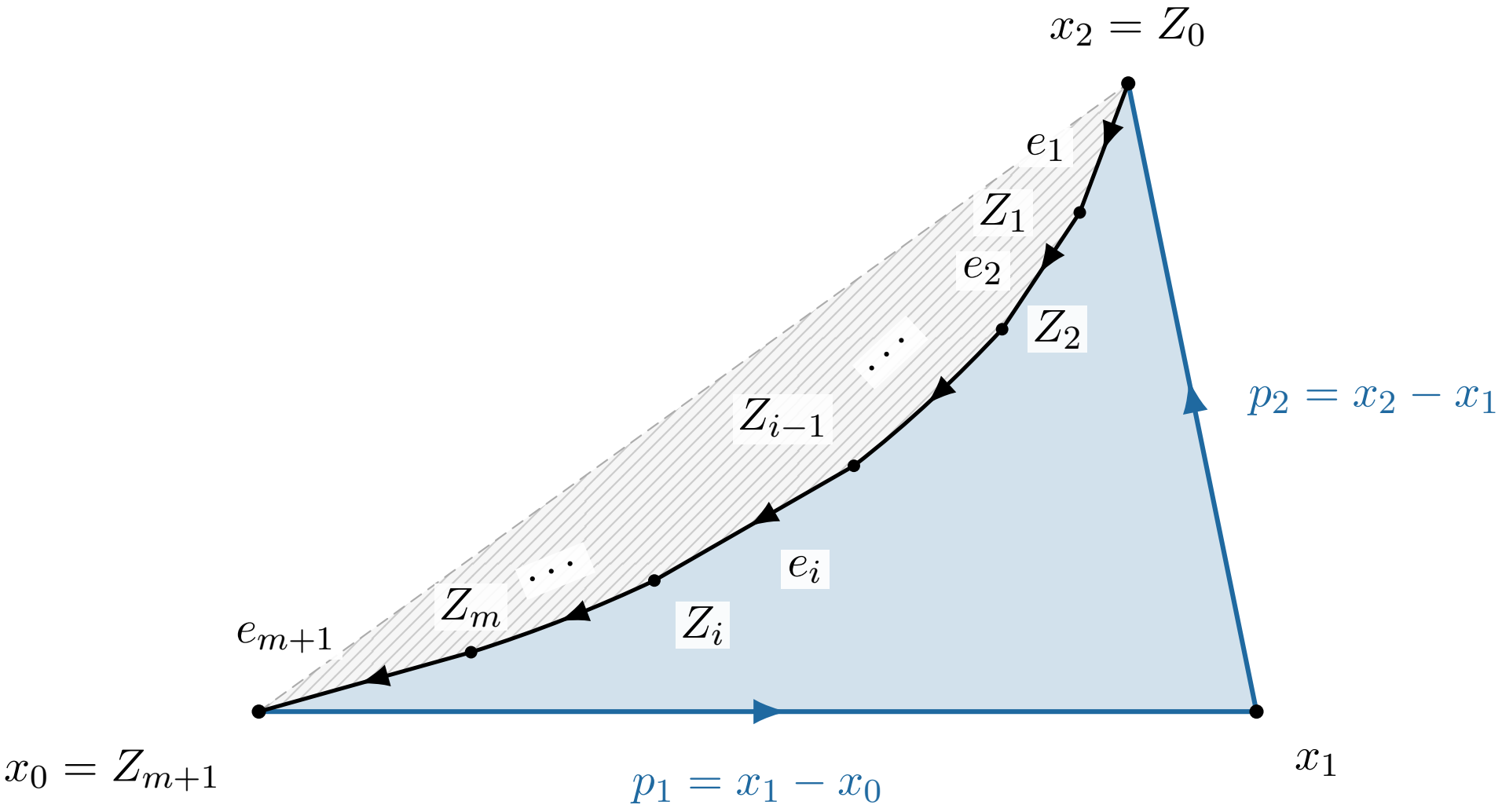

\paragraph{The AS points and geometric translation.}
Write $p_1=b-a$, $p_2=c-b$, and put $Z_0=c$, $Z_{m+1}=a$. The unanchored
version of \eqref{eq:scalar-D-full-symbol} uses
$D_m(a,b,c;\boldsymbol Z)$ and the exponent
\begin{equation}
 \sum_{i=1}^{m+1}(Z_{i-1}-Z_i)\cdot q_i\,.
 \label{eq:scalar-D-unanchored-phase}
\end{equation}
The cyclic assignment of arguments to sides is
\begin{equation}
 a\xrightarrow{\;\mathsf a\;}b
 \xrightarrow{\;\mathsf b\;}c
 \xrightarrow{\;\alpha_1\;}Z_1
 \longrightarrow\cdots
 \xrightarrow{\;\alpha_m\;}Z_m
 \xrightarrow{\;\alpha_{m+1}\;}a\,.
 \label{eq:scalar-D-boundary}
\end{equation}
The two algebra momenta are the forward edges $b-a,c-b$.
With the same forward convention for module sides, define
\begin{equation}
 e_i=Z_i-Z_{i-1}\,,\qquad i=1,\ldots,m+1\,.
 \label{eq:scalar-D-forward-edges}
\end{equation}
The module arguments correspond to the remaining edges $e_i$.

Simultaneously translating $a,b,c,Z_1,\ldots,Z_m$ leaves both
the indicator and every difference in
\eqref{eq:scalar-D-unanchored-phase} unchanged. The scalar integral
is therefore literally independent of the polygon's origin.
There are three fixed points for two algebra edges and $m$
integrated points for $m+1$ module edges; the latter satisfy
\begin{equation}
 p_1+p_2+\sum_{i=1}^{m+1}e_i=0\,,
 \qquad
 \sum_{i=1}^{m+1}(Z_{i-1}-Z_i)=c-a\,.
 \label{eq:scalar-D-closure}
\end{equation}
Hence one module edge is determined by the others and the fixed
algebra edges. The polygon has $m+3$ sides, matching the $m+3$
arguments of the scalar map.

The translation invariance implies 
\begin{equation}
 S(p_1,p_2;q_1+s,\ldots,q_{m+1}+s)
 =e^{(p_1+p_2)\cdot s}\,
 S(p_1,p_2;q_1,\ldots,q_{m+1})\,.
 \label{eq:scalar-D-module-shift}
\end{equation}
Thus the scalar symbol transforms covariantly under a common shift of the module momenta. Translating
the two algebra plane waves contributes
$e^{s\cdot(p_1+p_2)}$, while transforming all module arguments
shifts $q_i\mapsto q_i+s$, including $q_{m+1}$. These two factors cancel
by antisymmetry of the spinor product. Finally, \eqref{eq:scalar-D-module-shift} determines the common
module-momentum dependence from the $m$ differences $q_i-q_{m+1}$:
\begin{equation}
 \begin{aligned}
 S(p_1,p_2;q_1,\ldots,q_{m+1})
 ={}&e^{(p_1+p_2)\cdot q_{m+1}}\,
 S(p_1,p_2;q_1-q_{m+1},\ldots,q_m-q_{m+1},0)\,.
 \end{aligned}
 \label{eq:scalar-D-reconstruction}
\end{equation}

\subsubsection{From swallowtails to butterflies}
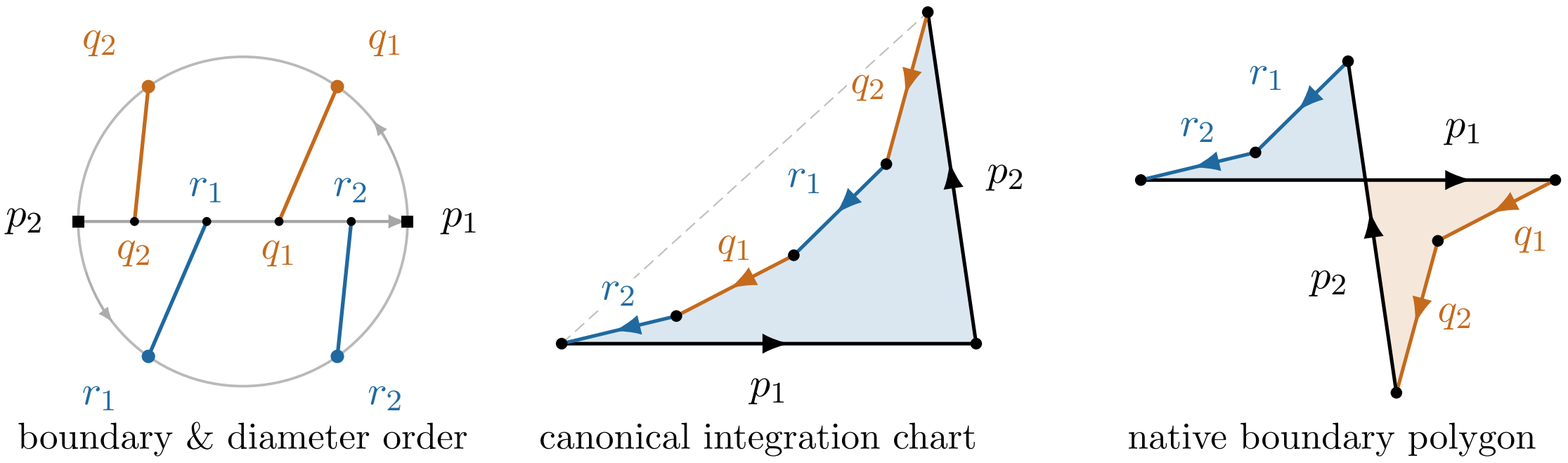
\begin{figure}[htbp]
\centering
\begin{tikzpicture}[font=\small,line cap=round,line join=round,
  directed/.style={line width=.95pt,postaction={decorate},
    decoration={markings,mark=at position .55 with {\arrow{Latex}}}},
  directed late/.style={line width=.95pt,postaction={decorate},
    decoration={markings,mark=at position .80 with {\arrow{Latex}}}},
  lab/.style={fill=white,fill opacity=.9,text opacity=1,inner sep=1pt}]
 \definecolor{Qorange}{RGB}{196,106,28}
 \definecolor{Rblue}{RGB}{31,105,160}
 \draw[gray!55,line width=.7pt] (0,0) circle (1.55);
 \draw[gray!65,-{Latex[length=1.5mm]}]
   (18:1.55) arc[start angle=18,end angle=38,radius=1.55];
 \draw[gray!65,-{Latex[length=1.5mm]}]
   (198:1.55) arc[start angle=198,end angle=218,radius=1.55];
 \draw[gray!70,-{Latex[length=1.8mm]},line width=.8pt] (-1.55,0)--(1.55,0);
 \coordinate (qa) at (55:1.55);
 \coordinate (qb) at (125:1.55);
 \coordinate (ra) at (235:1.55);
 \coordinate (rb) at (305:1.55);
 \draw[Qorange,line width=1pt] (qb)--(-1.02,0);
 \draw[Rblue,line width=1pt] (ra)--(-.34,0);
 \draw[Qorange,line width=1pt] (qa)--(.34,0);
 \draw[Rblue,line width=1pt] (rb)--(1.02,0);
 \foreach \x in {-1.02,-.34,.34,1.02}{\fill (\x,0) circle(1.2pt);}
 \node[below=4pt,lab,text=Qorange] at (-1.02,0) {$q_2$};
 \node[above=4pt,lab,text=Rblue] at (-.34,0) {$r_1$};
 \node[below=4pt,lab,text=Qorange] at (.34,0) {$q_1$};
 \node[above=4pt,lab,text=Rblue] at (1.02,0) {$r_2$};
 \fill (1.55,0) ++(-.055,-.055) rectangle ++(.11,.11);
 \fill (-1.55,0) ++(-.055,-.055) rectangle ++(.11,.11);
 \node[right=5pt] at (1.55,0) {$p_1$};
 \node[left=5pt] at (-1.55,0) {$p_2$};
 \fill[Qorange] (qa) circle(1.8pt) node[above right=4pt] {$q_1$};
 \fill[Qorange] (qb) circle(1.8pt) node[above left=4pt] {$q_2$};
 \fill[Rblue] (ra) circle(1.8pt) node[below left=4pt] {$r_1$};
 \fill[Rblue] (rb) circle(1.8pt) node[below right=4pt] {$r_2$};
 \node[font=\footnotesize] at (0,-2.05) {boundary \& diameter order};
 \begin{scope}[shift={(3.0,-1.15)},scale=1.3]
  \coordinate (a) at (0,0); \coordinate (b) at (3,0);
  \coordinate (c) at (2.65,2.4); \coordinate (z1) at (2.35,1.3);
  \coordinate (z2) at (1.68,.64); \coordinate (z3) at (.83,.20);
  \path[fill=Rblue!16] (a)--(b)--(c)--(z1)--(z2)--(z3)--cycle;
  \draw[gray!50,densely dashed] (a)--(c);
  \draw[directed] (a)--(b) node[midway,below=5pt] {$p_1$};
  \draw[directed] (b)--(c) node[midway,right=5pt] {$p_2$};
  \draw[directed,Qorange] (c)--(z1) node[midway,left=4pt,lab] {$q_2$};
  \draw[directed,Rblue] (z1)--(z2) node[midway,above left=3pt,lab] {$r_1$};
  \draw[directed,Qorange] (z2)--(z3) node[midway,above=5pt,lab] {$q_1$};
  \draw[directed,Rblue] (z3)--(a) node[midway,above=5pt,lab] {$r_2$};
  \foreach \p in {a,b,c,z1,z2,z3}{\fill (\p) circle(1.2pt);}
 \end{scope}
 \node[font=\footnotesize] at (4.85,-2.05) {canonical integration chart};
 \begin{scope}[shift={(8.45,.39)},scale=1.3]
  \coordinate (a) at (0,0); \coordinate (b) at (3,0);
  \coordinate (q) at (2.15,-.44); \coordinate (c) at (1.85,-1.54);
  \coordinate (d) at (1.5,.86); \coordinate (r) at (.83,.20);
  \coordinate (cross) at (1.625417,0);
  \path[fill=Qorange!16] (cross)--(b)--(q)--(c)--cycle;
  \path[fill=Rblue!16] (cross)--(d)--(r)--(a)--cycle;
  \draw[directed late] (a)--(b) node[pos=.78,above=5pt] {$p_1$};
  \draw[directed,Qorange] (b)--(q) node[midway,below right=3pt,lab] {$q_1$};
  \draw[directed,Qorange] (q)--(c) node[midway,right=4pt,lab] {$q_2$};
  \draw[directed] (c)--(d);
  \node[left=5pt] at (1.75,-.75) {$p_2$};
  \draw[directed,Rblue] (d)--(r) node[midway,above left=3pt,lab] {$r_1$};
  \draw[directed,Rblue] (r)--(a) node[midway,above=5pt,lab] {$r_2$};
  \foreach \p in {a,b,q,c,d,r}{\fill (\p) circle(1.2pt);}
 \end{scope}
 \node[font=\footnotesize] at (10.25,-2.05) {native boundary polygon};
\end{tikzpicture}
\caption{Three views of one disk contribution, with boundary word
 $(p_1,q_1,q_2,p_2,r_1,r_2)$ and diameter/bulk order
 $\pi=(q_2,r_1,q_1,r_2)$. The polygon panels use exactly the same
 directed edge vectors. The canonical chart retains the seed domain;
 their native order produces the butterfly. The latter is still
 restricted to the chamber selected by $\pi$. Squares on the disk
 denote algebra slots and circles denote module slots.}
\label{fig:disk-and-domain-orders}
\end{figure}

\paragraph{From vertices to edges.} The parameterization of the indicator function $D$ introduced above uses the vertices of a swallowtail. The edges correspond to algebra elements and to elements of the dual of the module, so it is natural to use the edges as arguments. We denote the
resulting function by $B$, and always list its arguments in their actual cyclic boundary order. We now allow module edges in both hemispheres of the disk. The vectors $p_1,p_2$ label algebra
edges; $q_i,r_j$ label module edges, see Figure \ref{fig:disk-and-domain-orders}. To make $B$ directly the kernel of $\mathcal S$, we absorb the
previous universal prefactor $(-1)^m$ into its definition.

\paragraph{The adjacent algebra arguments.} Let us begin with the seed vertex's domain. 
Put $N=m+1\geq1$, including the module argument paired with the output.
The ordered boundary edges are
\begin{equation}
 (p_1,p_2,q_1,\ldots,q_N)\,,\qquad
 p_1+p_2+\sum_{i=1}^{N}q_i=0\,.
 \label{eq:B-seed-closure}
\end{equation}
Every edge is the endpoint minus the starting point. For any
choice of $x_0$, the corresponding vertices are
\begin{equation}
 x_1=x_0+p_1\,,\qquad x_2=x_1+p_2\,,\qquad
 Z_i=x_2+\sum_{j=1}^{i}q_j\,,\qquad
 Z_0=x_2\,,\quad Z_N=x_0\,.
 \label{eq:B-seed-points}
\end{equation}
We define, on the closure hyperplane,
\begin{equation}
 B(p_1,p_2,q_1,\ldots,q_N)
 :=(-1)^{N-1}D_{N-1}(x_0,x_1,x_2;Z_1,\ldots,Z_{N-1})\,.
 \label{eq:B-seed-definition}
\end{equation}
The right-hand side is independent of $x_0$. Although the cyclic
notation displays $N+2$ edges, closure leaves only $N+1$ independent
vector arguments. These are precisely the $N+2$ vertex coordinates
modulo common translation. At fixed $p_1,p_2$ there remain $N-1=m$
independent module edges. All $N$ module slots are still present. In terms of the triangle-containment function, the same definition is
\begin{equation}
 B(p_1,p_2,q_1,\ldots,q_N)
 =(-1)^{N-1}\prod_{i=1}^{N-1}
 \Delta_0\!\left(q_{i+1},\,
        p_1+\sum_{j=i+1}^{N}q_j,\,-q_i\right)\,.
 \label{eq:B-seed-triangles}
\end{equation}
On this domain $B=\operatorname{sgn}(p_{12})^{N-1}$. With $N=m+1$, the master action is
\begin{equation}
\begin{aligned}
 & S(p_1,p_2,\xi_1,\ldots,\xi_N)\\
 &\quad=\int\prod_{i=1}^{N}d^2q_i\,
 \delta^{(2)}\!\left(p_1+p_2+\sum_{i=1}^{N}q_i\right)
 B(p_1,p_2,q_1,\ldots,q_N)
 \exp\!\left[-\sum_{i=1}^{N}q_i\cdot\xi_i\right].
 \end{aligned}
 \label{eq:B-seed-S}
\end{equation}
Here $\xi_i$ denote the module symbol variables, whereas
$q_i$ are the integrated forward polygon edges. The module
slots include the argument used for the cyclic pairing. The delta distribution imposes closure. 

\paragraph{The butterfly in its actual boundary order.} For two module blocks of lengths $k,\ell\geq0$, put $N=k+\ell\geq1$ and write
\begin{equation}
 B(p_1,q_1,\ldots,q_k,p_2,r_1,\ldots,r_\ell)\,,
 \qquad
 p_1+p_2+\sum_{i=1}^{k}q_i+\sum_{j=1}^{\ell}r_j=0\,.
 \label{eq:B-butterfly-order}
\end{equation}
All arrows follow this one traversal: the head of each edge is
the tail of the next. The first module block is not reversed in
this boundary list. On the support of $B$, when both blocks are nonempty, the algebra
segments cross and the polygon is a butterfly. The crossing is
not a boundary vertex. Its two lobes have opposite orientations,
even though the abstract disk boundary has a chosen counterclockwise
order; one does not reverse a lobe's arrows to orient both lobes
counterclockwise. Note that there is no inequality comparing a $q_i$ with an $r_j$.
Apart from their common algebra cone, the two ordered blocks are
coupled only by closure. 

The domain above is a summation over all possible disk diagrams that contribute to a given boundary ordering of the arguments. There is a simple realization of this sum. Indeed, since the number of module arguments in the north and south hemispheres is fixed, the only ``degree of freedom'' is the diameter/bulk order. It is obvious that all such different bulk orders correspond to a shuffle. 

More formally, let the subscript on $B_\pi$ record the attachment order on the
diameter. The two algebra edges remain fixed. Reading both module
blocks in the diameter direction gives
\begin{equation}
 \pi=(t_1,\ldots,t_N)
 \in\operatorname{Sh}\bigl((q_k,\ldots,q_1),(r_1,\ldots,r_\ell)\bigr)\,.
 \label{eq:B-disk-shuffle}
\end{equation}
Here the $t_i$ are just the original module edges in the chosen
interleaving; none is negated. Only for this auxiliary attachment
order is the first block read backwards. The arguments of $B_\pi$
itself stay in the original butterfly order:
\begin{equation}
\begin{aligned}
 &B_\pi(p_1,q_1,\ldots,q_k,p_2,r_1,\ldots,r_\ell)=(-1)^k B(p_1,p_2,t_1,\ldots,t_N)\\
 &\quad=(-1)^{N-1+k}\prod_{i=1}^{N-1}
 \Delta_0\!\left(t_{i+1},\,
           p_1+\sum_{j=i+1}^{N}t_j,\,-t_i\right)\,.
 \end{aligned}
 \label{eq:B-single-disk}
\end{equation}
This contains exactly $N-1=m$ triangle functions, as for the seed. The following equality (that holds almost everywhere) is then obvious
\begin{equation}
 B(p_1,q_1,\ldots,q_k,p_2,r_1,\ldots,r_\ell)
 =\sum_{\pi\in\operatorname{Sh}((q_k,\ldots,q_1),(r_1,\ldots,r_\ell))}
 B_\pi(p_1,q_1,\ldots,q_k,p_2,r_1,\ldots,r_\ell)\,.
 \label{eq:B-shuffle-sum}
\end{equation}

For the scalar word $(a,u_1,\ldots,u_k,b,v_1,\ldots,v_\ell)$,
including the argument used for the cyclic pairing, one obtains (with $k+\ell=N$)
\begin{equation}
\boxed{\begin{aligned}
 &\mathcal S(p_1,\xi_1,\ldots,\xi_k,p_2,\eta_1,\ldots,\eta_\ell)\\
 &\quad=\int\prod_{i=1}^{k}d^2q_i\prod_{j=1}^{\ell}d^2r_j\,
 \delta^{(2)}\!\left(p_1+p_2+\sum_{i=1}^{k}q_i
                                  +\sum_{j=1}^{\ell}r_j\right)\\
 &\qquad\quad\times
 B(p_1,q_1,\ldots,q_k,p_2,r_1,\ldots,r_\ell)
 \exp\!\left[-\sum_{i=1}^{k}q_i\cdot\xi_i
              -\sum_{j=1}^{\ell}r_j\cdot\eta_j\right].
 \end{aligned}}
 \label{eq:B-butterfly-S}
\end{equation}
Here $\xi_i,\eta_j$ denote the module symbol variables.   Replacing $B$ by
$B_\pi$ in \eqref{eq:B-butterfly-S} gives precisely one disk's
contribution to the scalar vertex. One can use either $B$ or $\sum_\pi B_\pi$ interchangeably.

\paragraph{The butterfly in swallowtail coordinates.}
The same shuffle decomposition applies to the $D$-function.
Let $\mathcal P$ be the polygon with vertices
$x_0,\ldots,x_{N+2}=x_0$ and successive edge vectors
$(p_1,q_1,\ldots,q_k,p_2,r_1,\ldots,r_\ell)$.
For each shuffle $\pi=(t_1,\ldots,t_N)$ in
\eqref{eq:B-disk-shuffle}, reconstruct the canonical swallowtail
by putting the two algebra edges next to each other and defining
\begin{equation}
 Z_i^\pi=x_0+p_1+p_2+\sum_{j=1}^{i}t_j\,,
 \qquad i=0,\ldots,N\,,
 \qquad Z_N^\pi=x_0\,.
 \label{eq:D-shuffle-vertices}
\end{equation}
The contribution of a single disk diagram and the complete
butterfly indicator are given by
\begin{equation}
\begin{aligned}
 D_\pi(\mathcal P)
 &=(-1)^k D_{N-1}
 (x_0,x_0+p_1,x_0+p_1+p_2;
 Z_1^\pi,\ldots,Z_{N-1}^\pi)\,,\\
 D(\mathcal P)
 &=\sum_{\pi\in\operatorname{Sh}
 ((q_k,\ldots,q_1),(r_1,\ldots,r_\ell))}
 D_\pi(\mathcal P)\,.
 \end{aligned}
 \label{eq:D-butterfly-shuffle}
\end{equation}
In particular, $B_\pi=(-1)^{N-1}D_\pi$ and
$B=(-1)^{N-1}D$ on the closure hyperplane.
Notice that the shuffle permutes the \emph{edges} of the original
polygon, whereas its vertices have to be reconstructed by taking
partial sums. Each summand is therefore an ordinary swallowtail
indicator with exactly $N-1$ concave vertices.

The corresponding scalar symbol (master action) in vertex coordinates is
\begin{equation}
\begin{aligned}
 &\mathcal S(p_1,\xi_1,\ldots,\xi_k,p_2,\eta_1,\ldots,\eta_\ell)\\
 &\quad=(-1)^{N-1}\int\prod_{i=1}^{N+1}d^2x_i\,
 \delta^{(2)}(x_1-x_0-p_1)\,
 \delta^{(2)}(x_{k+2}-x_{k+1}-p_2)\\
 &\qquad\quad\times D(\mathcal P)
 \exp\!\left[
 -\sum_{i=1}^{k}(x_{i+1}-x_i)\cdot\xi_i
 -\sum_{j=1}^{\ell}(x_{k+j+2}-x_{k+j+1})\cdot\eta_j
 \right]\,,
 \end{aligned}
 \label{eq:D-butterfly-S}
\end{equation}
where $x_{N+2}=x_0$ and $x_0$ is arbitrary by translation
invariance. The two delta-functions fix the algebra edges,
leaving precisely $N-1$ independent integration points.

Equivalently, using \eqref{eq:D-butterfly-shuffle} and changing
integration variables separately in each summand to the canonical
swallowtail vertices, one obtains
\begin{equation}
\begin{aligned}
 &\mathcal S(p_1,\xi_1,\ldots,\xi_k,p_2,\eta_1,\ldots,\eta_\ell)\\
 &\quad=(-1)^{N-1+k}
 \sum_{\pi\in\operatorname{Sh}
 ((\xi_k,\ldots,\xi_1),(\eta_1,\ldots,\eta_\ell))}
 \int\prod_{i=1}^{N-1}d^2Z_i\, \exp\!\left[-\sum_{i=1}^{N}
 (Z_i-Z_{i-1})\cdot\pi_i\right]\\
 &\qquad\qquad\qquad\times
 D_{N-1}(x_0,x_0+p_1,x_0+p_1+p_2;Z_1,\ldots,Z_{N-1})\,,
 \end{aligned}
 \label{eq:D-butterfly-S-canonical}
\end{equation}
where $Z_0=x_0+p_1+p_2$, $Z_N=x_0$ and
$\pi=(\pi_1,\ldots,\pi_N)$ is the corresponding shuffle of
the module symbol variables. The change of integration variables
has unit absolute Jacobian. In this representation all disk
diagrams have exactly the same integration domain and differ
only in the assignment of the module arguments to the concave
edges of the canonical swallowtail.

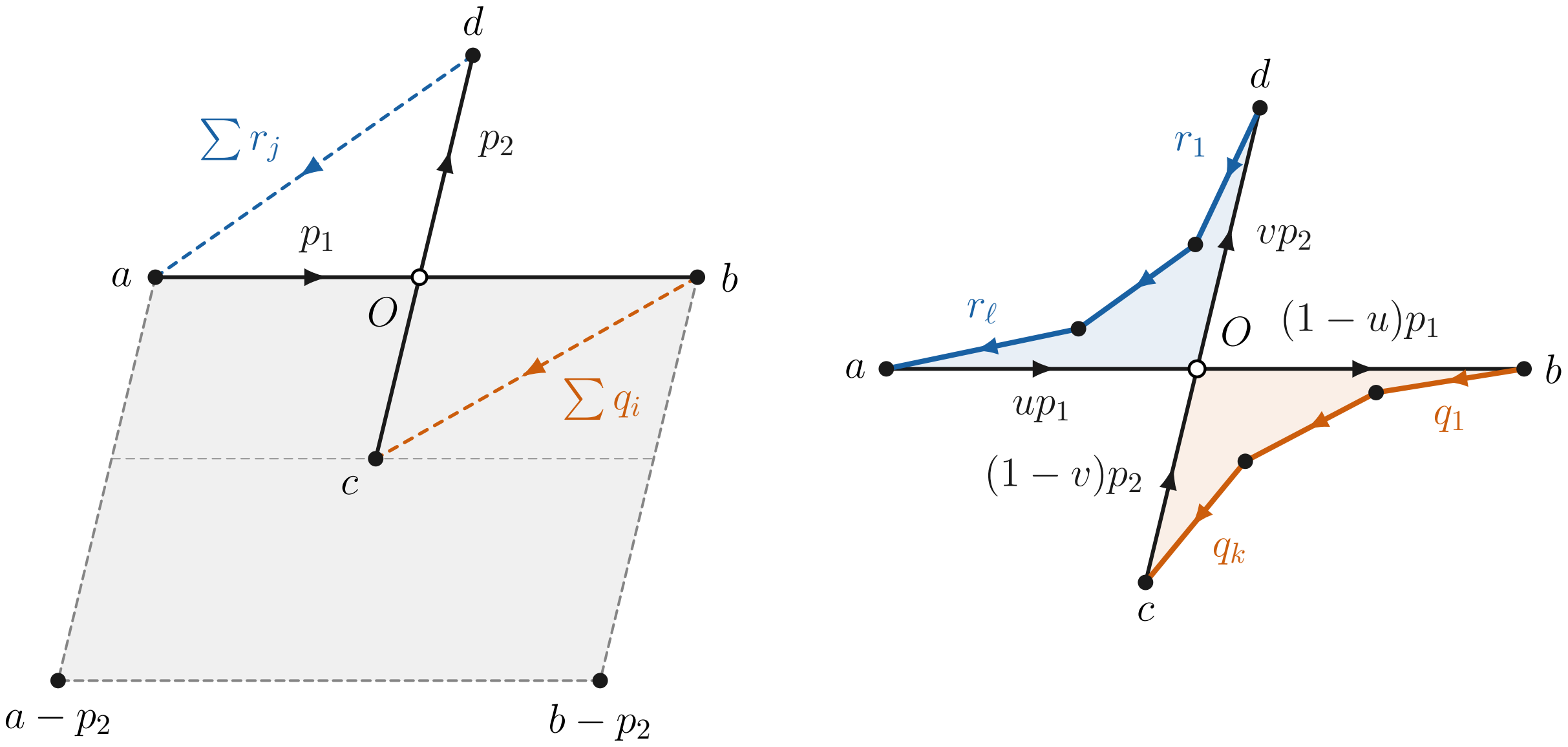
\begin{figure}[htbp]
\centering
\begingroup
\definecolor{BfOrange}{RGB}{204,93,12}
\definecolor{BfBlue}{RGB}{25,97,163}
\resizebox{.98\linewidth}{!}{%
\begin{tikzpicture}[font=\large,line cap=round,line join=round,
 flow/.style={postaction={decorate},decoration={markings,
   mark=at position #1 with {\arrow{Latex[length=3mm,width=2.2mm]}}}},
 flow/.default=.55,
 alg/.style={black!90,line width=1.35pt,flow=#1},
 alg/.default=.55,
 point/.style={circle,fill=black!90,inner sep=1.9pt},
 aux/.style={black!48,densely dashed,line width=.9pt},
 modq/.style={BfOrange,line width=1.85pt,flow},
 modr/.style={BfBlue,line width=1.85pt,flow}]
\begin{scope}[scale=.85]
 \coordinate (a) at (0,0);
 \coordinate (b) at (7.8,0);
 \coordinate (O) at (3.8,0);
 \coordinate (c) at (3.17,-2.61);
 \coordinate (d) at (4.57,3.19);
 \coordinate (aa) at (-1.4,-5.80);
 \coordinate (bb) at (6.4,-5.80);
 \path[fill=black!6] (a)--(b)--(bb)--(aa)--cycle;
 \draw[aux] (a)--(aa)--(bb)--(b);
 \draw[aux,thin] (-.63,-2.61)--(c)--(7.17,-2.61);
 \draw[alg=.32] (a)--(b) node[pos=.30,above=4pt] {$p_1$};
 \draw[alg=.77] (c)--(d) node[pos=.78,right=5pt] {$p_2$};
 \draw[BfOrange,dashed,line width=1.2pt,flow] (b)--(c)
   node[pos=.47,below right=1pt] {$\sum q_i$};
 \draw[BfBlue,dashed,line width=1.2pt,flow] (d)--(a)
   node[pos=.55,above left=1pt] {$\sum r_j$};
 \foreach \i in {a,b,c,d,aa,bb} \node[point] at (\i) {};
 \draw[fill=white,line width=1pt] (O) circle (3pt);
 \node[below left=3pt] at (O) {$O$};
 \node[left=4pt] at (a) {$a$};
 \node[right=4pt] at (b) {$b$};
 \node[below left=2pt] at (c) {$c$};
 \node[above=3pt] at (d) {$d$};
 \node[below=4pt] at (aa) {$a-p_2$};
 \node[below=4pt] at (bb) {$b-p_2$};
\end{scope}
\begin{scope}[shift={(8.94,-1.12)}]
 \coordinate (a) at (0,0);
 \coordinate (b) at (7.8,0);
 \coordinate (O) at (3.8,0);
 \coordinate (c) at (3.17,-2.61);
 \coordinate (d) at (4.57,3.19);
 \coordinate (qone) at (5.99,-.29);
 \coordinate (qtwo) at (4.39,-1.13);
 \coordinate (rone) at (3.78,1.52);
 \coordinate (rtwo) at (2.35,.49);
 \path[fill=BfOrange!10] (c)--(O)--(b)--(qone)--(qtwo)--cycle;
 \path[fill=BfBlue!10] (a)--(O)--(d)--(rone)--(rtwo)--cycle;
 \draw[alg] (a)--(O) node[midway,below=5pt] {$u p_1$};
 \draw[alg] (O)--(b) node[midway,above=5pt] {$(1-u)p_1$};
 \draw[alg] (c)--(O) node[midway,left=5pt] {$(1-v)p_2$};
 \draw[alg] (O)--(d) node[midway,right=5pt] {$v p_2$};
 \draw[modq] (b)--(qone) node[midway,below=4pt] {$q_1$};
 \draw[modq] (qone)--(qtwo);
 \draw[modq] (qtwo)--(c) node[midway,below right=1pt] {$q_k$};
 \draw[modr] (d)--(rone) node[midway,above left=2pt] {$r_1$};
 \draw[modr] (rone)--(rtwo);
 \draw[modr] (rtwo)--(a) node[midway,above=4pt] {$r_\ell$};
 \foreach \i in {a,b,c,d,qone,qtwo,rone,rtwo} \node[point] at (\i) {};
 \draw[fill=white,line width=1pt] (O) circle (2.8pt);
 \node[above right=4pt] at (O) {$O$};
 \node[left=3pt] at (a) {$a$};
 \node[right=3pt] at (b) {$b$};
 \node[below=3pt] at (c) {$c$};
 \node[above=3pt] at (d) {$d$};
\end{scope}
\end{tikzpicture}%
}
\endgroup
\caption{At fixed $a,b,p_2$, the initial point $c$ of the second
algebra edge ranges over the shaded parallelogram. The dashed
coloured segments give the sums of the two module blocks.
On the right the orange lobe starts at $c$ and the blue lobe at
$a$. Both follow the original arrows. The crossing $O$ is a
corner of each lobe and carries no external argument.}
\label{fig:butterfly-seed-crossing}
\end{figure}

The crossing of the two algebra edges divides the butterfly into two swallowtails, as shown in Figure~\ref{fig:butterfly-seed-crossing}. Integrating the product of their indicators over the position of the crossing gives the following representation of a mixed vertex as an integral of a product of two seed vertices
\begin{equation}
\begin{aligned}
 &S_\lambda(p_1,\xi_1,\ldots,\xi_k,p_2,\eta_1,\ldots,\eta_\ell)=\\
 &\quad=-p_{12}\int_0^1du\int_0^1dv\,
 S_\lambda\bigl((1-v)p_2,(1-u)p_1;\xi_1,\ldots,\xi_k\bigr)
 S_\lambda\bigl(u p_1,v p_2;\eta_1,\ldots,\eta_\ell\bigr).
 \end{aligned}
 \label{eq:bf-two-seeds}
\end{equation}

\paragraph{$\boldsymbol{D}$ vs. $\boldsymbol{B}$. } $D$- and $B$-functions parameterize the same indicator function, but in two different ways: in terms of vertices for $D$ and in terms of edges for $B$. As a result, $D$ has translation symmetry as a redundancy, while for $B$ one should keep the closure in mind. One cosmetic advantage of $D$ over $B$ is that the AS-differential is simpler. For example, let us consider the same $AAAM^n$ Stasheff relation. The AS-differential acts as follows
\begin{equation}\notag
 \begin{aligned}
 (d_{\rm AS}D_n)(a,b,c,d;\boldsymbol Z)
 ={}&D_n(b,c,d;\boldsymbol Z)
    -D_n(a,c,d;\boldsymbol Z)+D_n(a,b,d;\boldsymbol Z)
    -D_n(a,b,c;\boldsymbol Z).
 \end{aligned}
\end{equation}
and
\begin{equation}\notag
\begin{aligned}
 &(d_{\rm AS}B)(p_1,p_2,p_3;e_1,\ldots,e_N)=
B(p_2,p_3,e_1,\ldots,e_n,e_N+p_1)
-B(p_1+p_2,p_3,e_1,\ldots,e_N)\\
 &\qquad\qquad\qquad+B(p_1,p_2+p_3,e_1,\ldots,e_N)-B(p_1,p_2,p_3+e_1,e_2,\ldots,e_N).
 \end{aligned}
\end{equation}
These two equations speak for themselves. Therefore, the $D$-functions are better suited for bootstrapping the vertices since the AS-differential is easier to recognize. 

\subsection{Locality, etc.}
Now that the master action is available for the most general ordering \eqref{eq:B-butterfly-S} we can discuss how all the nice properties of the chiral vertices geometrize themselves. 

First of all, the vertices are analytic in $p_{ij}$ simply because we integrate the exponential in \eqref{eq:B-butterfly-S} over a compact domain. The $sp(2)$-symmetry is manifest. Translation covariance follows from polygon closure. Shifting every $\xi_i$ and $\eta_j$ by $s$ adds $s\cdot(\sum_i q_i +\sum_j r_j)$ to the exponent. The delta function imposes closure, so this term equals $(p_1+p_2)\cdot s$. The dualities are manifest since we use the master action. To obtain a $\VV$ or $\UU$ vertex, we select the corresponding edge of the butterfly.

Locality is more interesting to observe. Let us restrict ourselves to the seed vertex, which simplifies the exposition but does not reduce generality. Put $N=m+1$, including the module argument paired with the output.
The scalar seed symbol is
\begin{equation}
 \begin{aligned}
 &\mathcal S(p_1,p_2,\xi_1,\ldots,\xi_N)\\
 &\quad=\int\prod_{i=1}^{N}d^2e_i\,
 \delta^{(2)}\!\left(p_1+p_2+\sum_{i=1}^{N}e_i\right)
 B(p_1,p_2,e_1,\ldots,e_N)
 e^{-\sum_i e_i\cdot\xi_i}.
 \end{aligned}
 \label{eq:B-seed-locality-integral}
\end{equation}
For $p_{12}=p_1\cdot p_2\neq0$, introduce the coefficients of the
forward module edges in the algebra-edge basis:
\begin{equation}
 e_i=-u_i p_1-v_i p_2,\qquad
 u_i,v_i\geq0,\qquad
 \sum_i u_i=\sum_i v_i=1.
 \label{eq:B-seed-locality-coordinates}
\end{equation}
The two sums follow from closure. The remaining support conditions
of $B$ become $u_i v_j-v_i u_j<0$ for $i<j$. Eliminating
$u_N=1-\sum_{i<N}u_i$ and $v_N=1-\sum_{i<N}v_i$ therefore gives
a fixed bounded domain $\mathcal C_N$, independent of all external
spinors.

The edge measures and closure delta together give
$|p_{12}|^{N-1}$. Since
$B=\operatorname{sgn}(p_{12})^{N-1}$ on its support, their product
is $p_{12}^{N-1}$. Consequently
\begin{equation}
\begin{aligned}
 &\mathcal S(p_1,p_2,\xi_1,\ldots,\xi_N)
 =p_{12}^{N-1}
 \int_{\mathcal C_N}\prod_{i=1}^{N-1}du_i\,dv_i\,
 \exp\!\left[\sum_{i=1}^{N}
 \bigl(u_i\,p_1\cdot\xi_i+v_i\,p_2\cdot\xi_i\bigr)\right].
 \end{aligned}
 \label{eq:B-seed-locality-normalized}
\end{equation}
This is a regular power-series presentation using only
$p_{12}$, $p_1\cdot\xi_i$ and $p_2\cdot\xi_i$.
Neither the domain nor integration introduces module--module
contractions $\xi_i\cdot\xi_j$. How can a vertex be nonlocal? In other words, how can $\xi_i\cdot\xi_j$ appear in the symbol? The answer is simple: if instead of the algebra arguments $p_1$, $p_2$ we have $p_{1,2}$ plus a linear combination of the module arguments $\xi_i$, \eqref{eq:B-seed-locality-coordinates} will have some $\xi_i$ on the right, which will lead to some $\xi_i\cdot\xi_j$ in the exponent, which is nonlocality.

\subsection{More Stasheff relations}
\begin{figure}[htbp]
\centering
\begingroup
\definecolor{DsewOuter}{RGB}{34,103,158}
\definecolor{DsewInner}{RGB}{210,116,36}
\begin{tikzpicture}[x=1.00cm,y=1.05cm,font=\small,
 line cap=round,line join=round,
 Dsewout/.style={draw=DsewOuter,line width=1.05pt},
 Dsewin/.style={draw=DsewInner,line width=1.05pt},
 Dsewforward/.style={postaction={decorate},decoration={markings,
   mark=at position .53 with {\arrow{Latex[length=2mm]}}}},
 Dsewlabel/.style={fill=white,inner sep=1.2pt},
 Dsewpoint/.style={circle,fill=black,inner sep=1.2pt}]
 \begin{scope}
  \node[align=center] at (2,3.35)
    {$V$ into $V$\\[-1pt]
     \footnotesize algebra--module gluing};
  \draw[Dsewout,Dsewforward] (4,0)
   .. controls (3.2,-.2667) and (2.7,-.8333) .. (2.5,-1.7);
  \node[Dsewlabel,text=DsewOuter] at (3.52,-.88) {$\mathsf M^{*}$};
  \draw[Dsewout,Dsewforward] (2.5,-1.7)--(1.8,1.3);
  \node[Dsewlabel,text=DsewOuter] at (2.61,-1.22) {$\mathsf A$};
  \draw[Dsewout,Dsewforward] (1.8,1.3)
   .. controls (1.55,.55) and (.8,.10) .. (0,0);
  \node[Dsewlabel,text=DsewOuter] at (.57,.38) {$\mathsf M^{*}$};
  \draw[Dsewin,Dsewforward] (0,0)
   .. controls (-.433333,0) and (-.866667,-.133333) .. (-1.3,-.4);
  \node[Dsewlabel,text=DsewInner] at (-1.02,-.58) {$\mathsf M^{*}$};
  \draw[Dsewin,Dsewforward] (-1.3,-.4)--(3,2.4);
  \node[Dsewlabel,text=DsewInner] at (.60,1.55) {$\mathsf A$};
  \draw[Dsewin,Dsewforward] (3,2.4)
   .. controls (2.333333,2.2) and (1.666667,2.2) .. (1,2.4);
  \node[Dsewlabel,text=DsewInner] at (2,2.65) {$\mathsf M^{*}$};
  \draw[Dsewin,Dsewforward] (1,2.4)--(5.3,-.4);
  \node[Dsewlabel,text=DsewInner] at (3.40,1.55) {$\mathsf A$};
  \draw[Dsewin,Dsewforward] (5.3,-.4)
   .. controls (4.866667,-.133333) and (4.433333,0) .. (4,0);
  \node[Dsewlabel,text=DsewInner] at (5.02,-.58) {$\mathsf M^{*}$};
  \draw[black!60,densely dashed,line width=.85pt] (0,0)--(4,0);
  \node[Dsewlabel,text=DsewOuter] at (.88,-.28) {$\mathsf A:h$};
  \node[Dsewlabel,text=DsewInner] at (3.18,.24) {$\mathsf M:-h$};
  \node[Dsewpoint] at (0,0) {};
  \node[Dsewpoint] at (4,0) {};
  \node[anchor=north] at (0,-.12) {$x_r$};
  \node[anchor=north] at (4,-.12) {$x_s$};
  \draw[Dsewout] (.38,-2.14)--(.80,-2.14);
  \node[anchor=west] at (.88,-2.14) {$D_{\rm out}$};
  \draw[Dsewin] (2.42,-2.14)--(2.84,-2.14);
  \node[anchor=west] at (2.92,-2.14) {$D_{\rm in}$};
 \end{scope}
 \begin{scope}[shift={(8.0,0)}]
  \node[align=center] at (2,3.35)
    {$U$ into $V$\\[-1pt]
     \footnotesize module--algebra gluing};
  \draw[Dsewout,Dsewforward] (4,0)
   .. controls (4.433333,0) and (4.866667,-.133333) .. (5.3,-.4);
  \node[Dsewlabel,text=DsewOuter] at (5.02,-.58) {$\mathsf M^{*}$};
  \draw[Dsewout,Dsewforward] (5.3,-.4)--(1,2.4);
  \node[Dsewlabel,text=DsewOuter] at (3.40,1.55) {$\mathsf A$};
  \draw[Dsewout,Dsewforward] (1,2.4)
   .. controls (1.666667,2.2) and (2.333333,2.2) .. (3,2.4);
  \node[Dsewlabel,text=DsewOuter] at (2,2.65) {$\mathsf M^{*}$};
  \draw[Dsewout,Dsewforward] (3,2.4)--(-1.3,-.4);
  \node[Dsewlabel,text=DsewOuter] at (.60,1.55) {$\mathsf A$};
  \draw[Dsewout,Dsewforward] (-1.3,-.4)
   .. controls (-.866667,-.133333) and (-.433333,0) .. (0,0);
  \node[Dsewlabel,text=DsewOuter] at (-1.02,-.58) {$\mathsf M^{*}$};
  \draw[Dsewin,Dsewforward] (0,0)
   .. controls (.8,-.2667) and (1.3,-.8333) .. (1.5,-1.7);
  \node[Dsewlabel,text=DsewInner] at (.48,-.88) {$\mathsf M^{*}$};
  \draw[Dsewin,Dsewforward] (1.5,-1.7)--(2.2,1.3);
  \node[Dsewlabel,text=DsewInner] at (1.39,-1.22) {$\mathsf A$};
  \draw[Dsewin,Dsewforward] (2.2,1.3)
   .. controls (2.45,.55) and (3.2,.10) .. (4,0);
  \node[Dsewlabel,text=DsewInner] at (2.95,.85) {$\mathsf M^{*}$};
  \draw[black!60,densely dashed,line width=.85pt] (0,0)--(4,0);
  \node[Dsewlabel,text=DsewOuter] at (.88,-.28) {$\mathsf M:h$};
  \node[Dsewlabel,text=DsewInner] at (3.18,.24) {$\mathsf A:-h$};
  \node[Dsewpoint] at (0,0) {};
  \node[Dsewpoint] at (4,0) {};
  \node[anchor=north] at (0,-.12) {$x_r$};
  \node[anchor=north] at (4,-.12) {$x_s$};
  \draw[Dsewout] (.38,-2.14)--(.80,-2.14);
  \node[anchor=west] at (.88,-2.14) {$D_{\rm out}$};
  \draw[Dsewin] (2.42,-2.14)--(2.84,-2.14);
  \node[anchor=west] at (2.92,-2.14) {$D_{\rm in}$};
 \end{scope}
\end{tikzpicture}
\endgroup
\caption{The two sewings, with $h=x_s-x_r$. The full shared edge $h$ 
is drawn once as a dashed segment without arrows. Its labels record
the two copies: $h$ in the outer polygon and $-h$ in the inner
polygon. Gluing removes both copies and retains the coloured
complementary paths. Straight segments labelled
$\mathsf A$ are algebra edges; each smooth $\mathsf M^{*}$ path
represents an arbitrary, possibly empty, ordered chain of module
edges. In particular, the distinguished module seam lies inside a
longer chain: the curved paths on both sides of it remain after
gluing. Only the distinguished straight edge is glued. Each module
chain bows into its own lobe, towards the crossing of the algebra
edges; the two lobes have opposite orientations. Crossings are not
additional vertices.}
\label{fig:D-scalar-two-sewings}
\end{figure}
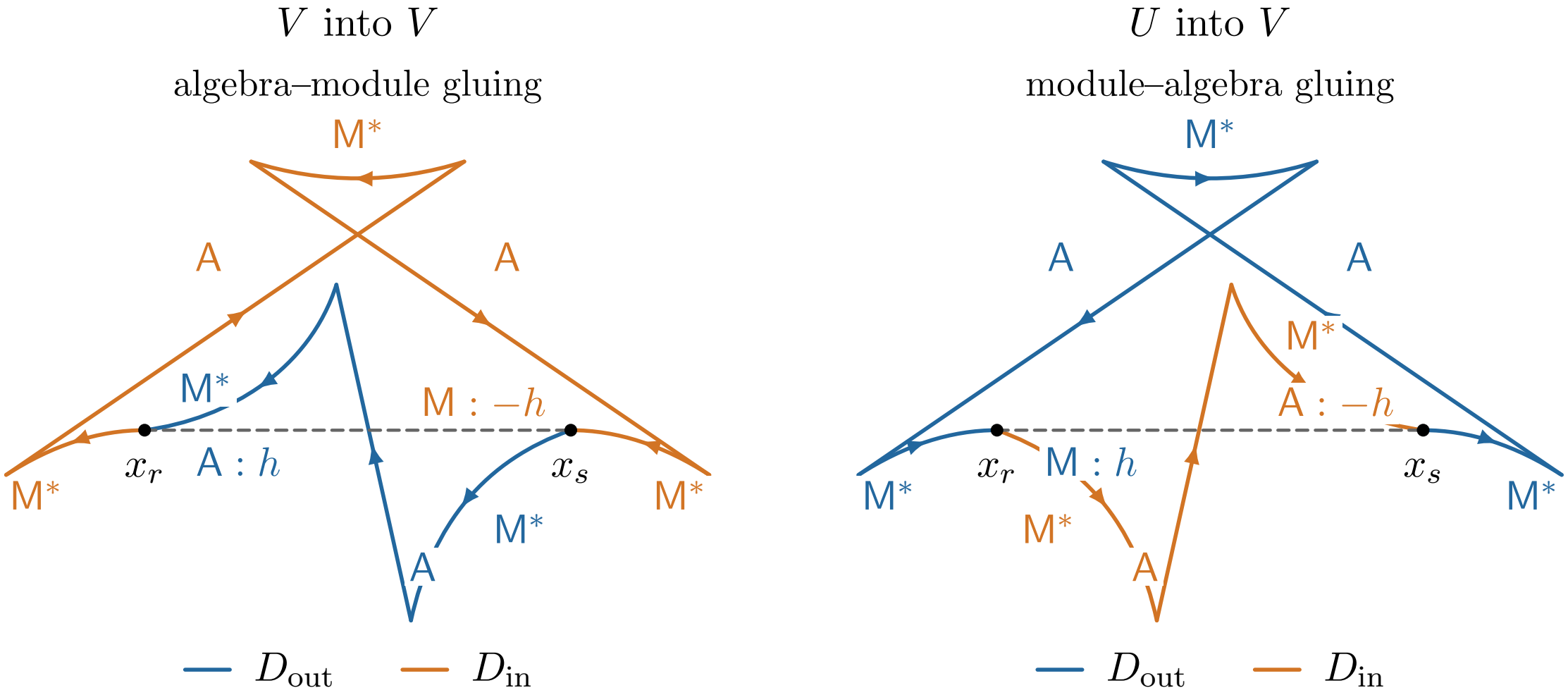

With the help of the dualities the Stasheff relations can be expressed in terms of the master action.\footnote{In fact, they acquire the form of the master equation \cite{Sharapov:2023erv}, where the BV-bracket is defined with respect to the canonical pairing between the algebra and the module.} We can simply take a generic Stasheff relation for the algebra-valued maps and pair it with an additional module argument. In terms of the master action, $V-\text{into}-V$ and $U-\text{into}-V$ insertions have a very simple interpretation: two indicators are glued by identifying a pair of $A-M$ or $M-A$ edges. The two types of products we have seen in Section \ref{sec:AAAMMStasehff} correspond to exactly these two types of insertions. If we use the butterfly indicator for mixed vertices, the two insertions can be depicted as in Figure \ref{fig:D-scalar-two-sewings}.

In Figure~\ref{fig:D-scalar-two-sewings}, $\mathsf A$ and $\mathsf M$
denote individual algebra and module edges, respectively, whereas
$\mathsf M^*$ denotes an arbitrary, possibly empty, ordered sequence
of module edges, represented by a smooth concave curve.
The subscript specifies the corresponding edge vector, so that
$\mathsf A_h$ is an algebra edge with vector $h$ and
$\mathsf M_{-h}$ is a module edge with vector $-h$.
The dashed line represents the common edge along which the two
polygons are glued. It is traversed in opposite directions by the
two polygons and disappears from the resulting external boundary.
For a $V$-into-$V$ insertion the identification is
$\mathsf A_h\leftrightarrow\mathsf M_{-h}$, whereas for a
$U$-into-$V$ insertion it is
$\mathsf M_h\leftrightarrow\mathsf A_{-h}$.

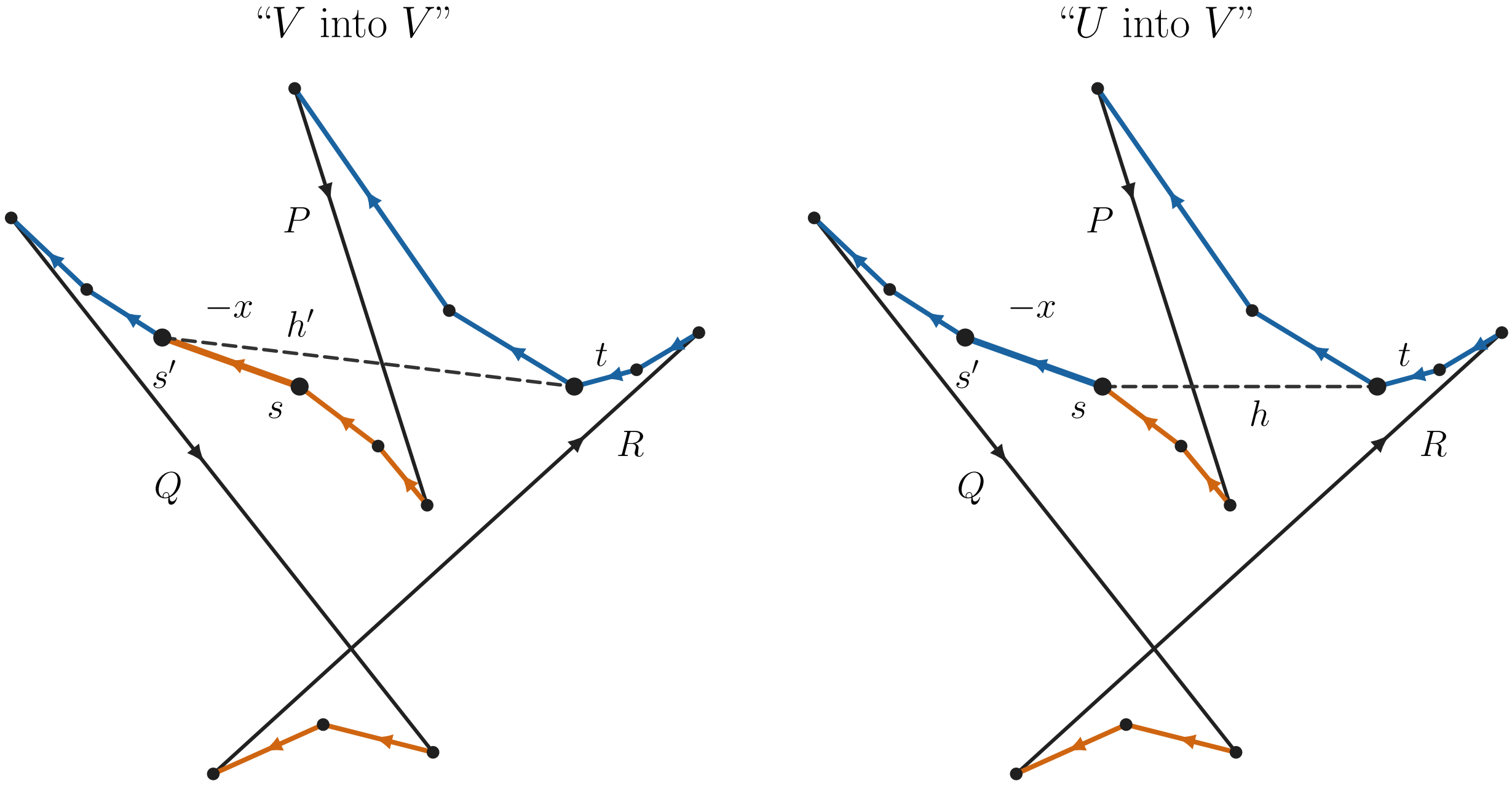
\begin{figure}[htbp]
\centering
\begingroup
\definecolor{CStOrange}{RGB}{207,101,17}
\definecolor{CStBlue}{RGB}{26,99,160}
\resizebox{.98\linewidth}{!}{%
\begin{tikzpicture}[x=1.35cm,y=1.35cm,font=\large,
 line cap=round,line join=round,
 along/.style={postaction={decorate},decoration={markings,
   mark=at position #1 with {\arrow{Latex[length=2.7mm,width=2.15mm]}}}},
 along/.default=.55,
 alg/.style={draw=black!87,line width=1.45pt},
 orange/.style={draw=CStOrange,line width=1.9pt},
 blue/.style={draw=CStBlue,line width=1.9pt},
 seam/.style={draw=black!80,line width=1.35pt,dash pattern=on 5pt off 3pt},
 pt/.style={circle,fill=black!88,inner sep=1.75pt}]
\foreach \panel in {0,1}{
 \begin{scope}[xshift=\panel*11.05cm]
 \node[font=\Large] at (.55,3.72)
   {\ifnum\panel=0 ``$V$ into $V$''\else ``$U$ into $V$''\fi};
 \coordinate (A)  at (-0.05,3.04);
 \coordinate (B)  at (1.3,-1.21);
 \coordinate (XL) at (.80,-.607);
 \coordinate (s)  at (0,0);
 \coordinate (sp) at (-1.4,.50);
 \coordinate (XR) at (-2.17,.99);
 \coordinate (C)  at (-2.94,1.72);
 \coordinate (D)  at (1.36,-3.73);
 \coordinate (Y)  at (.24,-3.447);
 \coordinate (E)  at (-.88,-3.95);
 \coordinate (F)  at (4.07,.55);
 \coordinate (ZL) at (3.435,.1715);
 \coordinate (t)  at (2.8,0);
 \coordinate (ZR) at (1.525,.775);
 \draw[alg,along=.275] (A)--(B);
 \draw[alg,along=.46] (C)--(D);
 \draw[alg,along=.77] (E)--(F);
 \foreach \i/\j in {B/XL,XL/s,D/Y,Y/E}
    \draw[orange,along] (\i)--(\j);
 \foreach \i/\j in {sp/XR,XR/C,F/ZL,ZL/t,t/ZR,ZR/A}
    \draw[blue,along] (\i)--(\j);
 \ifnum\panel=0
   \draw[orange,along,line width=2.6pt] (s)--(sp);
   \draw[seam] (sp)--(t);
   \node at (.01,.65) {$h'$};
 \else
   \draw[blue,along,line width=2.6pt] (s)--(sp);
   \draw[seam] (s)--(t);
   \node at (1.60,-.27) {$h$};
 \fi
 \node at (-.03,1.70) {$P$};
 \node at (-1.34,-1.04) {$Q$};
 \node at (3.37,-.58) {$R$};
 \node at (-.72,.80) {$-x$};
 \foreach \i in {A,B,XL,XR,C,D,Y,E,F,ZL,ZR} \node[pt] at (\i) {};
 \foreach \i in {s,sp,t} \node[pt,inner sep=2.5pt] at (\i) {};
 \node[below left=2pt] at (s) {$s$};
 \node at (-1.38,.127) {$s'$};
 \node[above right=4pt] at (t) {$t$};
 \end{scope}
}
\end{tikzpicture}%
}
\endgroup
\caption{Two cuts of the same Alexander--Spanier polygon in its
original cyclic order. Every external vertex is fixed.
The paired module edge runs from $s$ to $s'=s-x$ in both panels.
It belongs to the orange chain of $F$ on the left and to the
blue chain of $G$ on the right.
The left cut joins $s'$ to $t$, the right cut joins $s$ to $t$,
so $h'=t-s'=h+x$. Crossings without dots are not vertices. Whether we interpret a diagram as a $V-\text{into}-V$ or a $U-\text{into}-V$ insertion depends on which argument is chosen for the pairing.  Therefore, it is better to interpret the two diagrams on equal footing as contributions to the scalar Stasheff relations.  }
\label{fig:cusped-stasheff-fixed-polygon}
\end{figure}

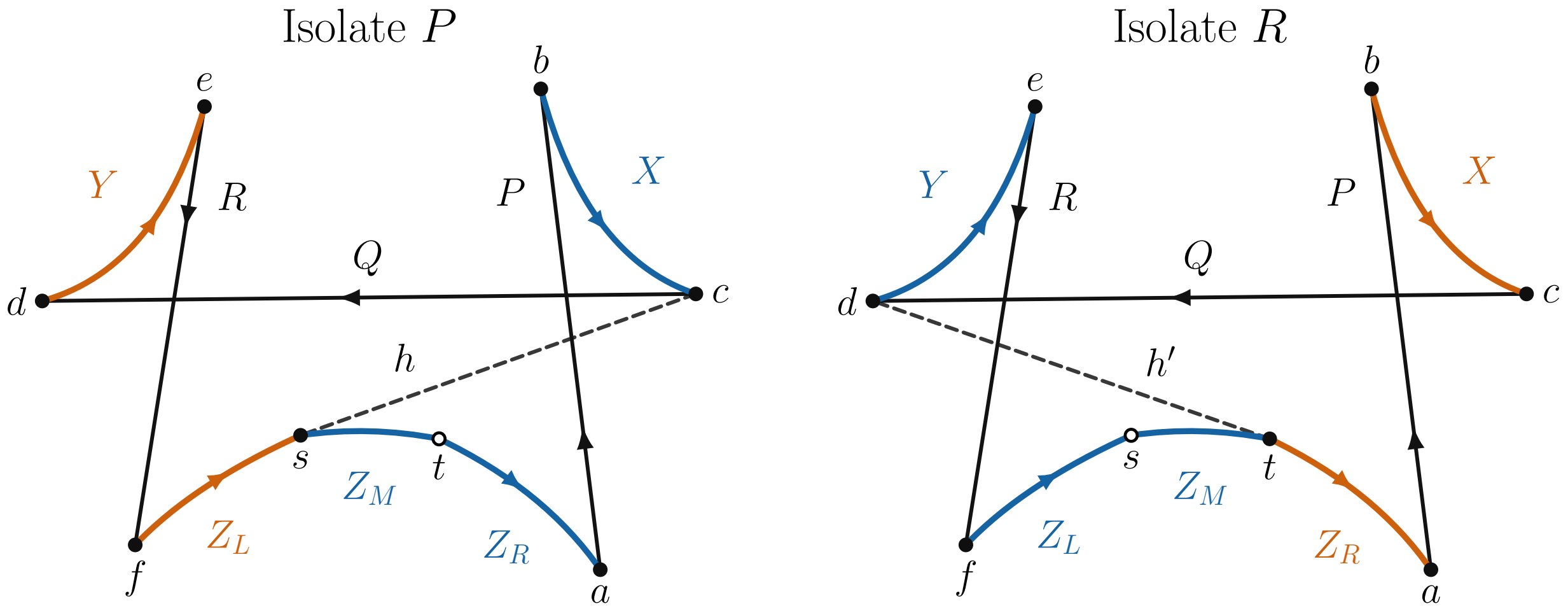
\begin{figure}[!htbp]
\centering
\begingroup
\definecolor{bfBlue}{RGB}{21,99,163}
\definecolor{bfOrange}{RGB}{204,96,12}
\resizebox{.99\linewidth}{!}{%
\begin{tikzpicture}[x=.79cm,y=1.08cm,font=\Large,
 line cap=round,line join=round,
 bfarr/.style={postaction={decorate},decoration={markings,
   mark=at position #1 with {\arrow{Latex[length=3.6mm,width=2.65mm]}}}},
 bfA/.style={draw=black!93,line width=1.65pt},
 bfM/.style={line width=2.6pt},
 bfcut/.style={draw=black!78,line width=1.65pt,dash pattern=on 5pt off 3pt},
 bfpt/.style={circle,fill=black!94,inner sep=2.25pt}]
\def\bfarc#1#2#3{(#1).. controls (barycentric cs:#1=1,#2=2)
                       and (barycentric cs:#3=1,#2=2) .. (#3)}
\foreach \panel in {0,1}{
 \begin{scope}[xshift=\panel*12.7cm]
 \coordinate (a) at (9,-.35);
 \coordinate (b) at (7.85,6.45);
 \coordinate (c) at (10.85,3.55);
 \coordinate (d) at (-1.8,3.45);
 \coordinate (e) at (1.34,6.20);
 \coordinate (f) at (0,0);
 \coordinate (s) at (3.20,1.55);
 \coordinate (t) at (5.88,1.50);
 \coordinate (X) at (8.72,4.07);
 \coordinate (Y) at (.45,3.90);
 \coordinate (L) at (1.12,.86);
 \coordinate (M) at (4.54,1.69);
 \coordinate (T) at (7.93,.78);
 \ifnum\panel=0
   \node[font=\LARGE] at (4.53,7.35) {Isolate $P$};
   \colorlet{bfLeft}{bfOrange}\colorlet{bfRight}{bfBlue}
   \draw[bfcut] (c)--(s);
   \node at (5.21,2.65) {$h$};
 \else
   \node[font=\LARGE] at (4.53,7.35) {Isolate $R$};
   \colorlet{bfLeft}{bfBlue}\colorlet{bfRight}{bfOrange}
   \draw[bfcut] (t)--(d);
   \node at (3.77,2.60) {$h'$};
 \fi
 \draw[bfA,bfarr=.30] (a)--(b);
 \draw[bfA,bfarr=.55] (c)--(d);
 \draw[bfA,bfarr=.28] (e)--(f);
 \draw[bfM,bfRight,bfarr=.60] \bfarc{b}{X}{c};
 \draw[bfM,bfLeft,bfarr=.57] \bfarc{d}{Y}{e};
 \draw[bfM,bfLeft,bfarr=.61] \bfarc{f}{L}{s};
 \draw[bfM,bfBlue] \bfarc{s}{M}{t};
 \draw[bfM,bfRight,bfarr=.48] \bfarc{t}{T}{a};
 \node at (7.26,4.99) {$P$};
 \node at (4.50,4.05) {$Q$};
 \node at (1.87,4.93) {$R$};
 \node[bfRight] at (9.94,5.3) {$X$};
 \node[bfLeft] at (-.62,5.1) {$Y$};
 \node[bfLeft] at (1.80,.11) {$Z_L$};
 \node[bfBlue] at (4.54,.80) {$Z_M$};
 \node[bfRight] at (7.18,-.03) {$Z_R$};
 \foreach \i/\pos in {a/below,b/above,c/right,d/left,e/above,f/below}
    {\node[bfpt] at (\i) {}; \node[\pos=2.8pt] at (\i) {$\i$};}
 \ifnum\panel=0
   \node[bfpt] at (s) {};
   \node[bfpt,fill=white,draw=black,line width=1.3pt,inner sep=1.85pt] at (t) {};
 \else
   \node[bfpt] at (t) {};
   \node[bfpt,fill=white,draw=black,line width=1.3pt,inner sep=1.85pt] at (s) {};
 \fi
 \node[below=2.8pt] at (s) {$s$};
 \node[below=2.8pt] at (t) {$t$};
 \end{scope}
}
\end{tikzpicture}%
}
\endgroup
\caption{Two cuts of the same boundary. The chords $h=s-c$ and
$h'=d-t$ isolate $P$ and $R$, respectively. Each colour marks
the two module chains of one butterfly. The dashed chord is an
algebra edge of the blue butterfly and completes one module chain
of the orange butterfly. Pairing with any edge of $Z_M$ gives
two $V$-into-$V$ terms of opposite sign.}
\label{fig:bf-algebra-curved}
\end{figure}

\paragraph{Butterfly annihilation.}  In the proof of the $AAAM^n$ relation, nonzero products of indicators occur in pairs with opposite signs. Figure~\ref{fig:cusped-stasheff-fixed-polygon} and Figure~\ref{fig:bf-algebra-curved} illustrate such cancellations for a mixed ordering. We explain the geometry of this example here.

A term in
the Stasheff relation amounts to drawing a chord and testing
the two resulting butterflies. By looking carefully at the picture above, we can see that, at a generic configuration,
\emph{either every term vanishes or exactly two terms survive, one
with each sign}. In particular, the two nonzero cuts determine one
another uniquely. A chord joins two marked vertices of the cyclic
path. It may cross other edges in the plane. Two cases are possible: (1) the chords share one endpoint; (2) the chords do not have shared endpoints.

\section{Discussion and Conclusions}
\label{sec:conclusions}
Let us summarize the main results of the paper: (1) chiral vertices obey (braided) shuffle relations, which reduces the number of independent vertices to just $1$, we called the seed; (2) turning on the cosmological constant $\lambda$ is a Drinfeld twist, in fact, the same twist that deforms the commutative $m_{2,\lambda=0}(a,b)$ into the Moyal-Weyl star-product $m_{2,\lambda}(a,b)$. On top of that we have identified a way to ``geometrize'' all the physical and algebraic properties of the vertices by going to the Alexander--Spanier frame (AS-frame).

The advantages of the AS-frame are as follows: (i) there is a simple geometric interpretation of vertices in terms of indicator functions of certain compact polygons; (ii) the Gerstenhaber bracket becomes an insertion of one polygon into another by identifying a pair of edges and the Hochschild differential becomes the Alexander--Spanier differential that skips the vertices that correspond to the algebra; (iii) the simplest homotopy is simply ``freezing'' one of the algebra arguments in terms of (a linear combination of) the dual module ones (or $0$ or some external vectors, if needed); (iv) locality is the absence of module arguments in the arguments that correspond to the algebra. As a consequence of (2) above, the cosmological constant does not get entangled with anything in the AS-frame, which also simplifies the matters a lot.

Importantly, there is also a geometric interpretation of Stasheff relations: in the simplest case of the $AAAM^n$-relation for the seed vertex, the relation represents two ways to build the indicator of a crescent moon from the product of two swallowtail indicators $D$. The most general (mixed) Stasheff relations can also be proved with elementary planimetry, but the pictures are more difficult to draw. This gives a third way to prove the $A_\infty$-relations on top of \cite{Sharapov:2022faa,Sharapov:2022nps,Sharapov:2022awp} and \cite{Sharapov:2023erv}. Similarly to \cite{Sharapov:2023erv} and different from \cite{Sharapov:2022faa,Sharapov:2022nps,Sharapov:2022awp} this does not require any subtle regularization. 

The existence of a single independent vertex at each arity, which we call the single vertex principle, also has a physical interpretation.   For example, different orderings of module-algebra arguments are there to distinguish between different channels on the CFT side when the single-trace operators (higher-spin currents) have additional global symmetry (colour) labels, $J\fud{i}{j|a_1...a_s}$. In the simplest case of a free CFT, we have essentially identical Wick contractions of the uncoloured theory decorated with $\delta\fud{i_1}{j_1}...\delta\fud{i_n}{j_n}$. Since the CFT kinematical structure is the same (up to the permutation of external legs), the bulk vertices for different orderings should be essentially the same. To put it differently, if we know all correlators of higher-spin currents in the theory of a single complex scalar field $\bar\phi$, $\phi$, then we know them in the theory of $M$ complex scalar fields $\bar\phi^i$, $\phi_j$. In the chiral theory, the single vertex principle follows from the dualities and the shuffle relations. On physics grounds we expect that the single vertex principle should be true in any higher-spin gravity, but the exact mathematical realization can differ.  

On the formal mathematical side, it is clear that almost no details are needed about the space of indicators in order to recover the AS-differential and the gluing rules that correspond to Gerstenhaber insertions. Therefore, there should exist a very general relation between these structures, which we will explore in future work. In particular, one can find a rigorous analytical argument (as opposite to our picturesque one) for why the Stasheff relations are satisfied.

\section*{Acknowledgments}
We are grateful to Thomas Basile and Richard van Dongen for useful discussions and comments on the draft. The work of E. S. was partially supported by the European Research Council (ERC) under the European Union’s Horizon 2020 research and innovation programme (grant agreement No 101002551). 
During the preparation of this work, the authors used ChatGPT to assist with language editing, drafting pictures and testing some ideas. The authors take full responsibility for the content of the manuscript.

\appendix
\section{Notation}
\paragraph{Derivatives and indices.}
The two-component indices $A,B,...=1,2$ and $A',B',...=1,2$ are raised as follows
\begin{align}
    y^A&=\epsilon^{AB}y_B\,, && y^A\epsilon_{AB}=y_B\,,\\
    \epsilon^{AB}&=-\epsilon^{BA}=\begin{pmatrix}
        0 & 1 \\ -1 &0 
    \end{pmatrix}=\epsilon_{AB}=-\epsilon_{BA}
\end{align}
For the invariant tensor we have $\epsilon_{AB}\epsilon^{CB}=\epsilon\fdu{A}{C}\equiv \delta_A^C=-\epsilon\fud{C}{A}$. The indices on derivatives $\pl_A\equiv \pl/ \pl  y^A$ are raised and lowered according to the same rules as for all vectors, e.g. $\pl^A=\epsilon^{AB}\pl_B$. Note that this gives $\pl^A=-\pl/\pl y_A$. In particular, we have
\begin{align}
    \pl^A y^B&= \epsilon^{AB}\,, &\pl_A y_B&= \epsilon_{AB}\,, & \pl_A y^B&= \epsilon\fdu{A}{B}\equiv \delta_A^B\,, & \pl^A y_B&=\epsilon\fud{A}{B}=-\epsilon\fdu{B}{A}=-\delta_B^A
\end{align}
$N_y=y^C\pl_C$ acts as the number operator: $[N_y, y_A]=y_A$, $[N_y, \pl_A]=-\pl_A$. One often abbreviates $u\cdot v\equiv u^A v_A$. In particular, $a\cdot \pl^y\equiv a^A \pl^y_A$ is a translation operator in $y$, i.e. $\exp[a\cdot \pl^y] f(y)=f(y+a)$. The same applies to primed indices $A',B',...$ and the corresponding variables $\bry^{A'}$ and $\brz^{A'}$, if present.

A group of indices $A_1...A_k$ in which some tensor is symmetric can be abbreviated to $A(k)$. Likewise, all indices denoted by the same letter are assumed to be symmetric already or need to be symmetrized over. 

\paragraph{Poly-differential operators.} As a first approximation,  $A_\infty$-structure maps $m_n$ act on polynomials $f_i(y)$ in $y^A$ (or $\bry^{A'}$, but we mostly work with $y^A$ whenever $\bry^{A'}$ can be omitted as passive spectators). If needed, this class can be completed in one way or another. The result must be a polynomial again. The structure map contracts pairs of indices on different arguments and symmetrizes the remaining indices using $y^A$. For example,
\begin{align}
    m_n(f_1,f_2,\ldots,f_n)= \sum y_A\cdots y_A \,f_1\fud{A\cdots}{B\cdots M \cdots}\wedge f_2\fud{A\cdots B\cdots}{N\cdots} f_3^{A\cdots M\cdots N\cdots} \ldots\,.
\end{align}
It is efficient to represent structure maps as poly-differential operators
\begin{align}
    m_n(f_1,\ldots,f_n)&= m_n(y, \pl_1,\ldots,\pl_n)\, f_1(y_1)\cdots f_n(y_n) \Big|_{y_i=0}\,.
\end{align}
We will often omit $|_{y_i=0}$ at the end and the arguments $f_i(y_i)$ of the vertices. To make input and output arguments appear democratically we replace the operators with the corresponding symbols. We use two conventions. 

I. The idea is to save space and get rid of annoying $i$-factors. We defined $p^i_A\equiv \pl^{y_i}_A$ and $p_0^A\equiv y^A$. Lorentz invariance implies that the symbols depend only on the contractions $p_{ij}\equiv p_i \cdot p_j\equiv -\epsilon_{AB}p^A_{i}p_{j}^B=p^A_{i}p_{jA}$. In particular, $\exp[p_0\cdot p_i]f(y_i)=f(y_i+y)$ represents the shift operator. The Moyal-Weyl star-product is defined as
\begin{align}\label{WMPA}
    (f\star g)(y)&= \exp[y^A(\pl^1_A+\pl^2_A) -\hhbar \,\epsilon^{AB} \pl^1_A\pl^2_B] \, f(y_1) g(y_2) \Big|_{y_{1,2}=0}\,,
\end{align}
which we can also write in the more familiar form
\begin{equation}\label{sp}
a\star b=\exp\big[\hhbar \, \pl_{y_1}\cdot \pl_{y_2}\big] a(y_1) \,b(y_2)\,\Big|_{\substack{\displaystyle{}y_{1,2}=y }}\,,
\end{equation}
Its symbol is $\exp[p_{01}+p_{02} +\hhbar p_{12} ]$. The generators act as
\begin{align*}
    y_{A}\star f &=(y_{A}  -\hhbar\, \pl^y_{A})f\,,  &
    f \star y_{A} &=(y_{A}  +\hhbar\, \pl^y_{A})f\,, 
\end{align*}
and a formal integral representation is
\begin{align}\label{IS}
    (f\star g)(y)&\sim \int du\,dq\,f(y+u) g(y+q) \exp(-u\cdot q /\hhbar)\,.
\end{align}

Whenever poly-differential operators in $y$ and $\bry$ have to co-exist we will use $\bar{p}$'s for symbols of poly-differential operators in $\bry$'s, e.g. $\bry^{A'}\equiv \bar{p}_0^{A'}$, $\pl^{\bry_i}_{A'}\equiv \bar{p}_{A'}^i$. 

II. The idea is to be patient and use the canonical form of the Moyal-Weyl star-product. We define $p^i_A\equiv \pl^{y_i}_A$ and $p_0^A\equiv -iy^A$. This time, $\exp[i p_0\cdot p_i]f(y_i)=f(y_i+y)$ represents the shift operator. The Moyal-Weyl star-product is defined as
\begin{align}\label{WMPB}
    (f\star g)(y)&= \exp[y^A(\pl^1_A+\pl^2_A) -i \hhbar \,\epsilon^{AB} \pl^1_A\pl^2_B] \, f(y_1) g(y_2) \Big|_{y_{1,2}=0}\,.
\end{align}
Its symbol is $\exp[i(p_{01}+p_{02} +\hhbar p_{12}) ]$. The generators act as
\begin{align*}
    y_{A}\star f &=(y_{A}  -i\hhbar\, \pl^y_{A})f\,,  &
    f \star y_{A} &=(y_{A}  +i\hhbar\, \pl^y_{A})f\,.
\end{align*}
The integral representation is 
\begin{align}\label{ISB}
    (f\star g)(y)&= \frac{1}{(2\pi\lambda)^2}\int du\,dq\,f(y+u) g(y+q) \exp(+iu\cdot q /\hhbar)\,.
\end{align}

\section{A-infinity}
\label{app:Ainfinity}
We recall the notion of a strongly homotopy associative, or $A_\infty$, algebra \cite{Stasheff,Kajiura:2003ax}, together with the relevant operations on multilinear maps. Consider a graded vector space $V$ and the graded space $W=\mathrm{Hom}(TV,V)$ of multilinear maps from the tensor algebra $TV$ to $V$. For homogeneous maps $f\in\mathrm{Hom}(T^nV,V)$ and $g\in\mathrm{Hom}(T^mV,V)$, the Gerstenhaber composition is given by
\begin{align}\label{comp-prod}
    \begin{aligned}
    (f\circ g)&(a_1,a_2,\ldots,a_{m+n-1})\\
    &=\sum_{i=0}^{n-1}(-1)^{|g|\sum_{j=1}^i|a_j|}
    f(a_1,\ldots,a_i,g(a_{i+1},\ldots,a_{i+m}),\ldots,a_{m+n-1})\,,
    \end{aligned}
\end{align}
where the arguments $a_i\in V$ are homogeneous and $|g|$, $|a_i|$ denote the corresponding degrees. Although this composition is not associative, its graded commutator,
\begin{align}
    \gers{f,g}=f\circ g-(-1)^{|f||g|}g\circ f\,,
\end{align}
defines a graded Lie bracket. In particular, it satisfies graded antisymmetry and the Jacobi identity,
\begin{align}\label{JI}
    \gers{f,g}&=-(-1)^{|f||g|}\gers{g,f}\,,
    &
    \gers{\gers{f,g},h}
    &=\gers{f,\gers{g,h}}-(-1)^{|f||g|}\gers{g,\gers{f,h}}\,.
\end{align}
An $A_\infty$ structure on $V$ is specified by an element $m\in W$ of degree $-1$ that obeys the Maurer--Cartan equation\footnote{A conventional approach is to introduce the suspension $V[1]$ and formulate the $A_\infty$ structure on the shifted space. Here we incorporate the degree shift into the grading of $V$ itself, thereby dispensing with an explicit suspension.}
\begin{align}\label{mm}
    \gers{m,m}=0\,.
\end{align}
Decomposing $m$ according to the number of arguments,
\begin{align}
    m=\sum_{n\geq 1}m_n\,,
    \qquad m_n\in\mathrm{Hom}(T^nV,V)\,,
\end{align}
one finds that the single equation \eqref{mm} is equivalent to an infinite hierarchy of quadratic constraints on the maps $m_n$. These are precisely the Stasheff identities \cite{Stasheff}.

\subsection{Symbols}
Let us work out the typical operations that contribute to $A_\infty$-relations. We recall that the symbol of the star-product $a\star b$ is $e^{p_{01}+p_{02}+\lambda p_{12}}$. Note that the star-product is not the same as the left/right actions on the dual space that correspond to $m_2(a,\alpha)$, $m_2(\alpha,a)$ of chiral vertices.

\paragraph{Star-product formulas.} For the left action the algebra element is sometimes twisted, $\alpha \star \pi(a)$, where $\pi(a(y))\equiv\tilde{a}(y)=a(-y)$, the symbol is $e^{p_{01}-p_{02}-\lambda p_{12}}$. Note that the action on the dual space is, in general, different from the left and twisted right actions. Let us consider a generic multilinear map $V$
\begin{equation}\label{eq:lambda-symbol-definition}
 \VV(a_1,\ldots,a_n)(y)=
 \left.V(p_0,p_1,\ldots,p_n)
 a_1(y_1)\cdots a_n(y_n)\right|_{y_i=0}\,.
\end{equation}
All the basic composition rules that involve the star-product are 
\begin{align}
 a_1\star \VV(a_2,\ldots,a_{n+1})
 &\longleftrightarrow
 e^{p_{01}}V(p_0+\lambda p_1,p_2,\ldots,p_{n+1})\,,
 \label{eq:lambda-dictionary-left}\\
 \VV(a_1,\ldots,a_n)\star a_{n+1}
 &\longleftrightarrow
 e^{p_{0,n+1}}V(p_0-\lambda p_{n+1},p_1,\ldots,p_n)\,,
 \label{eq:lambda-dictionary-right}\\
 \VV(a_1,\ldots,a_n)\star\widetilde a_{n+1}
 &\longleftrightarrow
 e^{-p_{0,n+1}}V(p_0+\lambda p_{n+1},p_1,\ldots,p_n)\,,
 \label{eq:lambda-dictionary-twisted-right}\\
 \VV(\ldots,a_k\star a_{k+1},\ldots)
 &\longleftrightarrow
 e^{\lambda p_{k,k+1}}
 V(p_0,\ldots,p_k+p_{k+1},\ldots)\,,
 \label{eq:lambda-dictionary-internal}\\
 \VV(\ldots,a_k\star\widetilde a_{k+1},\ldots)
 &\longleftrightarrow
 e^{-\lambda p_{k,k+1}}
 V(p_0,\ldots,p_k-p_{k+1},\ldots)\,,
 \label{eq:lambda-dictionary-internal-twist}\\
 a_1\star\widetilde{\VV}(a_2,\ldots,a_{n+1})
 &\longleftrightarrow
 e^{p_{01}}V(-p_0-\lambda p_1,p_2,\ldots,p_{n+1})\,.
 \label{eq:lambda-dictionary-output-twist}
\end{align}

\paragraph{Left/right module actions.} The left/right module actions in terms of the corresponding symbols read
\begin{align}
 a_1\cdot\mathcal U(x_2,\ldots,x_{n+1})
 &\ \longleftrightarrow\
 e^{\lambda p_{01}}
 U(p_0+p_1,p_2,\ldots,p_{n+1})\,,
 \label{eq:dual-dict-left-U}\\
 \mathcal U(x_1,\ldots,x_n)\cdot a_{n+1}
 &\ \longleftrightarrow\
 e^{-\lambda p_{0,n+1}}
 U(p_0+p_{n+1},p_1,\ldots,p_n)\,,
 \label{eq:dual-dict-right-U}\\
 \mathcal V(x_1,\ldots,x_n)\cdot \alpha_{n+1}
 &\ \longleftrightarrow\
 e^{p_{0,n+1}}
 V(\lambda p_0-p_{n+1},p_1,\ldots,p_n)\,,
 \label{eq:dual-dict-V-on-M}\\
 \alpha_1\cdot\mathcal V(x_2,\ldots,x_{n+1})
 &\ \longleftrightarrow\
 e^{p_{01}}
 V(-\lambda p_0-p_1,p_2,\ldots,p_{n+1})\,.
 \label{eq:dual-dict-M-on-V}
\end{align}
When a module input is obtained by a binary action, the complete rules are
\begin{align}
 \mathcal W(\ldots,a_k\cdot \alpha_{k+1},\ldots)
 &\ \longleftrightarrow\
 e^{p_{k,k+1}}
 W(p_0,\ldots,p_{k+1}+\lambda p_k,\ldots)\,,
 \label{eq:dual-dict-internal-AM}\\
 \mathcal W(\ldots,\alpha_k\cdot a_{k+1},\ldots)
 &\ \longleftrightarrow\
 e^{-p_{k,k+1}}
 W(p_0,\ldots,p_k-\lambda p_{k+1},\ldots)\,.
 \label{eq:dual-dict-internal-MA}
\end{align}
In order to translate to the convention II one just needs to add $i$ to all exponents above and leave all arguments of $V$ as they are. 

\section{More on cubic vertices}

\subsection{How strong is the duality?} 
\label{subsec:dualitylocality}
The numerous dualities between the chiral vertices are useful at least in reducing the number of independent ones. From the perspective of $A_\infty$-algebras, these dualities express cyclicity. Since the local vertices came out cyclic, one may wonder if the condition for the $A_\infty$-algebra to be cyclic is equivalent to locality. The complete list of dualities reads
\begin{align}
&\begin{aligned}
 U_1(p_0,p_1,p_2,p_3)&=V_1(-p_3,p_0,p_1,p_2)\,,\notag\\
 U_2(p_0,p_1,p_2,p_3)&=-V_2(-p_1,p_2,p_3,p_0)\,,\notag\\
 U_3(p_0,p_1,p_2,p_3)&=-V_3(-p_1,p_2,p_3,p_0)\,,
\end{aligned} &&
\begin{aligned}
     V_3(p_0,p_1,p_2,p_3)&=V_1(-p_1,p_2,p_3,-p_0)\,,\notag\\
 V_2(p_0,p_1,p_2,p_3)&=-V_2(-p_2,p_3,-p_0,p_1)\,,
\\
 U_3(p_0,p_1,p_2,p_3)&=-U_1(p_3,p_0,p_1,p_2)\,,\notag\\
 U_2(p_0,p_1,p_2,p_3)&=-U_2(p_2,p_3,p_0,p_1)\,.
\end{aligned}
\end{align}
These equations are not independent; together they express the
two complete orbits: 
\begin{equation}
\begin{aligned}
AAMM&\longleftrightarrow AMMA
     \longleftrightarrow MMAA
     \longleftrightarrow MAAM\,,\\
AMAM&\longleftrightarrow MAMA\,.
\end{aligned}
\label{eq:csh-necklaces}
\end{equation}
Recall that the pairing is defined as
\begin{equation}
 B(a,\alpha)=(a\star_{\lambda=1} \alpha)(0)
 =\left.e^{p_{12}}a(y_1)\alpha(y_2)\right|_{y_1=y_2=0}\,.
 \label{eq:cycdef-pairing}
\end{equation}
The identity $(f\star h)(0)=(h\star\pi(f))(0)$ implies
\begin{equation}
 B(a\star b,\alpha)=B(a,b\star \alpha)=B(b,\alpha\star\pi(a))\,.
 \label{eq:cycdef-invariance}
\end{equation}
The cyclic dualities of the source form two orbits:
\begin{align}
 B(V_1(a,b,\alpha),\beta)
 &=B(a,U_1(b,\alpha,\beta))=-B(b,U_3(\alpha,\beta,a))
   =B(V_3(\beta,a,b),\alpha)\,,\label{eq:cycdef-orbit1}\\
 B(V_2(a,\alpha,b),\beta)
 &=B(a,U_2(\alpha,b,\beta))=-B(V_2(b,\beta,a),\alpha)
   =-B(b,U_2(\beta,a,\alpha))\,.\label{eq:cycdef-orbit2}
\end{align}
Starting with arbitrary redefinitions 
\begin{equation}
  g(a,\alpha)=g_1(a,\alpha)\in A\,,\qquad
 g(\alpha,a)=g_2(\alpha,a)\in A\,,\qquad g(\alpha,\beta)=g_3(\alpha,\beta)\in M\,.
 \label{eq:cycdef-gcomponents}
\end{equation}
Cyclicity requires that
the three components of $g$ be adjoints of a single scalar
trilinear form $H$:
\begin{equation}
H(a,\alpha,\beta)=B(g_1(a,\alpha),\beta)=B(g_2(\beta,a),\alpha)
                  =-B(a,g_3(\alpha,\beta))\,.
 \label{eq:cycdef-H}
\end{equation}
There is no requirement that $H(a,\alpha,\beta)$ be symmetric or
antisymmetric under $\alpha\leftrightarrow \beta$. An arbitrary choice of $H(a,\alpha,\beta)$ can violate locality. Thus locality and the dualities are inequivalent.

\subsection{Fixed prefactors imply the dualities} 
\label{subsec:prefactorduality}
Each chiral vertex is proportional to some $p_{ij}$ and omits certain other contractions. For example, $\UU_1$ contains $p_{23}$ in neither its exponential nor its prefactor. The absence of $p_{23}$ from the exponential expresses locality. By duality, $\VV_1$ contains no $p_{03}$. The following table summarizes these properties.
\begin{equation}
 \begin{array}{c|cccccc}
  &V_1&V_2&V_3&U_1&U_2&U_3\\ \hline
 \text{overall factor}&p_{12}&p_{13}&p_{23}&p_{01}&p_{02}&p_{03}\\
 \text{absent contraction}&p_{03}&p_{02}&p_{01}&p_{23}&p_{13}&p_{12}\,.
 \end{array}
 \label{eq:three-conditions}
\end{equation}
The module-valued vertices' prefactors in \eqref{eq:three-conditions} imply
\begin{equation}
m_3(a,\alpha,\beta)\Big|_{p_0=0}=m_3(\alpha,a,\beta)\Big|_{p_0=0}=m_3(\alpha,\beta,a)\Big|_{p_0=0}=0\,.
 \label{eq:three-zero-output}
\end{equation}
Indeed, each output carries at least one power of the output spinor. Recall the pairing $B(a,\alpha)=(a\star \alpha)(0)$. 
Evaluate the six module-valued Stasheff equations at $y=0$.
Every term with an outer $m_3$ vanishes by
\eqref{eq:three-zero-output}. The remaining two terms give,
respectively,
\begin{align}
 B(V_1(a,b,\alpha),\beta)&=B(a,U_1(b,\alpha,\beta))\,,\notag &
 B(V_2(a,\alpha,b),\beta)&=B(a,U_2(\alpha,b,\beta))\,,\notag\\
 B(b,U_1(a,\alpha,\beta))&=-B(a,U_3(\alpha,\beta,b))\,,\notag &
 B(V_3(\alpha,a,b),\beta)&=B(V_1(a,b,\beta),\alpha)\,,\notag\\
 B(b,U_2(\alpha,a,\beta))&=-B(V_2(a,\beta,b),\alpha)\,,\notag &
 B(b,U_3(\alpha,\beta,a))&=-B(V_3(\beta,a,b),\alpha)\,.
 \label{eq:three-six-pairings}
\end{align}
For example, the equation on $(a,b,\alpha,\beta)$ is
\[
 V_1(a,b,\alpha)\star \beta-a\star U_1(b,\alpha,\beta)
 +U_1(a\star b,\alpha,\beta)-U_1(a,b\star \alpha,\beta)=0\,.
\]
Its last two terms vanish at the output origin, giving the first in  \eqref{eq:cycdef-orbit1}. 
We assumed neither locality nor cyclicity of the redefinition $g$ in 
this argument. Requiring the prefactors only for the $V$ vertices
would not justify this implication: the three $U$ prefactors are essential. Let us stress that the fixed prefactors do not imply uniqueness. It is easy to find redefinitions that preserve both the dualities and the fixed prefactors. It should be possible to extend the arguments above to all orders, see \cite{Valerev:2026wos} for a similar line of arguments. 

One can also show that the fixed prefactors together with locality (meaning the absence of the particular contractions $p_{ij}$ indicated in the table above) imply uniqueness.

\section{Shuffle relations}
\label{app:ShuffleProof}
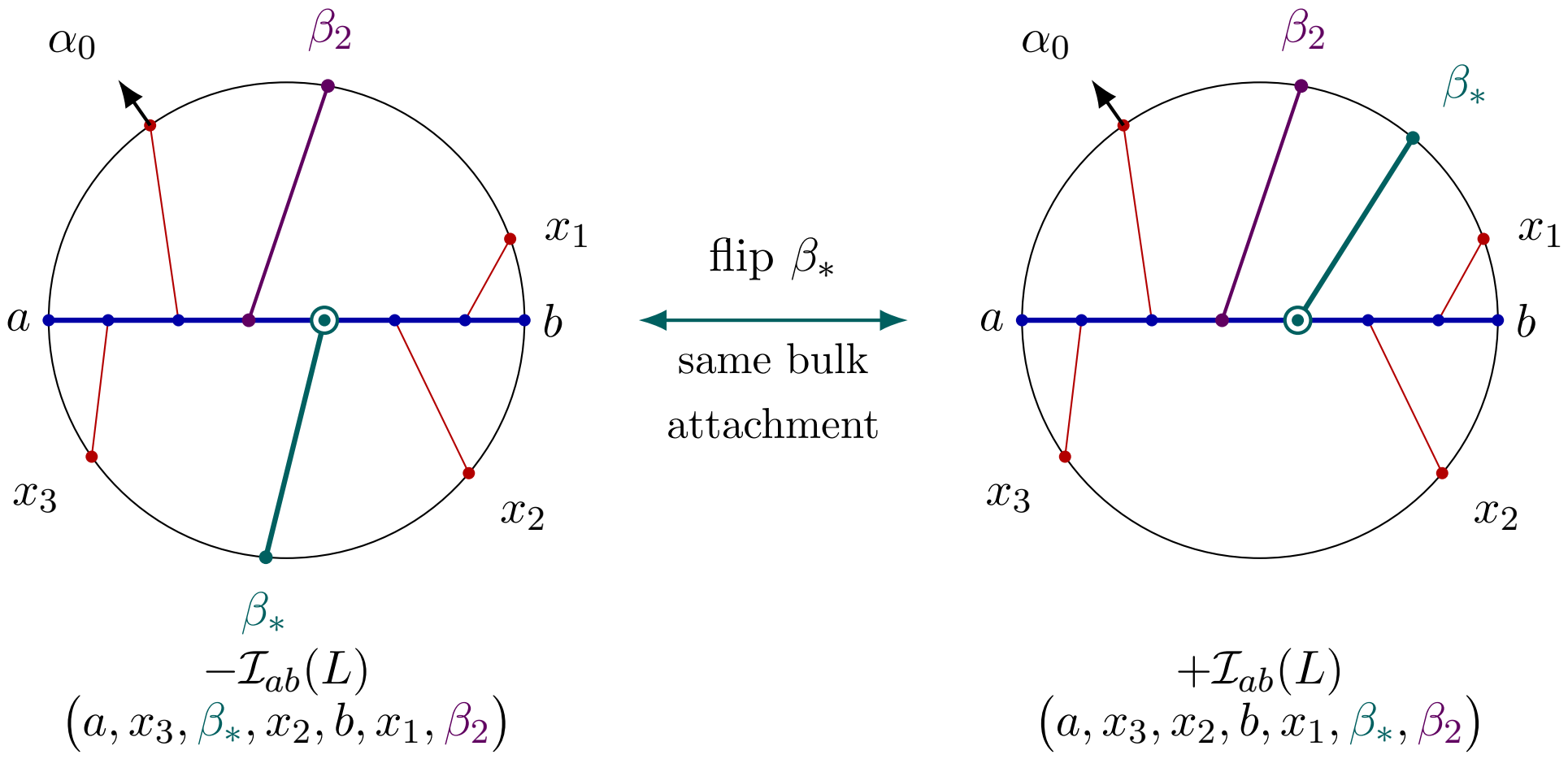
\begin{figure}[htbp]
\centering
\begin{tikzpicture}[scale=.88,>=Latex,font=\small,
 ordinary/.style={red!70!black},
 otherbeta/.style={violet!75!black,thick},
 pivot/.style={teal!75!black,very thick},
 spine/.style={very thick,blue!65!black}]

\begin{scope}
 \draw (0,0) circle (2.2);
 \draw[spine] (-2.2,0)--(2.2,0);
 \node[left] at (-2.2,0) {$a$};
 \node[right] at (2.2,0) {$b$};
 \foreach \x/\ang in {1.65/20,1/320,-1/125,-1.65/215}
   \draw[ordinary] (\x,0)--(\ang:2.2);
 \draw[otherbeta] (-.35,0)--(80:2.2);
 \draw[pivot] (.35,0)--(265:2.2);
 \foreach \x in {-2.2,-1.65,-1,1,1.65,2.2}
   \fill[blue!65!black] (\x,0) circle (1.6pt);
 \fill[violet!75!black] (-.35,0) circle (1.8pt);
 \draw[teal!75!black,thick,fill=white] (.35,0) circle (3.4pt);
 \fill[teal!75!black] (.35,0) circle (1.6pt);
 \foreach \ang in {20,320,125,215}
   \fill[red!70!black] (\ang:2.2) circle (1.6pt);
 \fill[violet!75!black] (80:2.2) circle (1.8pt);
 \fill[teal!75!black] (265:2.2) circle (1.8pt);
 \node[right] at (20:2.36) {$x_1$};
 \node[below right] at (320:2.36) {$x_2$};
 \node[below left] at (215:2.36) {$x_3$};
 \node[above,text=violet!75!black] at (80:2.36) {$\beta_2$};
 \node[below,text=teal!75!black] at (265:2.36) {$\beta_*$};
 \draw[->,thick] (125:2.2)--(125:2.72);
 \node[above left] at (125:2.75) {$\alpha_0$};
 \node at (0,-3.25) {$-\mathcal I_{ab}(L)$};
 \node at (0,-3.73)
  {$\bigl(a,x_3,{\color{teal!75!black}\beta_*},x_2,b,x_1,
          {\color{violet!75!black}\beta_2}\bigr)$};
\end{scope}

\draw[<->,thick,teal!75!black] (3.25,0)--(5.75,0)
 node[midway,above=5pt,text=black] {flip $\beta_*$};
\node[align=center,font=\footnotesize] at (4.5,-.65)
 {same bulk\\attachment};

\begin{scope}[xshift=9cm]
 \draw (0,0) circle (2.2);
 \draw[spine] (-2.2,0)--(2.2,0);
 \node[left] at (-2.2,0) {$a$};
 \node[right] at (2.2,0) {$b$};
 \foreach \x/\ang in {1.65/20,1/320,-1/125,-1.65/215}
   \draw[ordinary] (\x,0)--(\ang:2.2);
 \draw[otherbeta] (-.35,0)--(80:2.2);
 \draw[pivot] (.35,0)--(50:2.2);
 \foreach \x in {-2.2,-1.65,-1,1,1.65,2.2}
   \fill[blue!65!black] (\x,0) circle (1.6pt);
 \fill[violet!75!black] (-.35,0) circle (1.8pt);
 \draw[teal!75!black,thick,fill=white] (.35,0) circle (3.4pt);
 \fill[teal!75!black] (.35,0) circle (1.6pt);
 \foreach \ang in {20,320,125,215}
   \fill[red!70!black] (\ang:2.2) circle (1.6pt);
 \fill[violet!75!black] (80:2.2) circle (1.8pt);
 \fill[teal!75!black] (50:2.2) circle (1.8pt);
 \node[right] at (20:2.36) {$x_1$};
 \node[below right] at (320:2.36) {$x_2$};
 \node[below left] at (215:2.36) {$x_3$};
 \node[above,text=violet!75!black] at (80:2.36) {$\beta_2$};
 \node[above right,text=teal!75!black] at (50:2.36) {$\beta_*$};
 \draw[->,thick] (125:2.2)--(125:2.72);
 \node[above left] at (125:2.75) {$\alpha_0$};
 \node at (0,-3.25) {$+\mathcal I_{ab}(L)$};
 \node at (0,-3.73)
  {$\bigl(a,x_3,x_2,b,x_1,{\color{teal!75!black}\beta_*},
          {\color{violet!75!black}\beta_2}\bigr)$};
\end{scope}
\end{tikzpicture}
\caption{The first case: every $\beta$ precedes $\alpha_0$ in bulk
order, and $\beta_*$ is the first $\beta$. The common bulk word is
$L=(x_1,x_2,\beta_*,\beta_2,\alpha_0,x_3)$.
Moving $\beta_*$ from south to north passes the block $(x_2,b,x_1)$.
Both input words are shuffles of $w=(a,x_3,x_2,b,x_1)$ and
$B=(\beta_*,\beta_2)$, again with $\beta_*=\beta_1$.
The output $\alpha_0$ is omitted from the displayed input words.
The circled bulk attachment stays fixed, and the numbers of
southern lines are three and two.}
\label{fig:ps-flip-b}
\end{figure}

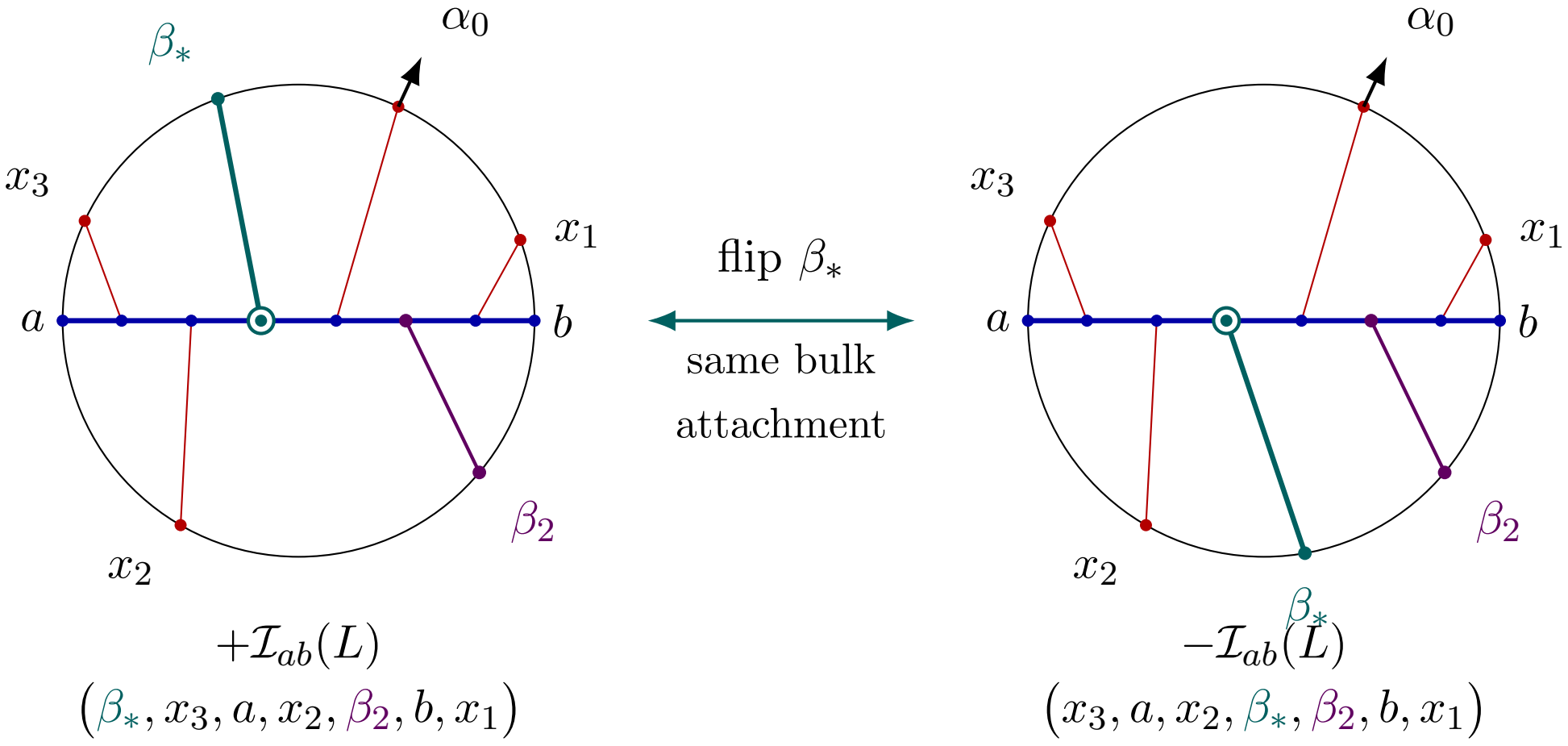
\begin{figure}[htbp]
\centering
\begin{tikzpicture}[scale=.88,>=Latex,font=\small,
 ordinary/.style={red!70!black},
 otherbeta/.style={violet!75!black,thick},
 pivot/.style={teal!75!black,very thick},
 spine/.style={very thick,blue!65!black}]

\begin{scope}
 \draw (0,0) circle (2.2);
 \draw[spine] (-2.2,0)--(2.2,0);
 \node[left] at (-2.2,0) {$a$};
 \node[right] at (2.2,0) {$b$};
 \foreach \x/\ang in {1.65/20,.35/65,-1/240,-1.65/155}
   \draw[ordinary] (\x,0)--(\ang:2.2);
 \draw[otherbeta] (1,0)--(320:2.2);
 \draw[pivot] (-.35,0)--(110:2.2);
 \foreach \x in {-2.2,-1.65,-1,.35,1.65,2.2}
   \fill[blue!65!black] (\x,0) circle (1.6pt);
 \fill[violet!75!black] (1,0) circle (1.8pt);
 \draw[teal!75!black,thick,fill=white] (-.35,0) circle (3.4pt);
 \fill[teal!75!black] (-.35,0) circle (1.6pt);
 \foreach \ang in {20,65,240,155}
   \fill[red!70!black] (\ang:2.2) circle (1.6pt);
 \fill[violet!75!black] (320:2.2) circle (1.8pt);
 \fill[teal!75!black] (110:2.2) circle (1.8pt);
 \node[right] at (20:2.36) {$x_1$};
 \node[above left] at (155:2.36) {$x_3$};
 \node[below left] at (240:2.36) {$x_2$};
 \node[below right,text=violet!75!black] at (320:2.36) {$\beta_2$};
 \node[above left,text=teal!75!black] at (110:2.36) {$\beta_*$};
 \draw[->,thick] (65:2.2)--(65:2.72);
 \node[above right] at (65:2.75) {$\alpha_0$};
 \node at (0,-3.03) {$+\mathcal I_{ab}(L)$};
 \node at (0,-3.63)
  {$\bigl({\color{teal!75!black}\beta_*},x_3,a,x_2,
          {\color{violet!75!black}\beta_2},b,x_1\bigr)$};
\end{scope}

\draw[<->,thick,teal!75!black] (3.25,0)--(5.75,0)
 node[midway,above=5pt,text=black] {flip $\beta_*$};
\node[align=center,font=\footnotesize] at (4.5,-.65)
 {same bulk\\attachment};

\begin{scope}[xshift=9cm]
 \draw (0,0) circle (2.2);
 \draw[spine] (-2.2,0)--(2.2,0);
 \node[left] at (-2.2,0) {$a$};
 \node[right] at (2.2,0) {$b$};
 \foreach \x/\ang in {1.65/20,.35/65,-1/240,-1.65/155}
   \draw[ordinary] (\x,0)--(\ang:2.2);
 \draw[otherbeta] (1,0)--(320:2.2);
 \draw[pivot] (-.35,0)--(280:2.2);
 \foreach \x in {-2.2,-1.65,-1,.35,1.65,2.2}
   \fill[blue!65!black] (\x,0) circle (1.6pt);
 \fill[violet!75!black] (1,0) circle (1.8pt);
 \draw[teal!75!black,thick,fill=white] (-.35,0) circle (3.4pt);
 \fill[teal!75!black] (-.35,0) circle (1.6pt);
 \foreach \ang in {20,65,240,155}
   \fill[red!70!black] (\ang:2.2) circle (1.6pt);
 \fill[violet!75!black] (320:2.2) circle (1.8pt);
 \fill[teal!75!black] (280:2.2) circle (1.8pt);
 \node[right] at (20:2.36) {$x_1$};
 \node[above left] at (155:2.36) {$x_3$};
 \node[below left] at (240:2.36) {$x_2$};
 \node[below right,text=violet!75!black] at (320:2.36) {$\beta_2$};
 \node[below,text=teal!75!black] at (280:2.36) {$\beta_*$};
 \draw[->,thick] (65:2.2)--(65:2.72);
 \node[above right] at (65:2.75) {$\alpha_0$};
 \node at (0,-3.03) {$-\mathcal I_{ab}(L)$};
 \node at (0,-3.63)
  {$\bigl(x_3,a,x_2,{\color{teal!75!black}\beta_*},
          {\color{violet!75!black}\beta_2},b,x_1\bigr)$};
\end{scope}
\end{tikzpicture}
\caption{The second case: $\beta_*$ is the last $\beta$ in bulk order
and lies after $\alpha_0$. The common bulk word, read from $b$ to
$a$, is $L=(x_1,\beta_2,\alpha_0,\beta_*,x_2,x_3)$.
Moving $\beta_*$ from north to south passes the block $(x_3,a,x_2)$.
Both input words are shuffles of $w=(x_3,a,x_2,b,x_1)$ and
$B=(\beta_*,\beta_2)$; here $\beta_*=\beta_1$.
The displayed words omit the paired output $\alpha_0$, which is
last in the full boundary word. The circled bulk attachment stays
fixed, and the numbers of southern lines are two and three.}
\label{fig:ps-flip-a}
\end{figure}

We are going to show that in any shuffle relation all terms cancel pairwise. Firstly, all shuffle relations can be generated from shuffles of the form $(a,A_1,b,A_2)\mathbin{\amalg}B$, where $B=(\beta_1,\ldots,\beta_k)$ is a
nonempty word of even module arguments and $A_{1,2}$ are (possibly empty) words of module arguments. Therefore, let us consider shuffles $w\mathbin{\amalg}B$, where $w$ contains
both algebra arguments. We will show that one can always flip a single $\beta$ to get another diagram that belongs to the same shuffle. The two universally admissible moves are: 1) first bulk \(\beta\), provided it precedes \(\alpha_0\): it moves between the last southern and first northern-before-cut positions; 2) last bulk \(\beta\), provided it follows \(\alpha_0\): it moves between the last northern-after-cut and first southern positions. These are adjacent positions in the projected \(\beta\)-word, so its order stays unchanged. Figures~\ref{fig:ps-flip-a} and~\ref{fig:ps-flip-b} illustrate the moves. Since $B$ is nonempty, at least one of the two moves is possible.

Pair the output with a northern module $\alpha_0$, and fix the
complete bulk word $L=(\ell_1,\ldots,\ell_N)$, read from $b$ to
$a$. It includes $\alpha_0$, so the vertex has arity $N+1$.
Every disk with this bulk word has symbol
$(-1)^{s(D)}\mathcal I_{ab}(L)$, where $s(D)$ is the number of
southern lines and
\begin{equation}
 \mathcal I_{ab}(L)=
 \left.
 \int_{D_N}d\mu_N\,p_{ab}^{N-1}
 \exp\!\left[\sum_{i=1}^{N}
       (u_i p_{a\ell_i}+v_i p_{b\ell_i})\right]
 \right|_{p_{\alpha_0}=-p_0}\,.
 \label{eq:ps-common-integral}
\end{equation}
Thus changing a line's hemisphere while retaining the complete
bulk order affects only the sign. The seed domain, measure,
assignment of $q_i=(u_i,v_i)$ to labels and output substitution
are unchanged. Therefore, all terms in the shuffle cancel pairwise.

\section{Drinfeld twists, the Moyal product and A-infinity}
\label{app:Drinfeld}
The Moyal--Weyl product is the standard example of a product induced by
an abelian Drinfeld twist. The same construction applies to an entire
$A_\infty$-algebra, provided the symmetry used in the twist acts
equivariantly on every structure map. This extension follows from the
standard transport of operadic algebra structures by monoidal functors.
We spell out the construction and the role of its assumptions.

\paragraph{The twist equation.}
Let $H$ be a Hopf algebra over a field of characteristic zero,
concentrated in degree zero, with coproduct
$\Delta$ and counit $\varepsilon$. All tensor products and operations
below are completed in the formal deformation parameter.
A Drinfeld twist is an invertible element
$\mathcal F\in(H\otimes H)[[\lambda]]$, with
$\mathcal F=1\otimes1+O(\lambda)$, satisfying
\begin{align}
 \mathcal F_{12}(\Delta\otimes\mathrm{id})\mathcal F
 &=\mathcal F_{23}(\mathrm{id}\otimes\Delta)\mathcal F\,,
 \label{eq:dtma-cocycle}\\
 (\varepsilon\otimes\mathrm{id})\mathcal F
 &=(\mathrm{id}\otimes\varepsilon)\mathcal F=1\,.
 \label{eq:dtma-normalization}
\end{align}
Here $\mathcal F_{12}=\mathcal F\otimes1$ and
$\mathcal F_{23}=1\otimes\mathcal F$.
The twisted Hopf algebra has the same multiplication as $H$ and coproduct
$\Delta_{\mathcal F}(h)=\mathcal F\Delta(h)\mathcal F^{-1}$.
If $(B,\mu)$ is an associative $H$-module algebra, meaning
$h\mu=\mu\Delta(h)$, its deformed multiplication is
\begin{equation}
 \mu_{\mathcal F}=\mu\circ\mathcal J\,,
 \qquad \mathcal J:=\mathcal F^{-1}\,.
 \label{eq:dtma-product}
\end{equation}
i.e. the symmetry action is compatible with multiplication. Actions on tensor factors are implicit in this notation. Its explicit meaning is
\[
h\triangleright(ab)
=\sum
(h_{(1)}\triangleright a)\,
(h_{(2)}\triangleright b)\,.
\]
To see exactly why associativity follows, invert the cocycle equation:
\begin{equation}
 (\Delta\otimes\mathrm{id})\mathcal J\,\mathcal J_{12}
 =(\mathrm{id}\otimes\Delta)\mathcal J\,\mathcal J_{23}\,.
 \label{eq:dtma-inverse-cocycle}
\end{equation}
Equivariance gives
\begin{align}
 \mu_{\mathcal F}(\mu_{\mathcal F}\otimes\mathrm{id})
 &=\mu(\mu\otimes\mathrm{id})
   (\Delta\otimes\mathrm{id})\mathcal J\,\mathcal J_{12}\,,
 \notag\\
 \mu_{\mathcal F}(\mathrm{id}\otimes\mu_{\mathcal F})
 &=\mu(\mathrm{id}\otimes\mu)
   (\mathrm{id}\otimes\Delta)\mathcal J\,\mathcal J_{23}\,.
 \label{eq:dtma-associativity}
\end{align}
The right-hand sides coincide by the original associativity and
\eqref{eq:dtma-inverse-cocycle}. Normalization preserves an invariant
unit, while $\mathcal F=1+O(\lambda)$ gives the undeformed limit.
This is the universal deformation mechanism discussed in
\cite{Giaquinto:1994jx}.

\paragraph{The Moyal--Weyl example.}
On $\mathbb R^d$, let $P_\mu=\partial/\partial x^\mu$ and let
$\Theta^{\mu\nu}$ be a constant antisymmetric matrix. The generators
commute and have primitive coproduct:
\begin{equation}
 [P_\mu,P_\nu]=0\,,\qquad
 \Delta P_\mu=P_\mu\otimes1+1\otimes P_\mu\,.
\end{equation}
With the conventional quantum-mechanical normalization, take
\begin{equation}
 \mathcal F_\hbar
 =\exp\!\left(-\frac{i\hbar}{2}
       \Theta^{\mu\nu}P_\mu\otimes P_\nu\right)\,.
 \label{eq:dtma-moyal-twist}
\end{equation}
Applying its inverse before ordinary pointwise multiplication gives
\begin{align}
 (f\star g)(x)
 &=\left.
   \exp\!\left(\frac{i\hbar}{2}\Theta^{\mu\nu}
      \frac{\partial}{\partial x_1^\mu}
      \frac{\partial}{\partial x_2^\nu}\right)
      f(x_1)g(x_2)\right|_{x_1=x_2=x}\,,
 \notag\\
 x^\mu\star x^\nu-x^\nu\star x^\mu
 &=i\hbar\Theta^{\mu\nu}\,.
 \label{eq:dtma-moyal-product}
\end{align}
This is precisely the Moyal--Weyl product. ``Abelian'' refers to the
commuting generators $P_\mu$; their twist produces a noncommutative
product. Indeed, if
$r=\tfrac12\Theta^{\mu\nu}P_\mu\otimes P_\nu$, all three
$r_{12},r_{13},r_{23}$ commute, and both sides of
\eqref{eq:dtma-cocycle} equal
\begin{equation}
 \exp\!\left[-i\hbar(r_{12}+r_{13}+r_{23})\right]\,.
\end{equation}
Thus the exponential is an exact twist, with no further corrections
to its exponent. Commutativity and primitivity are what make this
abelian construction particularly simple. 

\paragraph{Transporting the full $A_\infty$-structure.}
Let $V$ be a graded $H$-module with an uncurved $A_\infty$-structure.
Use suspended conventions, so that $|m_n|=1$ and the Koszul signs
are included in graded tensor products. The essential requirement is
\emph{equivariance of every map},
\begin{equation}
 h\,m_n=m_n\,\Delta^{(n)}(h)
 \qquad(h\in H\,,\ n\geq1)\,,
 \label{eq:dtma-equivariance}
\end{equation}
where $\Delta^{(n)}:H\to H^{\otimes n}$ is the iterated coproduct,
with $\Delta^{(1)}=\mathrm{id}$. For $H=U(\mathfrak g)$ this says
that each degree-zero generator is a derivation of every $m_n$;
in particular it commutes with $m_1$. Define the coherent operators on $n$ inputs by
\begin{equation}
 \mathcal J_1=1\,,\qquad
 \mathcal J_{n+1}
  =(\Delta^{(n)}\otimes\mathrm{id})(\mathcal J)
    (\mathcal J_n\otimes1)\,,
 \qquad
 m_n^{\mathcal F}:=m_n\circ\mathcal J_n\,.
 \label{eq:dtma-nary-twist}
\end{equation}
The rightmost factor acts first. In particular,
$\mathcal J_2=\mathcal J$ and the two definitions of
$\mathcal J_3$ agree by \eqref{eq:dtma-inverse-cocycle}.
The cocycle implies the corresponding agreement for every
parenthesization and, more generally, every insertion. Explicitly,
for $1\leq i\leq k$,
\begin{equation}
 \mathcal J_{k+s-1}
 =\Delta_i^{(s)}(\mathcal J_k)
   (1^{\otimes(i-1)}\otimes\mathcal J_s
       \otimes1^{\otimes(k-i)})\,,
 \label{eq:dtma-block-coherence}
\end{equation}
where $\Delta_i^{(s)}$ applies $\Delta^{(s)}$ to tensor factor $i$.
For any two equivariant operations $f:V^{\otimes k}\to V$ and
$g:V^{\otimes s}\to V$, this yields
\begin{equation}
 (f\circ\mathcal J_k)\circ_i(g\circ\mathcal J_s)
   =(f\circ_i g)\circ\mathcal J_{k+s-1}\,.
 \label{eq:dtma-insertions}
\end{equation}
Here $\circ_i$ is insertion in slot $i$, with its usual graded sign.
Equation \eqref{eq:dtma-equivariance} moves the symmetry acting on the
inserted output onto its inputs, and
\eqref{eq:dtma-block-coherence} combines the resulting factors.
Since the twist is even, it introduces no additional Koszul signs. Consequently, at every arity $n$,
\begin{align}
 &\sum_{\substack{r+s+t=n\\s\geq1}}
 m_{r+1+t}^{\mathcal F}
 (\mathrm{id}^{\otimes r}\otimes m_s^{\mathcal F}
       \otimes\mathrm{id}^{\otimes t})
 \notag=
 \left[\sum_{\substack{r+s+t=n\\s\geq1}}
 m_{r+1+t}
 (\mathrm{id}^{\otimes r}\otimes m_s
       \otimes\mathrm{id}^{\otimes t})\right]
       \mathcal J_n=0\,.
\end{align}
Thus all Stasheff identities are preserved, and
$m_1^{\mathcal F}=m_1$. There are no additional higher twist equations
to solve. Associativity of the twisted binary product alone would
not establish this result: the same coherent operators must be used
at every arity, and every original $m_n$ must be equivariant.

\section{Transition from algebra to topology}
The appendix contains some details and derivations for the general statements quoted in the main text.

\subsection{The complete system for cubic vertices}
\label{app:completeLambdaCubic}
For the other orderings, we use
\begin{align}
V_2(p)={}&e^{p_{01}+p_{02}/\lambda-p_{03}+p_{12}-\lambda p_{13}-p_{23}}
 k_{p_0+\lambda p_1+p_2-\lambda p_3}
 \!\left(\frac{p_0}{\lambda},\frac{p_0}{\lambda}+p_1,
              \frac{p_0}{\lambda}+p_1+\frac{p_2}{\lambda}\right)\,,
 \notag\\
V_3(p)={}&e^{p_{01}/\lambda-p_{02}-p_{03}-p_{12}-p_{13}+\lambda p_{23}}
 l_{p_0+p_1-\lambda p_2-\lambda p_3}
 \!\left(\frac{p_0}{\lambda},\frac{p_0+p_1}{\lambda},
              \frac{p_0+p_1}{\lambda}-p_2\right)\,.
\label{eq:cnr-other-charts}
\end{align}
Substitution of the braided reconstruction formulas gives
\begin{equation}\label{eq:cnr-kl}
\begin{aligned}
 k_Q(x,y,z)&=
 h_Q\!\left(x,x+z-\frac Q\lambda,y+z-\frac Q\lambda\right)
 -h_Q\!\left(x,y,y+z-\frac Q\lambda\right)\,,\\
 l_Q(x,y,z)&=
 -h_Q\!\left(x,x+z-\frac Q\lambda,x+y-\frac Q\lambda\right)\,.
\end{aligned}
\end{equation}
To prove the reduction to \eqref{eq:flr-AS-system}, pair the Stasheff relations with one more
argument. Cyclicity leaves two cyclic arrangements of three algebra
and two module arguments: $AAAMM$ and $AAMAM$. Representatives of their
equations are $AAAM$ and $AAMA$. In the above coordinates they are
$d_{\rm AS}h_Q=0$ and
\begin{align}
0={}&e^{2Q\cdot d}
 h_Q\!\left(a+\frac Q\lambda-d,
             b+\frac Q\lambda-d,
             c+\frac Q\lambda-d\right)-h_Q(a,b,c)
 \notag\\
 &-k_Q(b,c,d)+k_Q(a,c,d)-k_Q(a,b,d)\,.
 \label{eq:cnr-mixed}
\end{align}
Here $a,b,c,d$ are point coordinates, not algebra inputs.
Put $s=d-Q/\lambda$. Applying $d_{\rm AS}h_Q=0$ to the three quadruples
\[
 (a,b,c,c+s)\,,\qquad(a,b,b+s,c+s)\,,\qquad
 (a,a+s,b+s,c+s)
\]
and cancelling their common faces gives the prism identity
\begin{equation}\label{eq:cnr-telescoping}
 k_Q(b,c,d)-k_Q(a,c,d)+k_Q(a,b,d)
 =h_Q(a+s,b+s,c+s)-h_Q(a,b,c)\,.
\end{equation}
Consequently the mixed residual is exactly
\begin{equation}\label{eq:cnr-mixed-Ward}
 e^{2Q\cdot s}h_Q(a-s,b-s,c-s)
 -h_Q(a+s,b+s,c+s)\,.
\end{equation}
Its vanishing for all $s$ is equivalent to
the second line of \eqref{eq:flr-AS-system} after setting $t=2s$. No alternation of $h_Q$ in
its three points has been used.

For completeness, the remaining cyclic dualities in this frame are
\begin{align}
 l_Q(x,y,z)&=e^{-2x\cdot Q}
 h_{-Q}\!\left(x-y,x-z,x-\frac Q\lambda\right)\,,
 \notag\\
 k_Q(x,y,z)&=-e^{-2y\cdot Q}
 k_{-Q}\!\left(y-z,y-\frac Q\lambda,y-\frac Q\lambda-x\right)\,.
 \label{eq:cnr-cyclic-check}
\end{align}
Using \eqref{eq:cnr-kl} and the translation law, the first is
equivalent to the third line of \eqref{eq:flr-AS-system}; the second follows from the
same two properties. This proves sufficiency for all the dualities
and both cyclic classes of Stasheff equations. Conversely, the
$AAAM$ and $AAMA$ equations give closure and the translation law,
and the first duality then gives the reflection condition.

\paragraph{Field redefinitions within the solution space.}
A quadratic degree-zero redefinition $g$ changes the cubic operation
by $m_3\mapsto m_3+[m_2,g]$. Its component $g(a,\alpha)\in A$, with
symbol $g_1$, can be written as
\begin{equation}\label{eq:cnr-gauge-parameter}
 g_1(p_0,p_1,p_2)
 =e^{p_{01}+p_{02}/\lambda+p_{12}}
 \beta_{p_0+\lambda p_1+p_2}
 \!\left(\frac{p_0}{\lambda},\frac{p_0}{\lambda}+p_1\right)\,.
\end{equation}
Its effect on the seed is
\begin{equation}\label{eq:cnr-coboundary}
\quad h_Q\longmapsto h_Q+d_{\rm AS}\beta_Q\,,\qquad
 (d_{\rm AS}\beta_Q)(x,y,z)
 =\beta_Q(y,z)-\beta_Q(x,z)+\beta_Q(x,y)\,.\quad
\end{equation}
In particular, closure is preserved automatically. A convenient
class preserving also the translation law and the dualities is
\begin{equation}\label{eq:cnr-beta-conditions}
\begin{aligned}
 \beta_Q(x+t,y+t)&=e^{-t\cdot Q}\beta_Q(x,y)\,, &
 \beta_Q(x,y)&=-\beta_{-Q}(-y,-x)\,.
\end{aligned}
\end{equation}
The other components are fixed by cyclicity:
\begin{equation}\label{eq:cnr-g-completion}
 g_2(p_0,p_1,p_2)=g_1(-p_1,p_2,-p_0)\,,\qquad
 g_3(p_0,p_1,p_2)=-g_1(-p_2,p_0,p_1)\,,
\end{equation}
where $g_2$ has type $MA\to A$ and $g_3$ has type $MM\to M$. With \eqref{eq:cnr-beta-conditions} this is also a cyclic invariant, 
translation-equivariant, braided-shuffle-compatible redefinition.

\subsection{The complete system for quartic vertices}
\label{app:completeLambdaQuartic}
Below we just add the details that concern the $AAMAM$ Stasheff relation. The reduced source is defined as
\begin{equation}
 S_2(p_1,p_2,p_3;\xi,\eta)
 =S_2(0,p_1,p_2,\xi,p_3,\eta)\,.
\end{equation}
Its full form is 
\begin{equation}
 \begin{aligned}
S_2(a,b,\alpha,c,\beta)
 ={}&\mathcal V_1(\mathcal V_1(a,b,\alpha),c,\beta)-\mathcal V_1(a,\mathcal V_2(b,\alpha,c),\beta)+\mathcal V_1(a,b,\mathcal U_2(\alpha,c,\beta))\,.
 \end{aligned}
 \label{eq:qmin-S2-operator}
\end{equation}
The reduced form is 
\begin{align}
\mathcal S_2={}&
 \mathcal C[f(0,r,p_3,\eta),f(z,p_1,p_2,\xi)]-\mathcal C[f(0,p_1,r,\eta),
                f(z,p_3,p_2,\xi)-f(z,p_2,p_3,\xi)]\notag\\
 &+\mathcal C[f(0,p_1,p_2,r),
                f(-\eta,p_3,z,\xi)-f(-\eta,z,p_3,\xi)]\,.
 \label{eq:qdAS-S2}
\end{align}
The mixed symbol
$X_F(p_0,p_1,u,p_2,v)=\operatorname{symb}m_4(a,\alpha,b,\beta)$
is fixed by duality and shuffle:
\begin{equation}
\begin{aligned}
 X_F(p_0,p_1,u,p_2,v)
 ={}&-F(-u,p_1,p_2,v,-p_0)-F(p_0,p_1,p_2,u,v)-F(p_0,p_1,p_2,v,u)\,.
\end{aligned}
\notag
\end{equation}
After removing some factor the $AAMAM$ equation is
\begin{align}
    0={}&-X_F(0,p_2,\xi,p_3,\eta)
 +X_F(0,p_1+p_2,\xi,p_3,\eta)\notag\\
 &-e^{p_2\cdot\xi}X_F(0,p_1,\xi,p_3,\eta)
 +\bigl(e^{p_3\cdot\eta}-e^{p_3\cdot\xi}\bigr)
 F(0,p_1,p_2,\xi,\eta)+\mathcal S_2\,.
\label{eq:qdAS-second-reduced}
\end{align}
To treat the $AAMAM$ equation, express the mixed vertex in the
same frame as before:
\begin{equation}
\begin{aligned}
 \mathcal B_{\xi,\eta}(a,b,c)
 &=-e^{-c\cdot\xi}X_F(0,b-a,\xi,c-b,\eta)\\
 &=h^{(4)}_{\xi,\eta}(a,b,c)
 +e^{c\cdot(\eta-\xi)}h^{(4)}_{\eta,\xi}(a,b,c)+e^{c\cdot(\eta-\xi)-a\cdot\xi}
 h^{(4)}_{\eta-\xi,-\xi}(a,b,c)\,.
\end{aligned}
\label{eq:qdAS-B}
\end{equation}
$\mathcal B$ is a specified combination of the same unknown
$h^{(4)}$. The second transformed operator is
\begin{equation}
\begin{aligned}
 (\mathcal M h^{(4)})_{\xi,\eta}(a,b,c,d)
 ={}&\mathcal B_{\xi,\eta}(b,c,d)
 -\mathcal B_{\xi,\eta}(a,c,d)+\mathcal B_{\xi,\eta}(a,b,d+b-c)\\
 &+\bigl[e^{(d-c)\cdot(\eta-\xi)}-1\bigr]
 h^{(4)}_{\xi,\eta}(a,b,c)\,.
\end{aligned}
\label{eq:qdAS-M}
\end{equation}
The $AAMAM$-equation now reads
\begin{align}
    \mathcal M h^{(4)}=-\mathcal J_2\,,
\end{align}
where the source is an integral transform of $K_2$ as in the main text and
\begin{equation}
\begin{aligned}
 K_2={}&\Delta_{-X}(a,Y-d+c,Y)
         \Delta_{-Y}(a+d-c,b+d-c,d)\\
 &+\Delta_{-X}(a,b,Y)
   \bigl[\Delta_{-Y}(b,c,d)-\Delta_{-Y}(b,b+d-c,d)\bigr]\\
 &+\Delta_{-X}(a,b,c)
   \bigl[\Delta_{-Y}(X,X+d-c,d)-\Delta_{-Y}(X,c,d)\bigr]\,.
\end{aligned}
\label{eq:qdAS-K2}
\end{equation}
The $AAMAM$-equation does not look AS-friendly. However, if we take the solution for the $AAAMM$-equation from the main text, it can be significantly simplified. Let us recall that $P(a,b,c;X,Y)=\Delta_{-X}(Y,a,b)\Delta_{-Y}(X,b,c)$. After some clever shifts of integration variables we find 
\begin{equation}
\begin{aligned}
 \mathcal B_{\xi,\eta}(a,b,c)
 =\int d^2X\,d^2Y\,E_{\xi,\eta}(X,Y)\Bigl[&
 P(a,b,c;X,Y)+P(a,b,c;X,c+X-Y)\\
 &+P(a,b,c;a+c-Y,c+X-Y)\Bigr]\,.
 \end{aligned}
 \label{eq:AAMAM-phase-B-density}
\end{equation}
and
\begin{equation}
 \begin{aligned}
 &\bigl[e^{(d-c)\cdot(\eta-\xi)}-1\bigr]
       h^{(4)}_{\xi,\eta}(a,b,c)\\
 &\qquad=\int d^2X\,d^2Y\,E_{\xi,\eta}(X,Y)
       \bigl[P(a,b,c;X,Y-d+c)-P(a,b,c;X,Y)\bigr]\,.
 \end{aligned}
 \label{eq:AAMAM-phase-shift}
\end{equation}

\footnotesize
\providecommand{\href}[2]{#2}\begingroup\raggedright\endgroup


\begin{thebibliography}{10}

\bibitem{Metsaev:1991mt}
R.~R. Metsaev, ``{Poincare invariant dynamics of massless higher spins: Fourth order analysis on mass shell},''
{\em Mod. Phys. Lett.} {\bfseries A6} (1991) 359--367.

\bibitem{Metsaev:1991nb}
R.~R. Metsaev, ``{$S$ matrix approach to massless higher spins theory. 2: The Case of internal symmetry},''
{\em Mod. Phys. Lett.} {\bfseries A6} (1991) 2411--2421.

\bibitem{Ponomarev:2016lrm}
D.~Ponomarev and E.~D. Skvortsov, ``{Light-Front Higher-Spin Theories in Flat Space},'' {\em J. Phys.} {\bfseries A50} no.~9, (2017) 095401,
\href{http://arxiv.org/abs/1609.04655}{{\ttfamily arXiv:1609.04655 [hep-th]}}.

\bibitem{Ponomarev:2017nrr}
D.~Ponomarev, ``{Chiral Higher Spin Theories and Self-Duality},'' {\em JHEP} {\bfseries 12} (2017) 141,
\href{http://arxiv.org/abs/1710.00270}{{\ttfamily arXiv:1710.00270 [hep-th]}}.

\bibitem{Metsaev:2018xip}
R.~R. Metsaev, ``{Light-cone gauge cubic interaction vertices for massless fields in AdS(4)},'' \href{http://dx.doi.org/10.1016/j.nuclphysb.2018.09.021}{{\em Nucl. Phys.} {\bfseries B936} (2018) 320--351},
\href{http://arxiv.org/abs/1807.07542}{{\ttfamily arXiv:1807.07542 [hep-th]}}.

\bibitem{Skvortsov:2018uru}
E.~Skvortsov, ``{Light-Front Bootstrap for Chern-Simons Matter Theories},'' {\em JHEP} {\bfseries 06} (2019) 058,
\href{http://arxiv.org/abs/1811.12333}{{\ttfamily arXiv:1811.12333 [hep-th]}}.

\bibitem{Krasnov:2021nsq}
K.~Krasnov, E.~Skvortsov, and T.~Tran, ``{Actions for self-dual Higher Spin Gravities},'' \href{http://dx.doi.org/10.1007/JHEP08(2021)076}{{\em JHEP} {\bfseries 08} (2021) 076}, \href{http://arxiv.org/abs/2105.12782}{{\ttfamily arXiv:2105.12782 [hep-th]}}.

\bibitem{Skvortsov:2022syz}
E.~Skvortsov and R.~Van~Dongen, ``{Minimal models of field theories: Chiral higher spin gravity},'' \href{http://dx.doi.org/10.1103/PhysRevD.106.045006}{{\em Phys. Rev. D} {\bfseries 106} no.~4, (2022) 045006}, \href{http://arxiv.org/abs/2204.10285}{{\ttfamily arXiv:2204.10285 [hep-th]}}.

\bibitem{Sharapov:2022faa}
A.~Sharapov, A.~Sharapov, E.~Skvortsov, E.~Skvortsov, A.~Sukhanov, A.~Sukhanov, R.~Van~Dongen, and R.~Van~Dongen, ``{Minimal model of Chiral Higher Spin Gravity},'' \href{http://dx.doi.org/10.1007/JHEP09(2022)134}{{\em JHEP} {\bfseries 09} (2022) 134}, \href{http://arxiv.org/abs/2205.07794}{{\ttfamily arXiv:2205.07794 [hep-th]}}.

\bibitem{Sharapov:2022awp}
A.~Sharapov and E.~Skvortsov, ``{Chiral Higher Spin Gravity in (A)dS${}_4$ and secrets of Chern--Simons Matter Theories},'' \href{http://arxiv.org/abs/2205.15293}{{\ttfamily arXiv:2205.15293 [hep-th]}}.

\bibitem{Sharapov:2022wpz}
A.~Sharapov, E.~Skvortsov, and R.~Van~Dongen, ``{Chiral higher spin gravity and convex geometry},'' \href{http://dx.doi.org/10.21468/SciPostPhys.14.6.162}{{\em SciPost Phys.} {\bfseries 14} no.~6, (2023) 162}, \href{http://arxiv.org/abs/2209.01796}{{\ttfamily arXiv:2209.01796 [hep-th]}}.

\bibitem{Sharapov:2022nps}
A.~Sharapov, E.~Skvortsov, A.~Sukhanov, and R.~Van~Dongen, ``{More on Chiral Higher Spin Gravity and convex geometry},'' \href{http://dx.doi.org/10.1016/j.nuclphysb.2023.116152}{{\em Nucl. Phys. B} {\bfseries 990} (2023) 116152}, \href{http://arxiv.org/abs/2209.15441}{{\ttfamily arXiv:2209.15441 [hep-th]}}.

\bibitem{Monteiro:2022xwq}
R.~Monteiro, ``{From Moyal deformations to chiral higher-spin theories and to celestial algebras},'' \href{http://dx.doi.org/10.1007/JHEP03(2023)062}{{\em JHEP} {\bfseries 03} (2023) 062}, \href{http://arxiv.org/abs/2212.11266}{{\ttfamily arXiv:2212.11266 [hep-th]}}.

\bibitem{Serrani:2025owx}
M.~Serrani, ``{On classification of (self-dual) higher-spin gravities in flat space},'' \href{http://dx.doi.org/10.1007/JHEP08(2025)032}{{\em JHEP} {\bfseries 08} (2025) 032}, \href{http://arxiv.org/abs/2505.12839}{{\ttfamily arXiv:2505.12839 [hep-th]}}.

\bibitem{Tran:2021ukl}
T.~Tran, ``{Twistor constructions for higher-spin extensions of (self-dual) Yang-Mills},'' \href{http://dx.doi.org/10.1007/JHEP11(2021)117}{{\em JHEP} {\bfseries 11} (2021) 117}, \href{http://arxiv.org/abs/2107.04500}{{\ttfamily arXiv:2107.04500 [hep-th]}}.

\bibitem{Herfray:2022prf}
Y.~Herfray, K.~Krasnov, and E.~Skvortsov, ``{Higher-spin self-dual Yang-Mills and gravity from the twistor space},'' \href{http://dx.doi.org/10.1007/JHEP01(2023)158}{{\em JHEP} {\bfseries 01} (2023) 158}, \href{http://arxiv.org/abs/2210.06209}{{\ttfamily arXiv:2210.06209 [hep-th]}}.

\bibitem{Mason:2025pbz}
L.~Mason and A.~Sharma, ``{Chiral higher-spin theories from twistor space},'' \href{http://arxiv.org/abs/2505.09419}{{\ttfamily arXiv:2505.09419 [hep-th]}}.

\bibitem{Boulanger:2026wle}
N.~Boulanger, Y.~Herfray, L.~Mason, and N.~Parrini, ``{Higher-spin self-dual gravity from holomorphic planes in twistor space},'' \href{http://arxiv.org/abs/2606.19173}{{\ttfamily arXiv:2606.19173 [hep-th]}}.

\bibitem{Sharapov:2023erv}
A.~Sharapov, E.~Skvortsov, and R.~Van~Dongen, ``{Strong homotopy algebras for chiral higher spin gravity via Stokes theorem},'' \href{http://dx.doi.org/10.1007/JHEP06(2024)186}{{\em JHEP} {\bfseries 06} (2024) 186}, \href{http://arxiv.org/abs/2312.16573}{{\ttfamily arXiv:2312.16573 [hep-th]}}.

\bibitem{kontsevich2021pre}
M.~Kontsevich, A.~Takeda, and Y.~Vlassopoulos, ``{Pre-Calabi-Yau algebras and topological quantum field theories},'' {\em arXiv preprint arXiv:2112.14667} (2021) .

\bibitem{DimitrijevicCiric:2021jea}
M.~Dimitrijevi{\'c}~{\'C}iri{\'c}, G.~Giotopoulos, V.~Radovanovi{\'c}, and R.~J. Szabo, ``{Braided ${L_{\infty }}$-algebras, braided field theory and noncommutative gravity},'' \href{http://dx.doi.org/10.1007/s11005-021-01487-x}{{\em Lett. Math. Phys.} {\bfseries 111} no.~6, (2021) 148}, \href{http://arxiv.org/abs/2103.08939}{{\ttfamily arXiv:2103.08939 [hep-th]}}.

\bibitem{PierreAS}
P.~Bieliavsky, ``{Strict Quantization of Solvable Symmetric Spaces},'' {\em Journal of Symplectic Geometry} {\bfseries 1} no.~2, (2002) 269 -- 320.

\bibitem{Vasiliev:1988sa}
M.~A. Vasiliev, ``Consistent equations for interacting massless fields of all spins in the first order in curvatures,''
{\em Annals Phys.} {\bfseries 190} (1989) 59--106.

\bibitem{Sullivan77}
D.~Sullivan, ``Infinitesimal computations in topology,'' {\em Publ. Math. IHES} {\bfseries 47} (1977) 269--331.

\bibitem{vanNieuwenhuizen:1982zf}
P.~van Nieuwenhuizen, ``{Free graded differential superalgebras},'' in {\em {Group Theoretical Methods in Physics. Proceedings, 11th International Colloquium, Istanbul, Turkey, August 23-28, 1982}}, pp.~228--247.
\newblock
1982.
\newblock

\bibitem{DAuria:1980cmy}
R.~D'Auria, P.~Fre, and T.~Regge, ``{Graded Lie Algebra Cohomology and Supergravity},''
{\em Riv. Nuovo Cim.} {\bfseries 3N12} (1980) 1.

\bibitem{Barnich:2010sw}
G.~Barnich and M.~Grigoriev, ``{First order parent formulation for generic gauge field theories},'' {\em JHEP} {\bfseries 1101} (2011) 122,
\href{http://arxiv.org/abs/1009.0190}{{\ttfamily arXiv:1009.0190 [hep-th]}}.

\bibitem{Barnich:2009jy}
G.~Barnich and M.~Grigoriev, ``{A Poincare lemma for sigma models of AKSZ type},'' \href{http://dx.doi.org/10.1016/j.geomphys.2010.11.014}{{\em J. Geom. Phys.} {\bfseries 61} (2011) 663--674}, \href{http://arxiv.org/abs/0905.0547}{{\ttfamily arXiv:0905.0547 [math-ph]}}.

\bibitem{Grigoriev:2012xg}
M.~Grigoriev, ``{Parent formulations, frame-like Lagrangians, and generalized auxiliary fields},'' \href{http://dx.doi.org/10.1007/JHEP12(2012)048}{{\em JHEP} {\bfseries 12} (2012) 048},
\href{http://arxiv.org/abs/1204.1793}{{\ttfamily arXiv:1204.1793 [hep-th]}}.

\bibitem{Alexandrov:1995kv}
M.~Alexandrov, M.~Kontsevich, A.~Schwarz, and O.~Zaboronsky, ``{The Geometry of the Master Equation and Topological Quantum Field Theory},'' {\em Int. J. Mod. Phys.} {\bfseries A12} (1997) 1405--1429,
\href{http://arxiv.org/abs/hep-th/9502010}{{\ttfamily arXiv:hep-th/9502010 [hep-th]}}.

\bibitem{Prokushkin:1998bq}
S.~Prokushkin and M.~A. Vasiliev, ``{Higher spin gauge interactions for massive matter fields in 3-D AdS space-time},'' {\em Nucl.Phys.} {\bfseries B545} (1999) 385,
\href{http://arxiv.org/abs/hep-th/9806236}{{\ttfamily arXiv:hep-th/9806236 [hep-th]}}.

\bibitem{Alkalaev:2019xuv}
K.~Alkalaev and X.~Bekaert, ``{Towards higher-spin AdS$_2$/CFT$_1$ holography},'' \href{http://dx.doi.org/10.1007/JHEP04(2020)206}{{\em JHEP} {\bfseries 04} (2020) 206}, \href{http://arxiv.org/abs/1911.13212}{{\ttfamily arXiv:1911.13212 [hep-th]}}.

\bibitem{Alkalaev:2020kut}
K.~Alkalaev and X.~Bekaert, ``{On BF-type higher-spin actions in two dimensions},'' \href{http://dx.doi.org/10.1007/JHEP05(2020)158}{{\em JHEP} {\bfseries 05} (2020) 158}, \href{http://arxiv.org/abs/2002.02387}{{\ttfamily arXiv:2002.02387 [hep-th]}}.

\bibitem{AFLS}
J.~Alev, M.~Farinati, T.~Lambre, and A.~Solotar, ``{Homologie des invariants d'une algèbre de Weyl sous l'action d'un groupe fini},'' {\em Journal of Algebra} {\bfseries 232} no.~2, (2000) 564--577.

\bibitem{Vasiliev:1990cm}
M.~A. Vasiliev, ``{Closed equations for interacting gauge fields of all spins},''
{\em JETP Lett.} {\bfseries 51} (1990) 503--507.

\bibitem{Sharapov:2019vyd}
A.~Sharapov and E.~Skvortsov, ``{Formal Higher Spin Gravities},'' {\em Nucl. Phys.} {\bfseries B941} (2019) 838--860,
\href{http://arxiv.org/abs/1901.01426}{{\ttfamily arXiv:1901.01426 [hep-th]}}.

\bibitem{Sezgin:2011hq}
E.~Sezgin and P.~Sundell, ``{Geometry and Observables in Vasiliev's Higher Spin Gravity},'' {\em JHEP} {\bfseries 07} (2012) 121,
\href{http://arxiv.org/abs/1103.2360}{{\ttfamily arXiv:1103.2360 [hep-th]}}.

\bibitem{Colombo:2012jx}
N.~Colombo and P.~Sundell, ``{Higher Spin Gravity Amplitudes From Zero-form Charges},''
\href{http://arxiv.org/abs/1208.3880}{{\ttfamily arXiv:1208.3880 [hep-th]}}.

\bibitem{Didenko:2012tv}
V.~Didenko and E.~Skvortsov, ``{Exact higher-spin symmetry in CFT: all correlators in unbroken Vasiliev theory},'' {\em JHEP} {\bfseries 1304} (2013) 158,
\href{http://arxiv.org/abs/1210.7963}{{\ttfamily arXiv:1210.7963 [hep-th]}}.

\bibitem{Bonezzi:2017vha}
R.~Bonezzi, N.~Boulanger, D.~De~Filippi, and P.~Sundell, ``{Noncommutative Wilson lines in higher-spin theory and correlation functions of conserved currents for free conformal fields},'' {\em J. Phys.} {\bfseries A50} no.~47, (2017) 475401,
\href{http://arxiv.org/abs/1705.03928}{{\ttfamily arXiv:1705.03928 [hep-th]}}.

\bibitem{Fradkin:1986ka}
E.~S. Fradkin and M.~A. Vasiliev, ``Candidate to the role of higher spin symmetry,''
{\em Ann. Phys.} {\bfseries 177} (1987) 63.

\bibitem{Vasiliev:1986qx}
M.~A. Vasiliev, ``Extended higher spin superalgebras and their realizations in terms of quantum operators,''
{\em Fortsch. Phys.} {\bfseries 36} (1988) 33--62.

\bibitem{Ponomarev:2022atv}
D.~Ponomarev, ``{Invariant traces of the flat space chiral higher-spin algebra as scattering amplitudes},'' \href{http://dx.doi.org/10.1007/JHEP09(2022)086}{{\em JHEP} {\bfseries 09} (2022) 086}, \href{http://arxiv.org/abs/2205.09654}{{\ttfamily arXiv:2205.09654 [hep-th]}}.

\bibitem{Vasiliev:1999ba}
M.~A. Vasiliev, ``{Higher spin gauge theories: Star-product and AdS space},''
\href{http://arxiv.org/abs/hep-th/9910096}{{\ttfamily hep-th/9910096}}.

\bibitem{Didenko:2018fgx}
V.~E. Didenko, O.~A. Gelfond, A.~V. Korybut, and M.~A. Vasiliev, ``{Homotopy Properties and Lower-Order Vertices in Higher-Spin Equations},'' \href{http://dx.doi.org/10.1088/1751-8121/aae5e1}{{\em J. Phys. A} {\bfseries 51} no.~46, (2018) 465202}, \href{http://arxiv.org/abs/1807.00001}{{\ttfamily arXiv:1807.00001 [hep-th]}}.

\bibitem{FFS}
B.~Shoikhet, G.~Felder, and B.~Feigin, ``{Hochschild cohomology of the Weyl algebra and traces in deformation quantization},'' {\em Duke Mathematical Journal} {\bfseries 127} no.~3, (2005) 487--517.

\bibitem{Bonezzi:2023xhn}
R.~Bonezzi, C.~Chiaffrino, F.~Diaz-Jaramillo, and O.~Hohm, ``{Tree-level scattering amplitudes via homotopy transfer},'' \href{http://dx.doi.org/10.1063/5.0300261}{{\em J. Math. Phys.} {\bfseries 67} no.~5, (2026) 052301}, \href{http://arxiv.org/abs/2312.09306}{{\ttfamily arXiv:2312.09306 [hep-th]}}.

\bibitem{Didenko:2022qga}
V.~E. Didenko, ``{On holomorphic sector of higher-spin theory},'' \href{http://arxiv.org/abs/2209.01966}{{\ttfamily arXiv:2209.01966 [hep-th]}}.

\bibitem{Vasiliev:1989xz}
M.~A. Vasiliev, ``Triangle identity and free differential algebra of massless higher spins,''
{\em Nucl. Phys.} {\bfseries B324} (1989) 503--522.

\bibitem{Vasiliev:1989yr}
M.~A. Vasiliev, ``Dynamics of massless higher spins in the second order in curvatures,''
{\em Phys. Lett.} {\bfseries B238} (1990) 305--314.

\bibitem{Vasiliev:1990vu}
M.~A. Vasiliev, ``Properties of equations of motion of interacting gauge fields of all spins in (3+1)-dimensions,''
{\em Class. Quant. Grav.} {\bfseries 8} (1991) 1387--1417.

\bibitem{Stasheff}
J.~D. Stasheff, ``{Homotopy associativity of H-spaces. I},'' {\em Trans. Amer. Math. Soc.} {\bfseries 108} (1963) 275--292.

\bibitem{Kajiura:2003ax}
H.~Kajiura, ``{Noncommutative homotopy algebras associated with open strings},'' {\em Rev. Math. Phys.} {\bfseries 19} (2007) 1--99,
\href{http://arxiv.org/abs/math/0306332}{{\ttfamily arXiv:math/0306332 [math-qa]}}.

\bibitem{Valerev:2026wos}
D.~A. Valerev, ``{Towards All-Order Locality in the Higher-Spin Holomorphic Zero-Form Sector},'' \href{http://arxiv.org/abs/2609.24956}{{\ttfamily arXiv:2609.24956 [hep-th]}}.

\bibitem{Giaquinto:1994jx}
A.~Giaquinto and J.~J. Zhang, ``{Bialgebra actions, twists, and universal deformation formulas},'' \href{http://dx.doi.org/10.1016/S0022-4049(97)00041-8}{{\em J. Pure Appl. Algebra} {\bfseries 128} (1998) 133--151}, \href{http://arxiv.org/abs/hep-th/9411140}{{\ttfamily arXiv:hep-th/9411140}}.

\end{thebibliography}
\end{document}